\documentclass[12pt]{article}
\usepackage{times} 
\usepackage[left=1in, right=1in, top=1in, bottom=1in]{geometry} % Margins
\usepackage{amsmath, amssymb} 
\usepackage{caption} 
\usepackage{graphicx} 
\usepackage{physics} 
\usepackage{amsthm}
\usepackage{listings}
\usepackage{xcolor}
\usepackage{comment}
\usepackage{float}
\usepackage{enumitem}
\usepackage{gensymb}
\usepackage{array}

\usepackage{tikz}
\usetikzlibrary{arrows.meta}
\usetikzlibrary{calc}
\definecolor{asymcol}{RGB}{190,30,45}     % quadratic asymptotic rim
\definecolor{auxcol}{RGB}{90,95,110}      % auxiliary linear-JT rim
\definecolor{anticol}{RGB}{220,120,0}     % anti-FZZT brane boundary
\definecolor{eowcol}{RGB}{0,128,110}      % GJK EOW-brane loop
\tikzset{
  surf/.style   ={black, thick},
  geo/.style    ={black!55, thin, dashed},
  anti/.style   ={anticol, very thick},
  eow/.style    ={eowcol, very thick},
  sheetA/.style ={fill=anticol!9, draw=anticol!55, dashed},
  lab/.style    ={font=\footnotesize},
}
\newcommand{\wigcol}[4]{% color, cx,cy, rx, ry
  \pgfmathsetmacro{\wrx}{#3}\pgfmathsetmacro{\wry}{#4}%
  \pgfmathtruncatemacro{\wN}{max(8,round(2*pi*sqrt((\wrx*\wrx+\wry*\wry)/2)/0.085))}%
  \draw[#1, thick, shift={(#2)}] plot[domain=0:6.28319, samples=4*\wN+1, smooth, variable=\t]
   ({\wrx*cos(\t r)+0.022*sin(mod(\wN*\t,6.28319) r)*\wry*cos(\t r)/sqrt((\wry*cos(\t r))^2+(\wrx*sin(\t r))^2)},
    {\wry*sin(\t r)+0.022*sin(mod(\wN*\t,6.28319) r)*\wrx*sin(\t r)/sqrt((\wry*cos(\t r))^2+(\wrx*sin(\t r))^2)}) -- cycle;}
\newcommand{\wig}[3]{\wigcol{asymcol}{#1}{#2}{#3}}
\newcommand{\sheet}[5]{%
  \path[#4] (#1,#2) -- ++(0.5,0.35) -- ++(0,#3-#2) -- ++(-0.5,-0.35) -- cycle;
  \node[lab, above] at ($(#1,#3)+(0.25,0.35)$) {#5};}
\newcommand{\trumpet}[3]{%
  \draw[surf] (#1,#2+1*#3) .. controls (#1+1*#3,#2+0.45*#3) and (#1+2*#3,#2+0.32*#3) .. (#1+3*#3,#2+0.3*#3);
  \draw[surf] (#1,#2-1*#3) .. controls (#1+1*#3,#2-0.45*#3) and (#1+2*#3,#2-0.32*#3) .. (#1+3*#3,#2-0.3*#3);
  \wig{#1,#2}{{0.28*#3}}{{1*#3}}}
\newcommand{\neck}[4]{\draw[#4] (#1,#2) ellipse ({0.1*#3} and {0.3*#3});}
\newcommand{\pants}[5]{%
  \draw[surf] (#1,#2+1*#3) .. controls (#1+1.5*#3,#2+1*#3) and (#1+2.2*#3,#2+0.92*#3) .. (#1+3.2*#3,#2+0.92*#3);
  \draw[surf] (#1,#2-1*#3) .. controls (#1+1.5*#3,#2-1*#3) and (#1+2.2*#3,#2-0.92*#3) .. (#1+3.2*#3,#2-0.92*#3);
  \draw[surf] (#1+3.2*#3,#2+0.28*#3) .. controls (#1+2.45*#3,#2+0.22*#3) and (#1+2.45*#3,#2-0.22*#3) .. (#1+3.2*#3,#2-0.28*#3);
  \wig{#1,#2}{{0.28*#3}}{{1*#3}}
  \draw[#4] (#1+3.2*#3,#2+0.6*#3) ellipse ({0.09*#3} and {0.32*#3});
  \draw[#5] (#1+3.2*#3,#2-0.6*#3) ellipse ({0.09*#3} and {0.32*#3});}
\newcommand{\disk}[3]{%
  \draw[surf] (#1,#2+#3) .. controls (#1+1.2*#3,#2+#3) and (#1+1.5*#3,#2+0.45*#3) .. (#1+1.5*#3,#2) .. controls (#1+1.5*#3,#2-0.45*#3) and (#1+1.2*#3,#2-#3) .. (#1,#2-#3);
  \wig{#1,#2}{{0.28*#3}}{{#3}}}

\usepackage{url} 
\usepackage{titlesec}
\usepackage{authblk}
\usepackage[numbers]{natbib}
\usepackage{csquotes}
\usepackage{thmtools}
\usepackage{bbm}
\usepackage{extarrows}
\usepackage{empheq}
\usepackage[most]{tcolorbox}
\usepackage{soul}
\sethlcolor{yellow}

\colorlet{editcolor}{black}

\usepackage{tocloft}

\usepackage[colorlinks=true,
            linkcolor=blue!75!black,
            citecolor=blue!75!black,
            urlcolor=blue!75!black,
            linktoc=page
           ]{hyperref}

\DeclareMathOperator{\Stab}{Stab}
\renewcommand{\thesection}{\arabic{section}} % Sections numbered as 1, 2, 3, ...
\renewcommand{\thesubsection}{\thesection.\arabic{subsection}} % Subsections numbered as 1.1, 1.2, ...
\renewcommand{\thesubsubsection}{\thesubsection.\arabic{subsubsection}} % Gives numbering like 1.2.3

\titleformat{\section}
{\normalfont\Large\bfseries}{\thesection}{1em}{}
\titleformat{\subsection}
{\normalfont\large\bfseries}{\thesubsection}{1em}{}
\titleformat{\subsubsection}
{\normalfont\normalsize\bfseries}{\thesubsubsection}{1em}{}

\begin{document}

\begin{titlepage}
\thispagestyle{empty}

% Optional arXiv / preprint number in top-right corner
\begin{flushright}
% PREPRINT-XX-YY
\end{flushright}

\vspace*{1.2cm}

\begin{center}
    {\Large \bfseries Quadratic Boundary JT Gravity \\[0.25em]
    as \boldmath$\phi^4$\unboldmath\ Quantum Mechanics \par}
    \vspace{1.0cm}
    {\large Cem Dalk{\i}rmaz \par}
    \vspace{0.45cm}
    {\itshape Department of Physics, ETH Zurich, 8093 Zurich, Switzerland \par}
\end{center}

\vspace{1.0cm}

\begin{abstract}
\noindent
We construct a quadratic boundary deformation of Euclidean Jackiw-Teitelboim (JT) gravity in its $\mathrm{SL}(2,\mathbb{R})$ BF formulation on hyperbolic trumpet and double trumpet topologies, establishing an exact, non-perturbative path integral equivalence to 0+1D $\phi^4$ quantum mechanics. On the asymptotic $\mathrm{AdS}_2$ rim, a strictly $LN_-$ invariant quadratic boundary action yields well-posed nonlinear Robin conditions while preserving $LN_-$ as a gauge redundancy. On the fixed holonomy ($b > 0$) Drinfeld-Sokolov slice, the Miura-Riccati variable $\phi = \frac{1}{2}\partial_u\ln F'$ bijectively linearizes $\widetilde{\operatorname{Diff}}^+(S^1)/H$, flattens the coadjoint symplectic form into exact Darboux coordinates, and locks the zero mode to the geodesic neck length via $\phi_0 = \frac{b}{2\beta}$. Beyond giving an elementary Gaussian derivation of the linear JT trumpet without localization (for arbitrary periodic coupling $\gamma(u)$), this identifies the fixed $b$ quadratic amplitude with fixed magnetization $\phi^4$ quantum mechanics. Promoting $b$ dynamically via a hybrid double trumpet ending on a bosonic anti FZZT brane resolves all bulk reduction obstructions covariantly and yields $\frac{1}{2}\operatorname{Tr}(e^{-\beta\hat{H}_{\phi^4}})$ across the full parameter space at finite $\beta > 0$. Finally, we locate this half wormhole within the full anti FZZT/EOW topological sum and prove a non-perturbative lower bound on the disk action in the double well regime.

\end{abstract}

\vfill

\noindent\rule{0.3\textwidth}{0.4pt}\\[0.3em]
{\small\hypersetup{urlcolor=black}\href{mailto:cdalkirmaz@ethz.ch}{cdalkirmaz@ethz.ch}}

\end{titlepage}

\setcounter{page}{1}
\noindent\rule{\textwidth}{0.6pt}
\vspace{-0.2cm}
\tableofcontents
\newpage

\section{Introduction}
\label{sec:intro}

Two dimensional Jackiw-Teitelboim (JT) gravity~\cite{Teitelboim1983, Jackiw1985, MertensTuriaci2023} and its first order $\mathrm{SL}(2,\mathbb{R})$ BF gauge formulation~\cite{FukuyamaKamimura1985, IslerTrugenberger1989} provide one of the cleanest arenas in which a gravitational path integral can be evaluated non-perturbatively. Under standard nearly $\mathrm{AdS}_2$ asymptotic boundary conditions~\cite{AlmheiriPolchinski2015, MaldacenaStanfordYang2016, Jensen2016, EngelsoyMertensVerlinde2016}, the bulk dynamics reduce to a single boundary reparametrization mode governed by the linear Schwarzian action on a Virasoro coadjoint orbit~\cite{Kirillov1981, Witten1988, AlekseevShatashvili1989}, and summing over higher-genus hyperbolic surfaces via the Weil-Petersson measure yields a duality to a double scaled random matrix integral~\cite{SaadShenkerStanford2019}.

Within this framework, the standard linear Schwarzian is special in two respects. Because it generates a rigid $U(1)$ rotation on the coadjoint orbit, its disk and trumpet partition functions are one loop exact by Duistermaat-Heckman localization~\cite{StanfordWitten2017}; and under the change of variables $\varphi = \ln F'$, the third order Schwarzian derivative reduces to a standard second order particle action with a flat measure, namely 1D Liouville quantum mechanics~\cite{EngelsoyMertensVerlinde2016, BagretsAltlandKamenev2016}.\footnote{The exponential Liouville potential enters via a Lagrange multiplier in~\cite{EngelsoyMertensVerlinde2016} and through Schwinger parametrization of bilocal operator insertions in~\cite{BagretsAltlandKamenev2016}.} Moving beyond the linear case while keeping the $\mathrm{SL}(2,\mathbb{R})$ BF bulk intact (in contrast to bulk dilaton potential deformations~\cite{Witten2020, MaxfieldTuriaci2020}) leads to generalized $\mathrm{AdS}_2$ boundary conditions~\cite{GrumillerEtAl2017, GonzalezGrumillerSalzer2018} and to the Korteweg-de Vries (KdV) hierarchy of higher Schwarzian boundary actions~\cite{PerezTempoTroncoso2016, Cardenas2024}. Although these boundary functionals define commuting conserved charges (KdV Hamiltonians) on the coadjoint orbit, quantizing them off shell is far less controlled: their orbit flow is no longer a rigid $U(1)$ rotation, so localization fails, while in standard variables such as $F$ or $\varphi = \ln F'$ they carry higher time derivatives on a curved quotient with a nontrivial symplectic measure. Accordingly, the nearly $\mathrm{AdS}_2$ KdV analysis of~\cite{Cardenas2024} treats only classical saddles and perturbative one loop fluctuations. This raises a natural question for the simplest nonlinear member of the hierarchy: if we impose a boundary action \emph{quadratic in the Schwarzian} within $\mathrm{SL}(2,\mathbb{R})$ BF gravity, can the full off-shell gravitational path integral, including its gauge redundancies, symplectic measure, and infrared boundary conditions, still be flattened into a local, second order 0+1D quantum mechanics?

In this paper, we show that this reduction indeed survives non-perturbatively. Working on the Euclidean trumpet geometry $\mathcal{M} = [r_N, r_R] \times S^1_\beta$ connecting an inner geodesic neck ($r_N$) to an outer asymptotic $\mathrm{AdS}_2$ rim ($r_R$), we establish that $\mathrm{SL}(2,\mathbb{R})$ BF gravity with a quadratic boundary action maps directly at the path integral level onto 0+1D $\phi^4$ quantum mechanics, capturing its fixed magnetization sector at fixed neck length $b > 0$ and recovering its unconstrained partition function once $b$ is made dynamical through an anti FZZT brane on a hybrid double trumpet. Below we summarize the key steps of this construction in order.

At the outer asymptotic $\mathrm{AdS}_2$ rim, imposing the Drinfeld-Sokolov (DS) constraint $a^+ = 1$~\cite{DrinfeldSokolov1985} on the stripped boundary connection $a(u)$ leaves an upper triangular $LN_-$ transformation that in standard linear JT gravity acts as a gauge redundancy allowing one to fix $a^0 = 0$. Simply squaring the standard JT boundary term $(\frac{1}{2}\Tr(a^2) - m^2)^2$ fails in two ways: its cubic Robin condition truncates the equations of motion to constant profiles $q' = 0$ instead of the stationary KdV equation $L_q(q - m^2) = 0$ (where $q = -\frac{1}{2}\mathrm{Sch}$ on $a^0 = 0$ and $L_q$ is the associated KdV operator), and it explicitly breaks $LN_-$ invariance. Both failures are cured simultaneously by introducing the strictly $LN_-$ invariant combination $q_{\mathrm{DS}} := \frac{1}{2}\Tr(a^2) + \frac{1}{2}\partial_u a^0$ and taking $S_{\partial\Sigma_{\mathrm{Rim}}} = \frac{k\gamma}{2}\oint du\,(q_{\mathrm{DS}} - m^2)^2$ (extending the quadratic KdV boundary action of~\cite{Cardenas2024} off-shell with manifest $LN_-$ gauge invariance). In the covariant canonical symplectic form $\Omega^c$ of Harlow and Wu~\cite{HarlowWu2020}, the $\partial_u a^0$ term induces a rim boundary contribution that cancels the bulk boundary remnant identically, preserving $LN_-$ as a genuine gauge redundancy while yielding nonlinear Robin boundary conditions fully compatible with $L_q(q - m^2) = 0$.

Having established a consistent boundary formulation at the outer rim, we turn to the inner geodesic neck. Here, a naive fixed length Dirichlet condition fixing the neck connection to $A_N = \frac{b}{\beta}L_0$ ($b > 0$) provides a natural starting point, but encounters two obstructions in the bulk Hodge reduction and Atiyah-Bott Pfaffian construction~\cite{AtiyahBott1983, Goldman1984, Witten1991, SaadShenkerStanford2019}. First, under Dirichlet boundary conditions, the rigid neck twist $H = \{e^{s L_0}\}$ carries a nonvanishing canonical charge $Q_N = \frac{k}{2}B_N^0$ and cannot be quotiented out, leaving an odd dimensional truncated moduli space on which the fixed $b$ symplectic form $\Omega|_{\text{fixed }b}$ is degenerate along $\partial_s$ and $\operatorname{Pf}\Omega$ cannot be defined. Second, the Dirichlet restriction $\delta A_u|_{r_N} = 0$ is not preserved by the compatible structure $\mathcal{J}$ on bulk 1-forms (since Hodge $*$ exchanges $dr \leftrightarrow du$), so the auxiliary 2D metric fails to cancel out of $\sqrt{\det g}$. Both obstructions arise purely from artificially pinning $A_u$ at an interior boundary rather than from the fixed $b$ rim sector itself, allowing us to isolate the fixed $b$ single asymptotic rim building block on $\mathcal{M}_f[M_b] \cong LG/H$ first and then embed it into geometries with a dynamical boundary that eliminate both obstructions.

To carry out the first stage, we move to the fixed $b$ Drinfeld-Sokolov slice $\mathcal{M}_{\mathrm{DS}}[M_b] \cong \widetilde{\operatorname{Diff}}^+(S^1)/H$ ($b > 0$) obtained after imposing $a^+ = 1$ and fixing $LN_-$. Because the developing map $F(u)$ of the hyperbolic Hill equation is strictly positive and free of poles on the trumpet (unlike on the disk, where $F(u) = \tan(\frac{\pi}{\beta}\tau(u))$ develops poles), stepping one derivative beyond the Liouville field $\varphi = \ln F'$ to the periodic Miura-Riccati variable $\phi = \frac{1}{2}\varphi'$~\cite{Miura1968, DrinfeldSokolov1985},
\begin{equation}
    \phi(u) := \frac{1}{2}\partial_u\ln F'(u), \qquad q(u) = -\frac{1}{2}\mathrm{Sch}(F, u) = \phi(u)^2 - \phi'(u),
\end{equation}
simultaneously achieves three results:
\begin{enumerate}
    \item It transforms the quadratic rim action directly into the local 0+1D $\phi^4$ action $\oint_0^\beta du\,[c_2(\phi')^2 + c_1\phi^2 + c_2\phi^4 + c_0]$ with $c_2 = \frac{k\gamma}{2}$ and $c_1 = -k\gamma m^2$ (or $c_1 = +k\gamma m^2$ for the single well case), requiring no auxiliary Lagrange multiplier and no higher time derivatives.
    \item It establishes a global bijection $\mathcal{M}_{\mathrm{DS}}[M_b] \cong \{\phi_\perp\}$ onto the linear space of periodic zero mean fluctuations while locking the scalar zero mode strictly to the geodesic neck length via $\phi_0 = \frac{1}{\beta}\oint_0^\beta \phi(u)\,du = \frac{b}{2\beta}$.
    
    \item Through the operator factorization $L_q = -\frac{1}{2}(\partial_u - 2\phi)\partial_u(\partial_u + 2\phi)$, it flattens the Kirillov-Kostant-Souriau / Stanford-Witten symplectic form globally into exact, $b$ independent Darboux coordinates, $\Omega_{\mathrm{DS}} = 2\alpha\oint_0^\beta du\,(\partial_u^{-1}\delta\phi_\perp)\wedge\delta\phi_\perp$ (with $\alpha$ the normalization of the bulk Atiyah-Bott form), recovering directly from our bulk BF reduction the flat hyperbolic orbit coordinates of~\cite{AlekseevChekeresYoumans2024}.
\end{enumerate}

As an immediate calibration benchmark, this flattening turns the linear JT trumpet path integral into an elementary product of decoupled Gaussians, reproducing the exact trumpet partition function of~\cite{SaadShenkerStanford2019} without invoking fermionic localization~\cite{StanfordWitten2017} (as also shown directly on the hyperbolic coadjoint orbit in~\cite{AlekseevChekeresYoumans2024}). The same Gaussian evaluation extends directly to any positive periodic boundary dilaton profile $\gamma(u) > 0$, yielding the closed form generating functional of all connected Schwarzian stress tensor correlators on the trumpet in exact agreement with the universal local contact Ward identities of~\cite{MertensTuriaciVerlinde2017}. Returning to the quadratic model and converting $\mathcal{D}_{\mathrm{symp}}\phi_\perp$ into the canonical quantum mechanical measure $\mathcal{D}_{\mathrm{QM}}\phi_\perp$ via the same Riemann zeta regularization prescription~\cite{Hawking1977} produces the exact prefactor $\sqrt{c_2/(4\pi\alpha)}\,\beta^{-3/2}$, identifying the fixed $b$ trumpet amplitude with the fixed magnetization partition function of 0+1D $\phi^4$ quantum mechanics at $\phi_0 = \frac{b}{2\beta}$.

We then turn to the second stage and restore the zero mode $\phi_0 = \frac{b}{2\beta}$ by promoting the geodesic neck length $b > 0$ to a dynamical variable, under which $db = 2\beta\,d\phi_0$ combines with $\beta^{-3/2}$ to yield the exact canonical zero mode measure $\sqrt{m_{\mathrm{QM}}/(2\pi\beta)}\,d\phi_0$ (with $m_{\mathrm{QM}} = 2c_2 = k\gamma$) once $\alpha = 1$ is fixed against the Weil-Petersson form~\cite{Wolpert1983, Goldman1984}. We first implement this via a local mixed Neumann-Dirichlet BF condition ($B_N^0 = \mu_0$, $A_N^\pm = 0$), which promotes the neck loop group $LH$ (including $H$) to a gauge redundancy, resolves the odd dimensionality obstruction, and yields exact block Pfaffian factorization on $LG \times \mathbb{R}_+$. However, fixing $A_N^\pm = 0$ still breaks local $\mathrm{SO}(2)$ frame invariance at the neck and leaves $\mathcal{J}$ invariance unresolved on those transverse modes. Eliminating the interior neck altogether on a \emph{hybrid double trumpet} gluing our quadratic rim to an auxiliary linear JT rim cures both issues at once: with no Dirichlet condition on $A_u$ at either boundary, the $(4N+2)\times(4N+2)$ Atiyah-Bott Pfaffian reduction holds strictly and factorizes cleanly into the Weil-Petersson gluing measure $b\,db$ times the two independent fixed $b$ rims, retroactively grounding the single rim reduction. Passing the auxiliary linear JT rim to an unmarked fluctuating length ensemble weighted by a boundary cosmological constant $\xi = z^2/(2\gamma_{\mathrm{JT},L})$ collapses it into the bosonic \emph{anti FZZT brane} kernel $\psi_{\mathrm{IR}}(b; z) = e^{-zb}/b$~\cite{OkuyamaSakai2021}, canceling the $b$ in $b\,db$ without the $1/b$ UV divergence of a dynamical end of the world (EOW) brane~\cite{GaoJafferisKolchmeyer2022, BelaeyMarianiMertens2023}. The resulting genus-zero half wormhole $Z_{\mathrm{HW}}(\beta; z)$ couples $z$ as a uniform external field $h = 2z$ to $\phi$, and in the tensionless limit $z \to 0^+$ (accounting for $b > 0$ via the $\mathbb{Z}_2$ reflection $\phi \mapsto -\phi$) satisfies
\begin{equation}
    Z_{\mathrm{HW}}(\beta;\, 0) = \frac{1}{2}\,Z_{\phi^4}^{\mathrm{QM}}(\beta) = \frac{1}{2}\operatorname{Tr}_{\mathcal{H}_{\phi^4}}\!\big(e^{-\beta\hat{H}_{\phi^4}}\big),
\end{equation}
spanning the entire unconstrained two parameter family $(\omega^2, g)$ of $\mathbb{Z}_2$-symmetric 0+1D $\phi^4$ quantum mechanics at all finite $\beta > 0$ (and recovering $\operatorname{Tr}_{\mathcal{H}_{\phi^4}}(e^{-\beta(\hat{H}_{\phi^4} + 2z\hat{\phi})})$ upon summing $\pm z$ via analytic continuation).

Finally, placing $Z_{\mathrm{HW}}(\beta; z)$ at entry $(k=1, m=1, g=0)$ of the full $k \times m$ anti FZZT/EOW topological sum clarifies its non-perturbative scope. In the connected brane response $\Delta_z\langle\mathcal{O}_R(\beta)\rangle$, our $\chi = 0$ half wormhole is the unique leading order contribution at arbitrary coupling throughout the probe regime $e^{-S_0/3} \ll z \ll \langle b\rangle^{-1}$ (while taking $k \to \infty$ along $m=1$ recovers the EOW loop of~\cite{GaoJafferisKolchmeyer2022, OkuyamaSakai2021}). Meanwhile, for the unsubtracted one point sum, we prove an exact lower bound $S_{\partial\Sigma_{\mathrm{Rim}}}^{\mathrm{disk}}[q] \ge \frac{8}{3}k\gamma m^3$ for any configuration on the disk orbit, imposing a non-perturbative action barrier that exponentially suppresses disk Boltzmann weight relative to the zero action half wormhole saddle in the double well regime $k\gamma m^3 \gg S_0$ (corresponding to weak dimensionless $\phi^4$ coupling $g/|\omega|^3 \ll S_0^{-1}$).

The paper is organized as follows. Section~\ref{sec:BC} fixes our $\mathfrak{sl}(2,\mathbb{R})$ BF conventions, constructs the $LN_-$ invariant quadratic rim action and its nonlinear Robin boundary conditions, and introduces the fixed neck Dirichlet setup. Section~\ref{sec:symmetries} applies the Harlow-Wu canonical symplectic form to classify all gauge redundancies and physical symmetries, and integrates out the dilaton $B$. Section~\ref{sec:bulk_reduction} develops the bulk Hodge/Atiyah-Bott Pfaffian reduction, diagnoses the two Dirichlet neck obstructions, isolates the fixed $b$ single rim building block, and reduces it to the Drinfeld-Sokolov symplectic form $\Omega_\varepsilon$. Section~\ref{sec:riccati_linearization} introduces the developing map and Miura-Riccati Darboux flattening, performs the linear JT calibration benchmarks (including arbitrary $\gamma(u) > 0$), and converts to the canonical quantum mechanical measure. Section~\ref{sec:dynamical_neck} promotes the neck length $b$ dynamically (via both the local mixed BF condition and the $\mathrm{SO}(2)$ covariant hybrid double trumpet with an anti-FZZT boundary), establishes the exact equivalence to 0+1D $\phi^4$ quantum mechanics, and concludes with an analysis of the full topological expansion and disk suppression (Section~\ref{sec:topological_scope}). Section~\ref{sec:discussion} summarizes our conclusions and discusses natural extensions of the construction. Technical proofs of $G_0$-invariance and Haar right-invariance are collected in Appendix~\ref{app:technical_details}, and Appendix~\ref{app:km_table} summarizes the $k \times m$ topological classification visually.

\section{Formulating a Quadratic Boundary BF Model}\label{sec:BC}

We consider the $\mathrm{SL}(2,\mathbb{R})$ BF formulation~\cite{FukuyamaKamimura1985, IslerTrugenberger1989} of Euclidean Jackiw-Teitelboim (JT) gravity~\cite{Teitelboim1983, Jackiw1985, MertensTuriaci2023} on the trumpet topology, equipped with a nonlinear boundary condition and a corresponding boundary action different from the linear Robin condition~\cite{BlommaertMertensVerschelde2018} that yields the standard Schwarzian theory~\cite{MaldacenaStanfordYang2016, Jensen2016, EngelsoyMertensVerlinde2016} (building on~\cite{AlmheiriPolchinski2015}).

\subsection{$\mathfrak{sl}(2,\mathbb{R})$ Conventions and the BF-JT Dictionary}
\label{sec:conventions}

Throughout this paper, we use the $2\times 2$ fundamental representation of $\mathfrak{sl}(2,\mathbb{R})$ given by
\begin{align}
    L_+ = \begin{pmatrix} 0 & 0 \\ 1 & 0 \end{pmatrix}, \qquad
    L_0 = \begin{pmatrix} \frac{1}{2} & 0 \\ 0 & -\frac{1}{2} \end{pmatrix}, \qquad
    L_- = \begin{pmatrix} 0 & -1 \\ 0 & 0 \end{pmatrix},
    \label{eq:sl2_generators}
\end{align}
so that any Lie algebra valued field $a = a^+ L_+ + a^0 L_0 + a^- L_-$ takes the matrix form,
\begin{align}
    a = \begin{pmatrix} \frac{1}{2}a^0 & -a^- \\ a^+ & -\frac{1}{2}a^0 \end{pmatrix}.
    \label{eq:matrix_decomposition}
\end{align}
The commutation relations and trace pairings follow as,
\begin{align}
    [L_+, L_-] = 2L_0, \qquad [L_0, L_-] = +L_-, \qquad [L_0, L_+] = -L_+,
    \label{eq:sl2_commutators}
\end{align}
and,
\begin{align}
    \Tr(L_0^2) = \frac{1}{2}, \qquad \Tr(L_+ L_-) = -1, \qquad \Tr(a^2) = \frac{1}{2}(a^0)^2 - 2a^+ a^-,
    \label{eq:sl2_traces}
\end{align}
with all other pairwise traces vanishing.

To connect with Euclidean JT gravity in first order variables (zweibein $(e^1, e^2)$, spin connection $\omega$, dilaton $\Phi$, and torsion Lagrange multipliers $(\phi^1, \phi^2)$) we define the Euclidean $\mathrm{AdS}_2$ translation and $\mathrm{SO}(2)$ rotation generators:
\begin{align}
    P_1 := L_0, \qquad P_2 := \frac{1}{2}(L_+ - L_-), \qquad J := \frac{1}{2}(L_+ + L_-),
    \label{eq:euclidean_basis}
\end{align}
which satisfy $\Tr(P_1^2) = \Tr(P_2^2) = \frac{1}{2}$, $\Tr(J^2) = -\frac{1}{2}$, and
\begin{align}
    [J, P_1] = P_2, \qquad [J, P_2] = -P_1, \qquad [P_1, P_2] = -J.
\end{align}
Expanding the $\mathfrak{sl}(2,\mathbb{R})$ connection 1-form $A = e^1 P_1 + e^2 P_2 + \omega J$ and the adjoint scalar $B = \phi^1 P_1 + \phi^2 P_2 + \Phi J$ gives the dictionary:
\begin{align}
    A^0 = e^1, \qquad A^\pm = \frac{\omega \pm e^2}{2}, \qquad
    B^0 = \phi^1, \qquad B^\pm = \frac{\Phi \pm \phi^2}{2}.
    \label{eq:bf_jt_dictionary}
\end{align}

We will be working on a Euclidean trumpet (cylinder) $\mathcal{M} = [r_N, r_R] \times S^1_\beta$ with radial coordinate $r \in [r_N, r_R]$ running from the inner geodesic neck ($r_N$) to the outer asymptotic rim ($r_R$), periodic Euclidean time $u \sim u + \beta$, and orientation $dr \wedge du$. The bulk BF action is,
\begin{align}
    S_{\mathrm{bulk}}[A, B] = -k \int_{\mathcal{M}} \Tr(B F), \qquad F = dA + A \wedge A = F_{ru}\,dr \wedge du,
    \label{eq:S_bulk}
\end{align}
where $F_{ru} = \partial_r A_u - \partial_u A_r + [A_r, A_u]$. In the frame adapted to the rim ($e^1 \wedge e^2 = \sqrt{g}\,dr \wedge du$), the curvature 2 form becomes $F = (de^1 - \omega\wedge e^2)P_1 + (de^2 + \omega\wedge e^1)P_2 + (d\omega - e^1\wedge e^2)J$, so on the zero torsion sector $S_{\mathrm{bulk}}$ reduces to the standard Euclidean JT bulk action $-\frac{k}{4}\int_{\mathcal{M}} dr\,du\,\sqrt{g}\,\Phi(R+2)$.

The bulk action is invariant under $\mathrm{SL}(2,\mathbb{R})$ gauge transformations $A \mapsto h^{-1}A h + h^{-1}dh$ and $B \mapsto h^{-1}B h$. For an infinitesimal parameter $\lambda(r,u) \in \mathfrak{sl}(2,\mathbb{R})$ ($h = e^\lambda$), the corresponding vector field $X_\lambda$ acts as,
\begin{align}
    X_\lambda A_\mu = D_\mu \lambda = \partial_\mu \lambda + [A_\mu, \lambda], \qquad X_\lambda B = [B, \lambda].
    \label{eq:infinitesimal_gauge}
\end{align}
We will use $X_\lambda(f)$ and $\delta_\lambda f$ interchangeably throughout the paper. In particular, the upper triangular boundary transformations $LN_- = \{ e^{\mu(u)L_-} : \mu(u) \in C^\infty(S^1_\beta) \}$ act on the rim fields $a(u)$ and $b(u)$ as follows:
\begin{align}
    &X_\mu a^+ = 0, \qquad X_\mu a^0 = 2\mu a^+, \qquad X_\mu a^- = \mu' + a^0 \mu, \notag\\
    &X_\mu b^+ = 0, \qquad X_\mu b^0 = 2\mu b^+, \qquad X_\mu b^- = \mu b^0,
    \label{eq:LN_minus_action}
\end{align}
where primes refer to $\partial_u$.

\subsection{Asymptotic AdS Rim and the $LN_-$ Invariant Rim Action}
\label{sec:rim_action}

On the outer rim ($r = r_R$), we adopt the standard asymptotic $\mathrm{AdS}_2$ boundary condition on the induced metric, $g_{uu}|_{\mathrm{Rim}} = \epsilon^{-2}$ as $\epsilon \to 0$. Using the dictionary~\eqref{eq:bf_jt_dictionary} on the rim adapted frame ($e^1_u = 0$), the asymptotic connection takes the form $A_u^0 = 0$, $A_u^+ = \frac{1}{\epsilon} + O(\epsilon)$, and $A_u^- = \frac{1}{2}\epsilon\,\mathrm{Sch}(u)$~\cite{GrumillerEtAl2017, GonzalezGrumillerSalzer2018, BlommaertMertensVerschelde2018}. Stripping off the radial scaling via $\epsilon = e^{-r_R}$, we define the $O(1)$ rim variables $a(u)$ and $b(u)$ as,
\begin{align}
    A_u(r_R, u) = e^{-r_R L_0} a(u) e^{r_R L_0} = \epsilon^{L_0} a(u) \epsilon^{-L_0}, \qquad
    B(r_R, u) = e^{-r_R L_0} b(u) e^{r_R L_0} = \epsilon^{L_0} b(u) \epsilon^{-L_0},
    \label{eq:radial_stripping}
\end{align}
where the signs in the exponents follow from $e^{-r_R L_0} L_\pm e^{r_R L_0} = e^{\pm r_R} L_\pm = \epsilon^{\mp 1} L_\pm$ by \eqref{eq:sl2_commutators}. This radial scaling can be demonstrated either by using the radial parallel transport representative of the flat connection (which we adopt in Section~\ref{sec:radial_transport}) or by working in radial gauge $A_r = L_0$. In terms of these $O(1)$ fields, the asymptotic $\mathrm{AdS}_2$ boundary condition is reflected as the Drinfeld--Sokolov (DS) constraint~\cite{DrinfeldSokolov1985}:
\begin{align}
    a^+(u) = 1,
    \label{eq:DS_constraint}
\end{align}
while setting $a^0(u) = 0$ corresponds to fixing the local $\mathrm{SO}(2)$ zweibein frame,\footnote{In the BF formulation, this emerges as the gauge fixing of the $LN_-$ redundancy.} leaving the remaining component $a^-(u) = \frac{1}{2}\mathrm{Sch}(u) =: -q(u)$. Importantly, the asymptotic $\mathrm{AdS}_2$ condition restricts only $A_u$ and is completely independent of the boundary condition imposed on the dilaton $B$ (which relates $B$ to $A_u$ on the rim). Consequently, modifying the dilaton boundary condition below will not alter the constraint $a^+ = 1$.

\subsubsection{Why the Naive Quartic Rim Action Fails}
\label{sec:naive_rim}

We want a boundary condition on the rim that makes the variational principle well posed while producing a boundary action quadratic in $q(u) = -\frac{1}{2}\mathrm{Sch}(u)$. In standard JT gravity, the boundary action is linear in $\Tr(a^2)$ (since on the DS constraint surface $a^+ = 1$, $a^0 = 0$, $a^- = -q(u)$, Eq.~\eqref{eq:sl2_traces} gives $\frac{1}{2}\Tr(a^2) = q(u)$). A naive attempt to generate a quadratic action such as of the form $(q(u) - m^2)^2$ for a constant $m$ is therefore to add a quartic term in $a(u)$,
\begin{align}
    S_{\partial\Sigma_{\mathrm{Rim}}}^{\mathrm{naive}} = \frac{k\gamma}{2}\oint_{\partial\Sigma_{\mathrm{Rim}}} du \left( \frac{1}{2}\Tr(a^2) - m^2 \right)^2.
    \label{eq:Boundary_Action_Rim_naive}
\end{align}
For any traceless $2\times 2$ matrix $a \in \mathfrak{sl}(2,\mathbb{R})$, Cayley-Hamilton theorem gives $a^2 = \frac{1}{2}\Tr(a^2)\mathbbm{1}$, hence $a^3 = \frac{1}{2}\Tr(a^2)a$. Then, the net variation on the rim is,
\begin{align}
\delta S_{\mathrm{bulk}}|_{\mathrm{Rim}} + \delta S_{\partial\Sigma_{\mathrm{Rim}}}^{\mathrm{naive}}= -k\oint du\,\Tr(b\,\delta a) + k\gamma\oint du\,\Tr\!\left[(a^3 - m^2 a)\delta a\right]
\end{align}
Since the DS constraint $a^+ = 1$ fixes $\delta a^+ = 0$, requiring the coefficients of $\delta a^-$ and $\delta a^0$ to vanish yields the two Robin conditions,
\begin{align}
    b^+(u) = \gamma\left(\frac{1}{2}\Tr(a^2) - m^2\right), \qquad b^0(u) = a^0(u)\,b^+(u),
    \label{eq:naive_robin}
\end{align}
while $b^-(u)$ remains unconstrained off-shell (imposing the full matrix equality $b = \gamma(a^3 - m^2 a)$ is a stronger sufficient condition). What is the problem with this formulation? There are two distinct failures.

\begin{enumerate}
    \item \textbf{Over-constraining the equations of motion.} The bulk BF equations of motion are $F_{ur} = 0$, $D_r B = 0$, and $D_u B = 0$. Evaluating the $L_+$ component of $\partial_u b + [a, b] = 0$ on the rim with $a^+ = 1$ can be shown to give $(b^+)' - a^0 b^+ + b^0 = 0$. Inserting $b^0 = a^0 b^+$ from~\eqref{eq:naive_robin} immediately forces $(b^+)'(u) = 0$, so $\partial_u\Tr(a^2) = 0$. On the DS slice ($a^+ = 1$, $a^0 = 0$, $a^- = -q(u)$), the boundary condition collapses directly to $q'(u) = 0$. In standard JT gravity ($b^+ = \gamma$, $b^0 = \gamma a^0$, giving $b = \gamma a$ on shell at $a^0 = 0$), $q'(u) = 0$ is indeed the full classical equation of motion of the linear Schwarzian action. For our quadratic action $\oint du\,(q - m^2)^2$, however, varying with respect to a boundary reparametrization $\delta_\epsilon q = L_q \epsilon$ (where $L_q := -\frac{1}{2}\partial_u^3 + 2q\partial_u + q'$, derived directly from the $\mathfrak{sl}(2,\mathbb{R})$ gauge algebra in Section~\ref{sec:most_general_lambda}) yields the {\color{editcolor}stationary KdV} equation of motion~\cite{Cardenas2024} {\color{editcolor}(descending from the 3D $\mathrm{AdS}_3$ KdV hierarchy of~\cite{PerezTempoTroncoso2016})}
\begin{align}
    L_q(q - m^2) = 0,
    \label{eq:quadratic_eom}
\end{align}
    which contains $q' = 0$ only as a special subclass and allows a much richer set of solutions. Imposing~\eqref{eq:naive_robin} therefore truncates the classical phase space unphysically.

    \item \textbf{Breaking of the $LN_-$ symmetry.} In standard JT gravity, the DS constraint $a^+ = 1$ generates the $LN_-$ gauge redundancy~\eqref{eq:LN_minus_action}, which is precisely what allows us to gauge fix $a^0 = 0$ so that $\frac{1}{2}\Tr(a^2)$ reduces to $q(u)$. Since $LN_-$ is a gauge transformation, $S_{\mathrm{bulk}}$ is automatically invariant, thus it suffices to check the rim action. Under~\eqref{eq:LN_minus_action} with $a^+ = 1$, (keeping $a^0$ unfixed)
    \begin{align}
        X_\mu\!\left(\frac{1}{2}\Tr(a^2)\right) = \frac{1}{2}a^0(2\mu) - (\mu' + a^0 \mu) = -\mu'.
    \end{align}
    For the linear JT boundary term $\oint du\,\frac{1}{2}\Tr(a^2)$, this is a total derivative and integrates to zero by periodicity of $\mu(u)$. For the quadratic action~\eqref{eq:Boundary_Action_Rim_naive}, however, the variation is
    \begin{align}
        X_\mu S_{\partial\Sigma_{\mathrm{Rim}}}^{\mathrm{naive}} = -k\gamma \oint_{\partial\Sigma_{\mathrm{Rim}}} du \left(\frac{1}{4}(a^0)^2 - a^- - m^2\right)\mu' \neq 0.
    \end{align}
    Without $LN_-$ symmetry, $a^0(u)$ can no longer be gauge fixed to zero; it remains as an extra dynamical boundary field, and~\eqref{eq:Boundary_Action_Rim_naive} does not reduce to a pure $q^2$ action, which we want to have because of the specific form of the Schwarzian.
\end{enumerate}

\subsubsection{Compatible $LN_-$ Invariant Rim Action}
\label{sec:compatible_rim}

To resolve both issues simultaneously, we impose the DS constraint $a^+ = 1$ directly while keeping $a^0(u)$ free until $LN_-$ is established as a genuine gauge redundancy. That is,
\begin{align}
    a(u) = \begin{pmatrix} \frac{1}{2}a^0 & -a^- \\ 1 & -\frac{1}{2}a^0 \end{pmatrix}, \qquad \Tr(a^2) = \frac{1}{2}(a^0)^2 - 2a^-.
\end{align}
The idea is to add a term involving $(a^0)'$ that cancels the $-\mu'$ remnant under $X_\mu$, while vanishing automatically once we gauge fix $a^0 = 0$. We therefore define the $LN_-$ invariant combination
\begin{align}
    q_{\mathrm{DS}}(u) := \frac{1}{2}\Tr(a^2) + \frac{1}{2}\partial_u a^0 = \frac{1}{4}(a^0)^2 - a^- + \frac{1}{2}(a^0)',
    \label{eq:q_DS}
\end{align}
and take the rim boundary action to be the following:\footnote{\textcolor{editcolor}{{On the $a^0 = 0$ gauge slice, this coincides with the quadratic KdV boundary action (shifted by $m^2$) of~\cite{Cardenas2024} (adapted to 2D BF gravity from the 3D $\mathrm{AdS}_3$ KdV boundary conditions of~\cite{PerezTempoTroncoso2016}), taken with the positive sign required for Euclidean action. Keeping $a^0(u)$ unfixed via $q_{\mathrm{DS}}$ extends that construction off-shell with manifest $LN_-$ gauge invariance.}}}
\begin{align}
    S_{\partial\Sigma_{\mathrm{Rim}}}[a] = \frac{k\gamma}{2}\oint_{\partial\Sigma_{\mathrm{Rim}}} du\,(q_{\mathrm{DS}}(u) - m^2)^2.
    \label{eq:Boundary_Action_Rim_compatible}
\end{align}
Notice that $q_{\mathrm{DS}}(u)|_{a^0 = 0} = -a^-(u) = q(u)$. Therefore, it is equivalent to the form we want once $a^0 = 0$ is verified to be a valid gauge fixing condition. Using~\eqref{eq:LN_minus_action} with $a^+ = 1$, we can verify directly that $q_{\mathrm{DS}}$ is strictly invariant under $LN_-$:
\begin{align}
    X_\mu q_{\mathrm{DS}} = \frac{1}{2}a^0(\delta_\mu a^0) - \delta_\mu a^- + \frac{1}{2}(\delta_\mu a^0)' = \mu a^0 - (\mu' + \mu a^0) + \mu' = 0,
    \label{eq:LN_minus_qDS_inv}
\end{align}
and hence $X_\mu S_{\partial\Sigma_{\mathrm{Rim}}} = k\gamma\oint du\,(q_{\mathrm{DS}} - m^2)X_\mu q_{\mathrm{DS}} = 0$.
\subsection{Variational Principle, Nonlinear Robin BCs, and \texorpdfstring{\textcolor{editcolor}{a First Attempt: }}{a First Attempt: }the Fixed Neck Setup}
\label{sec:variational_principle}

To derive the boundary conditions and prepare the canonical symplectic potential for Section~\ref{sec:symmetries}, we vary the total action
\begin{align}
    S[A, B] = S_{\mathrm{bulk}}[A, B] + S_{\partial\Sigma_{\mathrm{Rim}}}[a] = -k\int_{\mathcal{M}} \Tr(B F) + \frac{k\gamma}{2}\int du\,(q_{\mathrm{DS}}(u) - m^2)^2
    \label{eq:total_action}
\end{align}
on a Euclidean time strip $\mathcal{M}_{(u_i, u_f)} = [u_i, u_f] \times [r_N, r_R]$ with orientation $dr \wedge du$ (we recover the closed thermal circle $S^1_\beta$ by identifying $u_f = u_i + \beta$).

Using $F_{ur} = -F_{ru} = \partial_u A_r - \partial_r A_u + [A_u, A_r]$ and integrating the $-\Tr(B\partial_r A_u)$ term by parts in $r$, we rewrite the bulk action as
\begin{align}
    S_{\mathrm{bulk}} &= k\int_{u_i}^{u_f} du \int_{r_N}^{r_R} dr\,\Tr\big(B\partial_u A_r - B\partial_r A_u + B[A_u, A_r]\big) \notag\\
    &= k\int_{u_i}^{u_f} du \int_{r_N}^{r_R} dr\,\Tr\big(B\partial_u A_r + (D_r B)A_u\big) - k\int_{u_i}^{u_f} du\,\Tr(B A_u)\Big|_{r_N}^{r_R},
    \label{eq:S_bulk_canonical}
\end{align}
where $D_r B = \partial_r B + [A_r, B]$. Varying~\eqref{eq:S_bulk_canonical}, substituting $\delta(D_r B) = D_r\delta B + [\delta A_r, B]$, integrating $B\partial_u\delta A_r$ by parts in $u$ and $(D_r\delta B)A_u$ by parts in $r$, and using cyclicity of the trace gives
\begin{align}
    \delta S_{\mathrm{bulk}} &= k\int_{u_i}^{u_f} du \int_{r_N}^{r_R} dr\,\Tr\big(\delta B\,F_{ur} - \delta A_r\,D_u B + \delta A_u\,D_r B\big) \notag\\
    &\quad + k\int_{r_N}^{r_R} dr\,\Tr(B\,\delta A_r)\Big|_{u_i}^{u_f} - k\int_{u_i}^{u_f} du\,\Tr(B\,\delta A_u)\Big|_{r_N}^{r_R}.
    \label{eq:delta_S_bulk}
\end{align}

On the rim ($r = r_R$), cyclicity of the trace removes the radial factors $\epsilon^{\pm L_0}$ from~\eqref{eq:radial_stripping}, so that $-\Tr(B\,\delta A_u)|_{r_R} = -\Tr(b\,\delta a) = -\frac{1}{2}b^0\delta a^0 + b^+\delta a^-$ (using $\delta a^+ = 0$). For the rim action, let $\psi(u) := q_{\mathrm{DS}}(u) - m^2$, whose variation is $\delta\psi = \frac{1}{2}a^0\delta a^0 - \delta a^- + \frac{1}{2}(\delta a^0)'$. Integrating the derivative term by parts in $u$ yields
\begin{align}
    \delta S_{\partial\Sigma_{\mathrm{Rim}}} &= k\gamma\int_{u_i}^{u_f} du\,\psi\,\delta\psi \notag\\
    &= k\gamma\int_{u_i}^{u_f} du\left[\frac{1}{2}(a^0\psi - \psi')\delta a^0 - \psi\,\delta a^-\right] + \frac{1}{2}k\gamma(\psi\,\delta a^0)\Big|_{u_i}^{u_f}.
    \label{eq:delta_S_rim}
\end{align}
Combining~\eqref{eq:delta_S_bulk} and~\eqref{eq:delta_S_rim} gives the complete variation of the action:
\begin{align}
    \delta S &= k\int_{u_i}^{u_f} du \int_{r_N}^{r_R} dr\,\Tr\big(\delta B\,F_{ur} - \delta A_r\,D_u B + \delta A_u\,D_r B\big) \notag\\
    &\quad + k\int_{u_i}^{u_f} du\,\Tr(B\,\delta A_u)\Big|_{r_N} \notag\\
    &\quad + k\int_{u_i}^{u_f} du\left[(b^+ - \gamma\psi)\delta a^- + \frac{1}{2}\big(\gamma a^0\psi - \gamma\psi' - b^0\big)\delta a^0\right]_{r_R} \notag\\
    &\quad + k\int_{r_N}^{r_R} dr\,\Tr(B\,\delta A_r)\Big|_{u_i}^{u_f} + \frac{1}{2}k\gamma(\psi\,\delta a^0)\Big|_{u_i}^{u_f}\Big|_{r_R}.
    \label{eq:action_full_variation}
\end{align}

From~\eqref{eq:action_full_variation}, we read off the bulk equations of motion ($F_{ur} = 0$, $D_r B = 0$, $D_u B = 0$) together with the boundary structure:

\begin{itemize}
    \item \textbf{Nonlinear Robin boundary conditions on the rim.} Requiring the third line of~\eqref{eq:action_full_variation} to vanish for arbitrary $\delta a^-$ and $\delta a^0$ imposes,
    \begin{align}
        b^+(u) &= \gamma\big(q_{\mathrm{DS}}(u) - m^2\big), \notag\\
        b^0(u) &= a^0(u)b^+(u) - (b^+)'(u),
        \label{eq:Robin_BC_Rim}
    \end{align}
    while $b^-(u)$ remains completely unconstrained. On the closed circle $S^1_\beta$ ($u_f = u_i + \beta$), the endpoint term $\frac{1}{2}k\gamma(\psi\,\delta a^0)|_0^\beta$ vanishes identically by periodicity (without needing $a^0 = 0$). On an open time strip $[u_i, u_f]$, the time endpoint terms in the fourth line do not need to vanish; instead, they define the canonical symplectic potential $\theta^c$ analyzed in Section~\ref{sec:symmetries}.

    \item \textbf{Consistency with the bulk equations of motion and $LN_-$.} Expanding the on-shell equation $D_u b = b' + [a, b] = 0$ on the rim with $a^+ = 1$ yields the three component equations,
    \begin{align}
        (b^+)' - a^0 b^+ + b^0 = 0, \qquad
        (b^0)' + 2(b^- - a^- b^+) = 0, \qquad
        (b^-)' + a^0 b^- - a^- b^0 = 0.
        \label{eq:rim_eom_components}
    \end{align}
    The first equation is identically the second boundary condition in~\eqref{eq:Robin_BC_Rim}, so it is not over constraining. To check the resulting equation of motion, we may anticipate the $LN_-$ gauge fixing $a^0 = 0$ ($a^- = -q(u)$): the first two equations give $b^0 = -(b^+)'$ and $b^- = -q b^+ + \frac{1}{2}(b^+)''$, and substituting into the third equation yields
    \begin{align}
        \partial_u\!\left(-q b^+ + \frac{1}{2}(b^+)''\right) - q(b^+)' = -L_q b^+ = 0.
    \end{align}

    Inserting the boundary condition $b^+ = \gamma(q - m^2)$ reproduces the exact quadratic equation of motion $L_q(q - m^2) = 0$ of~\eqref{eq:quadratic_eom}. Furthermore, using~\eqref{eq:LN_minus_action} and~\eqref{eq:LN_minus_qDS_inv}, we can confirm that $LN_-$ preserves both boundary conditions in~\eqref{eq:Robin_BC_Rim}:
    \begin{align}
        X_\mu\big(b^+ - \gamma(q_{\mathrm{DS}} - m^2)\big) = 0, \qquad
        X_\mu\big(b^0 - a^0 b^+ + (b^+)'\big) = 2\mu b^+ - 2\mu b^+ = 0.
    \end{align}

    \item \textbf{Fixed neck (Dirichlet) boundary condition.} At the inner neck ($r = r_N$), we begin with a non-dynamical closed geodesic of fixed proper length $b > 0$. This fixes the holonomy of the flat connection around the trumpet to the hyperbolic conjugacy class $[M_b]$ with representative,
    \begin{align}
        M_b = \operatorname{diag}\!\left(e^{b/2},\, e^{-b/2}\right).
        \label{eq:holonomy_Mb}
    \end{align}
    We enforce this via a Dirichlet boundary condition fixing the neck connection to the respective constant representative
    \begin{align}
        A_N(u) := A_u(r_N, u) = \frac{b}{\beta}L_0 \qquad \Longrightarrow \qquad \delta A_u\big|_{r_N} = 0,
        \label{eq:Dirichlet_neck}
    \end{align}
    which makes the second line of~\eqref{eq:action_full_variation} vanish without any neck boundary action, while leaving $B_N(u) := B(r_N, u)$ unconstrained. {\color{editcolor}As we will already diagnose in Section~\ref{sec:G0_reduction} (and see again physically in Section~\ref{sec:riccati_bijection}), this simplest fixed neck Dirichlet setup cannot stand alone as a complete bulk path integral, though it cleanly isolates the fixed $b$ rim building block. In Section~\ref{sec:dynamical_neck}, we will resolve these problems and promote $b$ to a dynamical variable ($\delta b \neq 0$) first via a local mixture of Dirichlet and Neumann boundary conditions, and finally in a completely $\mathrm{SO}(2)$ covariant way by eliminating the interior neck boundary altogether on a hybrid double trumpet with an anti FZZT boundary.}
\end{itemize}

\section{Symmetry Classification and the \texorpdfstring{\textcolor{editcolor}{Naive }}{Naive }Fixed Neck Path Integral}
\label{sec:symmetries}

In this section, we classify the infinitesimal $\mathrm{SL}(2,\mathbb{R})$ transformations $X_\lambda$ in~\eqref{eq:infinitesimal_gauge} according to whether they are genuine gauge redundancies, physical symmetries with nonvanishing charges, or physical field fluctuations. For this purpose, we employ the covariant canonical symplectic form following Harlow and Wu~\cite{HarlowWu2020}. {\color{editcolor}With the gauge redundancies established, we then integrate out the dilaton field $B$ to arrive at the naive fixed neck path integral, noting the first subtlety from the unquotiented neck symmetry $H$ that will obstruct its bulk reduction in Section~\ref{sec:G0_reduction}.}

\subsection{Canonical Symplectic Form}
\label{sec:canonical_symplectic}

Viewing Euclidean time $u$ as the canonical evolution parameter on the strip $\mathcal{M}_{(u_i, u_f)} = [u_i, u_f] \times [r_N, r_R]$, the time endpoint terms at $u = u_f$ in the full variation~\eqref{eq:action_full_variation} define the canonical presymplectic potential $\theta^c$. Using the rim boundary condition $b^+ = \gamma\psi$ from~\eqref{eq:Robin_BC_Rim}, this takes the form
\begin{align}
    \theta^c(\delta) = k\int_{r_N}^{r_R} dr\,\Tr(B\,\delta A_r) + \frac{k}{2}\,b^+\delta a^0,
    \label{eq:theta_c}
\end{align}
which consists of a bulk term and a rim boundary contribution at $r = r_R$. The latter is absent in standard linear JT gravity because its rim action contains no $u$ derivatives; here, the $(a^0)'$ term inside $q_{\mathrm{DS}}$ generates this boundary contribution, and it will play a crucial role in establishing the $LN_-$ gauge redundancy below.

Taking the exterior variation $\Omega^c = \delta\theta^c$ and evaluating on two field variations $\delta_1, \delta_2$ yields the canonical symplectic form:
\begin{align}
    \Omega^c(\delta_1, \delta_2) = k\int_{r_N}^{r_R} dr\,\Tr\big(\delta_1 B\,\delta_2 A_r - \delta_2 B\,\delta_1 A_r\big) + \frac{k}{2}\big(\delta_1 b^+\delta_2 a^0 - \delta_2 b^+\delta_1 a^0\big).
    \label{eq:Canonical_Symplectic_Form}
\end{align}
To categorize the allowed transformations $X_\lambda$ via Hamilton's equation $\Omega^c(X_\lambda, \delta) = \delta Q_\lambda$, we evaluate $\Omega^c(X_\lambda, \delta)$ on the constraint surface of a constant $u$ Cauchy slice $\Sigma_u = [r_N, r_R]$. Looking back at the canonical form of the bulk action~\eqref{eq:S_bulk_canonical}, the time component $A_u$ enters without any $\partial_u$ and therefore acts as a Lagrange multiplier enforcing the first class constraint $D_r B = 0$ on $\Sigma_u$, while the rim DS boundary condition fixes $a^+ = 1$. Allowed field variations $\delta$ tangent to this constraint surface satisfy the linearized conditions,
\begin{align}
    \delta(D_r B) = D_r\delta B + [\delta A_r, B] = 0, \qquad \delta a^+ = 0.
    \label{eq:linearized_constraints}
\end{align}

We evaluate the bulk contribution $\Omega^c_{\mathrm{bulk}}(X_\lambda, \delta)$ once for all cases, leaving the rim contribution to be treated case by case. Substituting $\delta_1 B = [B, \lambda]$ and $\delta_1 A_r = D_r\lambda$ into~\eqref{eq:Canonical_Symplectic_Form}, integrating by parts in $r$, and using cyclicity of the trace gives,
\begin{align}
    \Omega^c_{\mathrm{bulk}}(X_\lambda, \delta)
    &= k\int_{r_N}^{r_R} dr\,\Tr\big([B, \lambda]\,\delta A_r - \delta B\,D_r\lambda\big) \notag\\
    &= k\int_{r_N}^{r_R} dr\Big[-\partial_r\Tr(\lambda\,\delta B) + \Tr\!\big(\lambda\,\partial_r\delta B + \lambda\,[A_r, \delta B] + \lambda\,[\delta A_r, B]\big)\Big] \notag\\
    &= -k\int_{r_N}^{r_R} dr\,\partial_r\Tr(\lambda\,\delta B) + k\int_{r_N}^{r_R} dr\,\Tr\!\big(\lambda\,\delta(D_r B)\big) \notag\\
    &= -k\Tr(\lambda\,\delta B)\Big|_{r_N}^{r_R},
    \label{eq:Omega_c_bulk}
\end{align}
where the volume integral drops out identically by the linearized constraint~\eqref{eq:linearized_constraints}.

\subsection{Most General $X_\lambda$ and Classification of Symmetries}
\label{sec:most_general_lambda}

Under an infinitesimal transformation $X_\lambda$ in~\eqref{eq:infinitesimal_gauge}, the bulk constraints $F = 0$ and $D_\mu B = 0$ are preserved automatically:
\begin{align}
    \delta_\lambda F = [F, \lambda] = 0, \qquad
    \delta_\lambda(D_\mu B) = D_\mu[B, \lambda] + [D_\mu\lambda, B] = [D_\mu B, \lambda] = 0,
\end{align}
where the second equality uses the Leibniz rule and the Jacobi identity on the constraint surface.

As in Section~\ref{sec:BC}, we denote the $O(1)$ fields on the rim ($r = r_R$) by $(a(u), b(u))$ and the fields on the neck ($r = r_N$) by $(A_N(u), B_N(u))$. Because the rim and neck are disconnected boundaries, we can determine the allowed boundary values $\lambda_R(u) := \epsilon^{-L_0}\lambda(r_R, u)\epsilon^{L_0}$ and $\lambda_N(u) := \lambda(r_N, u)$ independently.

\subsubsection{Allowed Rim Parameters}
Decomposing $a = a^i L_i$, $b = b^i L_i$, and $\lambda_R = \lambda^i L_i$ ($i \in \{+, 0, -\}$) and using~\eqref{eq:sl2_commutators}, the variations $\delta_\lambda a = \lambda_R' + [a, \lambda_R]$ and $\delta_\lambda b = [b, \lambda_R]$ are given in components:
\begin{align}
    \delta_\lambda a^+ &= (\lambda^+)' + a^+ \lambda^0 - a^0 \lambda^+, &
    \delta_\lambda b^+ &= b^+ \lambda^0 - b^0 \lambda^+, \notag\\
    \delta_\lambda a^0 &= (\lambda^0)' + 2a^+ \lambda^- - 2a^- \lambda^+, &
    \delta_\lambda b^0 &= 2b^+ \lambda^- - 2b^- \lambda^+, \notag\\
    \delta_\lambda a^- &= (\lambda^-)' + a^0 \lambda^- - a^- \lambda^0, &
    \delta_\lambda b^- &= b^0 \lambda^- - b^- \lambda^0.
    \label{eq:Variation_ab_under_Xlambda}
\end{align}
Preserving the DS constraint $a^+ = 1$ ($\delta_\lambda a^+ = 0$) determines $\lambda^0$ in terms of $\lambda^+$:
\begin{align}
    \lambda^0 = a^0\lambda^+ - (\lambda^+)'.
\end{align}
Denoting $\lambda^+(u) := \epsilon(u)$ and $\lambda^-(u) := \mu(u)$, the most general rim parameter compatible with $a^+ = 1$ is parametrized by two periodic functions $\epsilon(u), \mu(u) \in C^\infty(S^1_\beta)$:
\begin{align}
    \lambda_R(u) = \epsilon(u)L_+ + \big(a^0(u)\epsilon(u) - \epsilon'(u)\big)L_0 + \mu(u)L_-.
    \label{eq:most_general_Rim_lambda}
\end{align}
The vector field $X_{\lambda_R}$ therefore splits linearly into two sectors, $X_{\lambda(\epsilon, \mu)} = X_\epsilon + X_\mu$, where $X_\mu := X_{\mu L_-}$ is precisely the $LN_-$ transformation~\eqref{eq:LN_minus_action}. Substituting~\eqref{eq:most_general_Rim_lambda} into~\eqref{eq:Variation_ab_under_Xlambda} gives
\begin{align}
    \delta_\lambda a^+ &= 0, &
    \delta_\lambda b^+ &= b^+(a^0\epsilon - \epsilon') - b^0\epsilon, \notag\\
    \delta_\lambda a^0 &= (a^0\epsilon - \epsilon')' + 2\mu - 2a^-\epsilon, &
    \delta_\lambda b^0 &= 2b^+\mu - 2b^-\epsilon, \notag\\
    \delta_\lambda a^- &= \mu' + a^0\mu - a^-(a^0\epsilon - \epsilon'), &
    \delta_\lambda b^- &= b^0\mu - b^-(a^0\epsilon - \epsilon').
    \label{eq:Variations_ab_eps_mu}
\end{align}

We now check which of these transformations preserve the Robin boundary condition $\Phi_{\mathrm{BC}} := b^+ - \gamma(q_{\mathrm{DS}} - m^2) = 0$. We already verified in Section~\ref{sec:variational_principle} that $X_\mu \Phi_{\mathrm{BC}} = 0$. For the $\epsilon$ sector ($\mu = 0$), using $X_\epsilon a^0 = (a^0)'\epsilon + a^0\epsilon' - \epsilon'' - 2a^-\epsilon$ and $X_\epsilon a^- = -a^-(a^0\epsilon - \epsilon')$ in $X_\epsilon q_{\mathrm{DS}} = \frac{1}{2}a^0 X_\epsilon a^0 - X_\epsilon a^- + \frac{1}{2}(X_\epsilon a^0)'$, all $a^0\epsilon''$ and $a^0 a^-\epsilon$ terms cancel identically, leaving
\begin{align}
    X_\epsilon q_{\mathrm{DS}} = -\frac{1}{2}\epsilon''' + 2q_{\mathrm{DS}}\epsilon' + q_{\mathrm{DS}}'\epsilon =: L_{q_{\mathrm{DS}}}\epsilon,
    \label{eq:X_eps_qDS}
\end{align}
where $L_{q_{\mathrm{DS}}} := -\frac{1}{2}\partial_u^3 + 2q_{\mathrm{DS}}\partial_u + q_{\mathrm{DS}}'$ (which reduces to the operator $L_q$ of Section~\ref{sec:naive_rim} when $a^0 = 0$). Evaluating $X_\lambda\Phi_{\mathrm{BC}}$ on the boundary condition surface $b^+ = \gamma(q_{\mathrm{DS}} - m^2)$ and $b^0 = a^0 b^+ - (b^+)'$ then yields
\begin{align}
    X_\lambda\Phi_{\mathrm{BC}}\Big|_{\Phi_{\mathrm{BC}} = 0}
    &= X_\epsilon b^+ - \gamma X_\epsilon q_{\mathrm{DS}} \notag\\
    &= b^+(a^0\epsilon - \epsilon') - b^0\epsilon - \gamma L_{q_{\mathrm{DS}}}\epsilon \notag\\
    &= \gamma(q_{\mathrm{DS}} - m^2)(a^0\epsilon - \epsilon') - \gamma\epsilon\big(a^0(q_{\mathrm{DS}} - m^2) - q_{\mathrm{DS}}'\big) - \gamma L_{q_{\mathrm{DS}}}\epsilon \notag\\
    &= \gamma\left[\frac{1}{2}\epsilon''' - (3q_{\mathrm{DS}} - m^2)\epsilon'\right],
    \label{eq:X_lambda_PhiBC}
\end{align}
independent of $\mu(u)$. Requiring this to vanish for arbitrary configurations $q_{\mathrm{DS}}(u)$ forces $\epsilon'(u) = 0$ (i.e., constant $\epsilon = \epsilon_0$), while $\mu(u) \in C^\infty(S^1_\beta)$ remains completely unrestricted.

\subsubsection{Allowed Neck Parameters (Fixed Neck Dirichlet BC)}
At the neck ($r = r_N$), the component transformations of $(A_N, B_N)$ take the exact same algebraic form as~\eqref{eq:Variation_ab_under_Xlambda}:
\begin{align}
    \delta_\lambda A_N^+ &= (\lambda_N^+)' + A_N^+ \lambda_N^0 - A_N^0 \lambda_N^+, &
    \delta_\lambda B_N^+ &= B_N^+ \lambda_N^0 - B_N^0 \lambda_N^+, \notag\\
    \delta_\lambda A_N^0 &= (\lambda_N^0)' + 2A_N^+ \lambda_N^- - 2A_N^- \lambda_N^+, &
    \delta_\lambda B_N^0 &= 2B_N^+ \lambda_N^- - 2B_N^- \lambda_N^+, \notag\\
    \delta_\lambda A_N^- &= (\lambda_N^-)' + A_N^0 \lambda_N^- - A_N^- \lambda_N^0, &
    \delta_\lambda B_N^- &= B_N^0 \lambda_N^- - B_N^- \lambda_N^0.
    \label{eq:gauge_transformation_Neck}
\end{align}
Preserving the fixed neck Dirichlet condition~\eqref{eq:Dirichlet_neck} ($A_N^\pm = 0$, $A_N^0 = \frac{b}{\beta}$, $\delta_\lambda A_N = 0$) requires
\begin{align}
    (\lambda_N^+)' - \frac{b}{\beta}\lambda_N^+ = 0, \qquad
    (\lambda_N^-)' + \frac{b}{\beta}\lambda_N^- = 0, \qquad
    (\lambda_N^0)' = 0.
\end{align}
For $b > 0$, the solutions $\lambda_N^\pm(u) = c_\pm e^{\pm\frac{b}{\beta}u}$ fail periodicity on $S^1_\beta$, forcing $\lambda_N^+ = \lambda_N^- = 0$. The most general neck parameter compatible with the Dirichlet boundary condition is therefore a constant generator:
\begin{align}
    \lambda_N(u) = s L_0, \qquad s \in \mathbb{R}.
    \label{eq:most_general_neck_lambda}
\end{align}

\subsubsection{Symmetry vs.\ Gauge Redundancy Classification}
Having identified the parameters compatible with the boundary conditions, we now check action invariance and evaluate the total symplectic form $\Omega^c = \Omega^c_{\mathrm{bulk}} + \Omega^c_{\partial\Sigma_{\mathrm{Rim}}}$ from~\eqref{eq:Canonical_Symplectic_Form} and~\eqref{eq:Omega_c_bulk} to distinguish gauge redundancies ($\Omega^c = 0$) from physical symmetries ($\Omega^c = \delta Q \neq 0$). Since the bulk BF action is manifestly invariant under any $X_\lambda$, only the boundary action $S_{\partial\Sigma_{\mathrm{Rim}}}$ needs to be checked.

\begin{itemize}
    \item \textbf{Case 1: Proper bulk gauge redundancy ($G_0$).} Take $\lambda_R = 0$ ($\epsilon = \mu = 0$), $\lambda_N = 0$ ($s = 0$), and $\lambda(r, u)$ arbitrary in the interior $r_N < r < r_R$. Since $\lambda$ vanishes on both boundaries, $S_{\partial\Sigma_{\mathrm{Rim}}}$ is trivially invariant and $\delta_\lambda a^0 = \delta_\lambda b^+ = 0$ on the rim, giving
    \begin{align}
        \Omega^c(X_\lambda, \delta) = -k\Tr(\lambda\,\delta B)\Big|_{r_N}^{r_R} + \frac{k}{2}\big(\delta_\lambda b^+\delta a^0 - \delta b^+\delta_\lambda a^0\big) = 0.
    \end{align}
    All interior transformations vanishing at both $r = r_N$ and $r = r_R$ therefore form the proper bulk gauge redundancy group $G_0$, whose volume $\mathrm{Vol}(G_0)$ must be quotiented out in the definition of the path integral.

    \item \textbf{Case 2: $LN_-$ residual gauge redundancy on the rim.} Take $\epsilon = 0$, $\mu(u) \in C^\infty(S^1_\beta)$ (so $\lambda_R = \mu(u)L_-$), and $\lambda_N = 0$. We already proved $X_\mu S_{\partial\Sigma_{\mathrm{Rim}}} = 0$, so this is a symmetry. Using $\Tr(L_-\,\delta b) = -\delta b^+$, $\delta_\mu b^+ = 0$, and $\delta_\mu a^0 = 2\mu$, Hamilton's equation yields
    \begin{align}
        \Omega^c(X_\mu, \delta) = -k\Tr(\mu L_-\,\delta b) - \frac{k}{2}\delta b^+(2\mu) = +k\mu\delta b^+ - k\mu\delta b^+ = 0.
        \label{eq:Omega_c_LN_minus}
    \end{align}
    Here the rim boundary term in $\Omega^c$ is essential: it cancels the bulk boundary remnant identically to yield a vanishing charge. Thus $LN_-$ (modulo $G_0$) is a genuine residual gauge redundancy. We must also divide by $\mathrm{Vol}(LN_-)$ in the path integral, which justifies gauge-fixing $a^0(u) = 0$.

    \item \textbf{Case 3: Physical rim reparametrizations.} Take $\epsilon(u) \neq 0$, $\mu(u) \in C^\infty(S^1_\beta)$, and $\lambda_N = 0$. This splits into two subcases:
    \begin{enumerate}
        \item \textbf{Non-constant $\epsilon'(u) \neq 0$:} By~\eqref{eq:X_lambda_PhiBC}, these do not preserve the Robin boundary condition and are not symmetries of the phase space; they shift $q_{\mathrm{DS}}$ by $X_\epsilon q_{\mathrm{DS}} = L_{q_{\mathrm{DS}}}\epsilon$ and correspond to the physical fluctuating boundary modes (wiggles of the rim), what we integrate over in the path integral.
        \item \textbf{Constant $\epsilon = \epsilon_0 \neq 0$ (On shell Euclidean time translations):} These preserve the Robin boundary condition (second one is preserved on shell via \eqref{eq:rim_eom_components})and leave the action invariant on $S^1_\beta$, since $X_{\epsilon_0} q_{\mathrm{DS}} = \epsilon_0 q_{\mathrm{DS}}'$ gives a total derivative $X_{\epsilon_0} S_{\partial\Sigma_{\mathrm{Rim}}} = \frac{k\gamma\epsilon_0}{2}\oint du\,\partial_u(q_{\mathrm{DS}} - m^2)^2 = 0$. To compute its Hamiltonian charge, we use the proven $LN_-$ redundancy (Case 2) to set $a^0 = 0$, $\delta a^0 = 0$ (so $a^- = -q$ and $\delta_\lambda a^0 = 2\mu + 2q\epsilon_0$):
        \begin{align}
            \Omega^c(X_\lambda, \delta) &= -k\Tr\!\big([\mu L_- + \epsilon_0 L_+]\,\delta b\big) - \frac{k}{2}\delta b^+(2\mu + 2q\epsilon_0) \notag\\
            &= k\mu\delta b^+ + k\epsilon_0\delta b^- - k\mu\delta b^+ - k q\epsilon_0\delta b^+ \notag\\
            &= k\epsilon_0\,\delta\!\left(b^- - \frac{1}{2}\gamma q^2\right) =: \epsilon_0\,\delta Q_R,
            \label{eq:Omega_c_Case3}
        \end{align}
        where we used $q\delta b^+ = \gamma q\delta q = \delta(\frac{1}{2}\gamma q^2)$. Substituting the on shell relation $b^- = -q b^+ + \frac{1}{2}(b^+)''$ from~\eqref{eq:rim_eom_components} together with $b^+ = \gamma(q - m^2)$ yields the nonvanishing boundary charge
        \begin{align}
            Q_R = k\gamma\left(-\frac{3}{2}q^2 + m^2 q + \frac{1}{2}q''\right).
            \label{eq:Q_R}
        \end{align}
        Differentiating gives $Q_R' = -k\gamma L_q(q - m^2) = 0$ by the equation of motion~\eqref{eq:quadratic_eom}, confirming that $Q_R$ is conserved on shell.
    \end{enumerate}

    \item \textbf{Case 4: Physical neck twist (under Dirichlet BC).} Take $\lambda_R = 0$ and $\lambda_N = s L_0$ ($s \in \mathbb{R}$ constant). Since there is no neck boundary action in the Dirichlet setup, this is automatically a symmetry. Evaluating~\eqref{eq:Omega_c_bulk} gives
    \begin{align}
        \Omega^c(X_{s L_0}, \delta) = +k\Tr(s L_0\,\delta B_N) = \frac{k}{2}s\,\delta B_N^0 =: s\,\delta Q_N, \qquad Q_N := \frac{k}{2}B_N^0.
        \label{eq:Q_N}
    \end{align}
    Because $B_N^0$ is unconstrained under Dirichlet BC ($\delta B_N^0 \neq 0$), this is a physical symmetry of the $(A, B)$ phase space rather than a redundancy. Physically, it generates a rigid relative twist between the neck and the rim: under $h = e^\lambda$, the radial Wilson line $G(r, u)$ connecting $r_N$ to $r_R$ transforms as $G(r_R, u) \mapsto e^{-\lambda_N} G(r_R, u) e^{+\lambda_R} = e^{-s L_0} G(r_R, u)$. 
    \par {\color{editcolor}Importantly, because $H = \{e^{s L_0}\}$ carries a nonvanishing charge $Q_N$, we are {not} allowed to quotient by $\mathrm{Vol}(H)$ under the Dirichlet neck condition~\eqref{eq:Dirichlet_neck}. As we will see in Section~\ref{sec:G0_reduction}, this becomes the first direct obstacle to carrying out the bulk reduction on the fixed neck Dirichlet cylinder alone. Only when we promote the neck in Section~\ref{sec:dynamical_neck} will $H$ either turn into a genuine gauge redundancy (under the local mixed Neumann condition of Section~\ref{sec:extended_symmetries}) or pair directly with the dynamical neck length $b$ as a physical Fenchel-Nielsen modulus (on the hybrid double trumpet of Section~\ref{sec:hybrid_double_trumpet}).}
\end{itemize}

\subsection{\texorpdfstring{\textcolor{editcolor}{Naive }}{Naive }Fixed Neck Path Integral and Integrating Out the Dilaton}
\label{sec:base_path_integral}

With the gauge redundancies $G_0$ and $LN_-$ established by Cases 1 and 2 above, {\color{editcolor}one might naively attempt to} define the Euclidean fixed neck trumpet partition function for the total action~\eqref{eq:total_action} as
\begin{align}
    Z(\beta, b) = \frac{1}{\mathrm{Vol}(G_0)\mathrm{Vol}(LN_-)} \int_{\substack{a^+ = 1,\\ [M_b]}} \mathcal{D}A\,\mathcal{D}B\,\exp\!\left(k\int_{\mathcal{M}}\Tr(BF) - \frac{k\gamma}{2}\oint_{\partial\Sigma_{\mathrm{Rim}}} du\,(q_{\mathrm{DS}} - m^2)^2\right)
    \label{eq:Z_0}
\end{align}
subject to the nonlinear Robin boundary conditions~\eqref{eq:Robin_BC_Rim} on the rim and the Dirichlet condition~\eqref{eq:Dirichlet_neck} (holonomy class $[M_b]$) on the neck. Note that the topological Einstein-Hilbert weight $e^{S_0 \chi}$ equals 1 on the trumpet because the cylinder has Euler characteristic $\chi = 0$.

As usual in the BF formulation of JT gravity~\cite{SaadShenkerStanford2019, MertensTuriaci2023}, we take the bulk dilaton $B$ to be integrated along an imaginary contour $B(r, u) = i\tilde{B}(r, u)$ for $r_N < r < r_R$. Integrating out $\mathcal{D}\tilde{B}$ in the bulk generates the delta functional $\Delta[F]$ restricting the gauge field $A$ to the space of flat $\mathrm{SL}(2,\mathbb{R})$ connections $F = dA + A\wedge A = 0$. At the boundaries, the rim Robin conditions~\eqref{eq:Robin_BC_Rim} fix both $b^+$ and $b^0$ in terms of $a(u)$, leaving $b^-(u)$ on the rim and $B_N(u)$ on the neck as free boundary integration variables. Since neither $b^-$ nor $B_N$ enters $S_{\partial\Sigma_{\mathrm{Rim}}}$, integrating them out contributes only an overall field independent normalization constant to be denoted by $\mathcal{N}_1$. The fixed neck path integral thus reduces to,
\begin{align}
    Z(\beta, b) = \frac{\mathcal{N}_1}{\mathrm{Vol}(G_0)\mathrm{Vol}(LN_-)} \int_{\substack{a^+ = 1,\\ [M_b]}} \mathcal{D}A\,\Delta[F]\,\exp\!\left(-S_{\partial\Sigma_{\mathrm{Rim}}}[q_{\mathrm{DS}}]\right).
    \label{eq:Z_1}
\end{align}

Before proceeding, note that~\eqref{eq:Z_1} should be treated as a naive starting point. As Case~4 established, the rigid neck twist $H = \{e^{s L_0}\}$ is a physical symmetry under the Dirichlet condition~\eqref{eq:Dirichlet_neck} rather than a redundancy, so $\mathrm{Vol}(H)$ does not divide the path integral and the relative twist $s$ remains unquotiented alongside the rim degrees of freedom.

\section{Bulk Reduction and the Drinfeld-Sokolov Measure}
\label{sec:bulk_reduction}

Starting from the \textcolor{editcolor}{naive} flat connection path integral~\eqref{eq:Z_1}, our next task is to quotient out the proper bulk gauge group $G_0$, collapse the resulting moduli space measure onto the outer rim, and eliminate the residual $LN_-$ redundancy to reach the Drinfeld Sokolov reduced measure. {\color{editcolor}As we carry out the $G_0$ reduction in Section~\ref{sec:G0_reduction}, it will become clear where the fixed neck Dirichlet setup breaks down and why the bulk reduction properly belongs to a boundary-unconstrained cylinder (such as the hybrid double trumpet of Section~\ref{sec:hybrid_double_trumpet}), while cleanly isolating the fixed $b$ rim building block that we reduce in the rest of this section and in Section~\ref{sec:riccati_linearization}.}

\subsection{Eliminating $G_0$ via Hodge Decomposition and the Atiyah-Bott Pfaffian}
\label{sec:G0_reduction}

To evaluate \textcolor{editcolor}{a bulk} flat connection measure \textcolor{editcolor}{of the form}~\eqref{eq:Z_1}, we employ the natural symplectic measure on the space of flat connections following Witten~\cite{Witten1991} and Saad, Shenker, and Stanford~\cite{SaadShenkerStanford2019}. On an orientable 2D surface $\mathcal{M}$, the space of $\mathfrak{sl}(2,\mathbb{R})$ gauge connections carries the Atiyah--Bott symplectic 2-form~\cite{AtiyahBott1983, Goldman1984} (distinct from the canonical symplectic form $\Omega^c$ of Section~\ref{sec:symmetries}):
\begin{align}
    \Omega(\sigma, \eta) = 2\alpha \int_{\mathcal{M}} \Tr(\sigma \wedge \eta),
    \label{eq:Omega_AB}
\end{align}
where $\sigma, \eta \in \Omega^1(\mathcal{M}, \mathfrak{sl}(2,\mathbb{R}))$ represent tangent variations $\delta_i A$ and $\alpha > 0$ is a constant normalization factor (which we fix against the canonical Weil-Petersson form in Section~\textcolor{editcolor}{\ref{sec:dynamical_neck}}).

For a compact gauge group, choosing an arbitrary auxiliary 2D metric on $\mathcal{M}$ defines the Hodge star operator $*$ satisfying $*^2 = -1$ on 1-forms, which acts as a compatible structure $J = *$ turning~\eqref{eq:Omega_AB} into a positive definite inner product $g(\sigma, \eta) = \Omega(\sigma, J\eta) = 2\alpha\int_{\mathcal{M}}\Tr(\sigma \wedge *\eta)$. For the non-compact group $\mathrm{SL}(2,\mathbb{R})$ however, the trace pairing~\eqref{eq:euclidean_basis} is indefinite ($\Tr(P_1^2) = \Tr(P_2^2) = +\frac{1}{2}$ while $\Tr(J^2) = -\frac{1}{2}$), so $\Tr(\sigma \wedge *\eta)$ is not positive definite. Following~\cite{SaadShenkerStanford2019} {\color{editcolor}(adapting the non-compact gauge fixing construction of~\cite{BarNatanWitten1991} to 2D $\mathrm{SL}(2,\mathbb{R})$ BF theory)}, we introduce the involution $T : \mathfrak{sl}(2,\mathbb{R}) \to \mathfrak{sl}(2,\mathbb{R})$ that flips the sign of the compact generator ($T(P_1) = P_1$, $T(P_2) = P_2$, $T(J) = -J$, with $T^2 = \mathbbm{1}$) and define the compatible structure $\mathcal{J} := *T$ instead. Since $\mathcal{J}^2 = -\mathbbm{1}$ on 1-forms and $\Omega(\mathcal{J}\sigma, \mathcal{J}\eta) = \Omega(\sigma, \eta)$, this yields a strictly positive definite inner product on $\Omega^1(\mathcal{M}, \mathfrak{sl}(2,\mathbb{R}))$:
\begin{align}
    g(\sigma, \eta) = \Omega(\sigma, \mathcal{J}\eta) = 2\alpha \int_{\mathcal{M}} \Tr(\sigma \wedge *T\eta).
    \label{eq:metric_g_AB}
\end{align}
Although $g$ depends on the choice of auxiliary 2D metric and the involution $T$, both drop out completely once the measure is expressed in terms of $\Omega$\textcolor{editcolor}{, provided the boundary conditions are compatible with $\mathcal{J}$}.

{\color{editcolor}Consider first the general ultralocal flat connection measure on a 2D cylinder $\mathcal{M}$ with unconstrained boundary values of $A$ (before imposing any boundary delta functionals; we will test what happens under the naive fixed neck Dirichlet condition of~\eqref{eq:Z_1} immediately after deriving the reduction),}
\begin{align}
    \int \frac{\mathcal{D}A\,\Delta[F]}{\mathrm{Vol}(G_0)},
    \label{eq:ultralocal_measure}
\end{align}
the delta functional $\Delta[F]$ restricts the integral to an infinitesimal neighborhood of the flat subspace $\mathcal{F} = \{A_0 : F[A_0] = 0\}$. Modulo proper bulk gauge transformations $G_0$, the relevant moduli space is \textcolor{editcolor}{$\mathcal{M}_f := \mathcal{F}/G_0$} (for brevity we often write $A_0$ in place of the equivalence class $[A_0]$). Introducing local coordinates $t^a$ along \textcolor{editcolor}{$\mathcal{M}_f$}, any nearby connection can be decomposed as $A = A_0(t) + \delta A_\perp$, where $\delta A_\perp$ is transverse to the tangent space $T_{[A_0]}\mathcal{M}_f$. Using the inner product~\eqref{eq:metric_g_AB}, we can perform a Hodge decomposition of arbitrary 1-form variations around $A_0$~\cite{StanfordWitten2019}:
\begin{align}
    \delta A = D_{A_0}\lambda \;\oplus\; \mathcal{J}D_{A_0}\chi \;\oplus\; \delta A_{\mathrm{phys}},
    \label{eq:Hodge_decomp}
\end{align}
where $\lambda$ and $\chi$ are $\mathfrak{sl}(2,\mathbb{R})$-valued 0-forms vanishing on $\partial\mathcal{M}$,\footnote{The boundary condition $\chi|_{\partial\mathcal{M}} = 0$ ensures that $\mathcal{J}D_{A_0}\chi$ is orthogonal to $\delta A_{\mathrm{phys}}$ under~\eqref{eq:metric_g_AB} via integration by parts ($g(\delta A_{\mathrm{phys}}, \mathcal{J}D_{A_0}\chi) = 2\alpha\oint_{\partial\mathcal{M}}\Tr(\delta A_{\mathrm{phys}}\,\chi) = 0$ even though $\delta A_{\mathrm{phys}}|_{\partial\mathcal{M}} \neq 0$), and puts the same Dirichlet boundary condition on both $\lambda$ and $\chi$ so that $\det'(D_{A_0}^\dagger D_{A_0})$ cancels identically in~\eqref{eq:Hodge_Jacobians}.} and $\delta A_{\mathrm{phys}} \in T_{[A_0]}\mathcal{M}_f$ satisfies both the linearized flatness condition $D_{A_0}\delta A_{\mathrm{phys}} = 0$ and the background gauge condition $D_{A_0}^\dagger \delta A_{\mathrm{phys}} = 0$ (where $D_{A_0}^\dagger$ is the adjoint of $D_{A_0}$ with respect to $g$). Therefore, $\delta A_\perp = D_{A_0}\lambda + \mathcal{J}D_{A_0}\chi$ spans both the pure gauge ($D_{A_0}\lambda$) and non-flat ($\mathcal{J}D_{A_0}\chi$) directions.

Because the three sectors in~\eqref{eq:Hodge_decomp} are mutually orthogonal under $g$, the functional measure factorizes as $\mathcal{D}A = \mathcal{D}A_{\mathrm{phys}}\,\mathcal{D}[D_{A_0}\lambda]\,\mathcal{D}[\mathcal{J}D_{A_0}\chi]$, where $\mathcal{D}A_{\mathrm{phys}} = \sqrt{\det g_{ab}(t)}\,\prod_a dt^a$. Expanding the curvature to first order gives $F[A_0 + \delta A_\perp] = D_{A_0}\delta A_\perp = D_{A_0}(\mathcal{J}D_{A_0}\chi) = -\mathcal{J}(D_{A_0}^\dagger D_{A_0}\chi)$ (since $D_{A_0}^2\lambda = [F[A_0], \lambda] = 0$ and the adjoint derivative on 1-forms $D_{A^0}^\dagger = -\mathcal{J} D_{A^0}\mathcal{J}$). Changing variables from $(D_{A_0}\lambda, \mathcal{J}D_{A_0}\chi)$ to $(\lambda, \chi)$ produces the functional Jacobians
\begin{align}
    \mathcal{D}[D_{A_0}\lambda] &= \det'(D_{A_0}^\dagger D_{A_0})^{1/2}\,\mathcal{D}\lambda, \notag\\
    \mathcal{D}[\mathcal{J}D_{A_0}\chi] &= \det'(D_{A_0}^\dagger D_{A_0})^{1/2}\,\mathcal{D}\chi, \notag\\
    \Delta[D_{A_0}\delta A_\perp] &= \det'(D_{A_0}^\dagger D_{A_0})^{-1}\,\Delta[\chi].
    \label{eq:Hodge_Jacobians}
\end{align}
All three functional determinants cancel identically for this common Dirichlet scalar domain (analogous to the triviality of Ray-Singer analytic torsion on closed even dimensional manifolds~\cite{Witten1991, BlauThompson1991}; see~\cite{StanfordWitten2019} for the case with boundaries), yielding,
\begin{align}
    \frac{1}{\mathrm{Vol}(G_0)}\int \mathcal{D}A\,\Delta[F]
    &= \left(\frac{1}{\mathrm{Vol}(G_0)}\int \mathcal{D}\lambda\right)\left(\int \mathcal{D}\chi\,\Delta[\chi]\right)\mathcal{D}A_{\mathrm{phys}} \notag\\
    &\propto \int_{\textcolor{editcolor}{\mathcal{M}_f}} \sqrt{\det g_{ab}(t)}\prod_a dt^a.
    \label{eq:measure_sqrt_detg}
\end{align}
Note that the Hodge decomposition implements the background gauge fixing $D_{A_0}^\dagger \delta A_{\mathrm{phys}} = 0$ automatically; one would obtain the exact same result by inserting the Faddeev-Popov identity $1 = \int_{G_0}\mathcal{D}\lambda\,\Delta[D_{A_0}^\dagger(\delta A_\perp + D_{A_0}\lambda)]\det'(D_{A_0}^\dagger D_{A_0})$ explicitly.

We now express $\sqrt{\det g_{ab}(t)}$ directly in terms of the Pfaffian of $\Omega_{ab}(t)$. Expanding the coordinate tangent vector $\partial/\partial t^a$ at $[A_0] \in \textcolor{editcolor}{\mathcal{M}_f}$ in the functional basis $\{\delta/\delta A_\mu(x)\}$,
\begin{align}
    \frac{\partial}{\partial t^a} = \int_{\mathcal{M}} d^2x \left(\frac{\partial A_\mu^0(x; t)}{\partial t^a}\right)\frac{\delta}{\delta A_\mu(x)},
\end{align}
its associated $\mathfrak{sl}(2,\mathbb{R})$ valued 1-form\footnote{That is, a 1-form on the spacetime $\mathcal{M}$ and a tangent vector's component on $\mathcal{M}_f$.} is $v_a := \delta A \cdot \frac{\partial}{\partial t^a} = \frac{\partial A_\mu^0(x; t)}{\partial t^a}\,dx^\mu \in T_{[A_0]}\mathcal{M}_f$. Then, the matrix components of $g$ and $\Omega$ in this coordinate basis are,
\begin{align}
    g_{ab}(t) = 2\alpha\int_{\mathcal{M}} \Tr(v_a \wedge *T v_b), \qquad
    \Omega_{ab}(t) = 2\alpha\int_{\mathcal{M}} \Tr(v_a \wedge v_b).
    \label{eq:gab_Omegaab}
\end{align}
Importantly, {\color{editcolor}when no Dirichlet boundary condition fixes $\delta A_u|_{\partial\mathcal{M}} = 0$,} the structure $\mathcal{J} = *T$ preserves the tangent space $T_{[A_0]}\mathcal{M}_f$. That is. by~\eqref{eq:metric_g_AB}, the gauge condition $D_{A_0}^\dagger \sigma = 0$ is equivalent to $D_{A_0}(\mathcal{J}\sigma) = 0$, so for any $\sigma \in T_{[A_0]}\mathcal{M}_f$ (satisfying $D_{A_0}\sigma = 0$ and $D_{A_0}(\mathcal{J}\sigma) = 0$), the image $\mathcal{J}\sigma$ satisfies both $D_{A_0}(\mathcal{J}\sigma) = 0$ and $D_{A_0}(\mathcal{J}^2\sigma) = -D_{A_0}\sigma = 0$. Hence we may expand $\mathcal{J}v_b = \sum_c \mathcal{J}^c{}_b\,v_c$ within the basis $\{v_a\}$. Kähler compatibility~\eqref{eq:metric_g_AB} then reads in matrix form
\begin{align}
    g_{ab} = \Omega(v_a, \mathcal{J}v_b) = \sum_c \Omega_{ac}\mathcal{J}^c{}_b = (\Omega\mathcal{J})_{ab}.
\end{align}
Since $\mathcal{J}^2 = -\mathbbm{1}$ \textcolor{editcolor}{whenever} $T_{[A_0]}\mathcal{M}_f$ \textcolor{editcolor}{is even dimensional}, we have $\det\mathcal{J} = +1$, and therefore
\begin{align}
    \det g_{ab}(t) = \det\Omega_{ab}(t) = \big(\operatorname{Pf}\Omega_{ab}(t)\big)^2 \qquad \Longrightarrow \qquad \sqrt{\det g_{ab}(t)} = \big|\operatorname{Pf}\Omega_{ab}(t)\big|.
    \label{eq:sqrt_detg_Pf}
\end{align}
Every dependence on the auxiliary 2D metric and $T$ has thus dropped out.

{\color{editcolor}
What happens if we try to apply~\eqref{eq:Hodge_decomp}-\eqref{eq:sqrt_detg_Pf} directly to the naive fixed neck Dirichlet integral~\eqref{eq:Z_1}? Just as the naive quartic rim action ran into two distinct failures in Section~\ref{sec:naive_rim}, the fixed neck Dirichlet setup~\eqref{eq:Dirichlet_neck} fails both requirements behind~\eqref{eq:sqrt_detg_Pf}:
\begin{enumerate}
    \item \textbf{Odd dimensionality and the unquotiented neck twist $s$.} With a Fourier mode cutoff $K$, the rim connection $a(u)$ has $2K$ nonzero modes and a single zero mode, each taking values in $\mathfrak{sl}(2,\mathbb{R})$, giving $6K + 3$ real degrees of freedom; fixing the hyperbolic holonomy conjugacy class $[M_b]$ imposes one scalar constraint ($\Tr\,\mathcal{P}\exp\oint a = 2\cosh(b/2)$ for the trumpet), leaving $2N := 6K + 2$ (even) rim modes. However, because Case~4 showed that the rigid neck twist $H = \{e^{s L_0}\}$ is a physical symmetry under Dirichlet BC rather than a redundancy, $\mathrm{Vol}(H)$ does not divide~\eqref{eq:Z_1}. Modulo $G_0$ (whose elements satisfy $h|_{r_N} = h|_{r_R} = \mathbbm{1}$), the open radial Wilson line $G(r_R, u)$ connecting $r_N$ to $r_R$ is strictly $G_0$ invariant, while shifting it by $e^{-s L_0}$ requires $h(r_N) = e^{s L_0} \notin G_0$. The naive Dirichlet flat moduli space $\mathcal{F}_{\mathrm{Dirichlet}}/G_0$ therefore keeps this single unpaired twist $s \in \mathbb{R}$ on top of the $6K + 2$ rim modes, giving an odd total dimension $6K + 3$. On an odd dimensional tangent space $\mathcal{J}^2 = -\mathbbm{1}$ cannot act (the space is not closed under the action of $\mathcal{J}$), the Atiyah-Bott 2-form $\Omega$ at fixed $b$ is degenerate along $\partial_s$, and $\operatorname{Pf}\Omega$ cannot even be defined.

    \item \textbf{Incompatibility of $\delta A_u|_{r_N} = 0$ with $\mathcal{J} = *T$.} Even if one manually drops the twist $s$ to pass to the $2N$ dimensional fixed holonomy rim space, the derivation of~\eqref{eq:sqrt_detg_Pf} requires $\mathcal{J} = *T$ to preserve $T_{[A_0]}\mathcal{M}_f$ (and the Hodge splitting~\eqref{eq:Hodge_decomp}). Because the Hodge star $*$ exchanges $dr \leftrightarrow du$, $\mathcal{J}$ maps a variation obeying the Dirichlet condition $\delta A_u|_{r_N} = 0$ to one with $(\mathcal{J}\delta A)_u|_{r_N} = T(\delta A_r)|_{r_N} \neq 0$, violating the neck boundary condition. Similarly, the non-flat Hodge piece $\mathcal{J}D_{A_0}\chi$ with $\chi|_{\partial\mathcal{M}} = 0$ leaves the Dirichlet subspace. As a result, $\mathcal{J}v_b$ cannot be expanded within $\{v_a\}$, and the auxiliary 2D metric fails to cancel out of $\sqrt{\det g_{ab}}$.
\end{enumerate}

Both problems originate purely from artificially pinning $A_u$ at an inner neck boundary, rather than from the fixed $b$ rim sector itself. As we will show in Section~\ref{sec:dynamical_neck}, promoting $b$ to a dynamical variable resolves them step by step. A local mixed boundary condition at the neck (Sections~\ref{sec:extended_symmetries}-\ref{sec:extended_symplectic}) immediately cures the first obstruction by turning $H$ into a gauge redundancy, while eliminating the interior neck altogether on the hybrid double trumpet of Section~\ref{sec:hybrid_double_trumpet} leaves no Dirichlet condition on $A_u$ at either boundary, so both~\eqref{eq:Hodge_decomp} and~\eqref{eq:sqrt_detg_Pf} hold identically on an even dimensional flat moduli space of dimension $4N+2$ (two fixed holonomy rims of dimension $2N$ each, plus the dynamical neck pair $(b,s)$).

Importantly, the double trumpet measure to be derived in Section~\ref{sec:hybrid_double_trumpet} factorizes into the dynamical neck piece times an independent single rim integral over the $2N$ dimensional fixed holonomy slice $\mathcal{M}_f[M_b]$ (with the twist $H$ factored out). Rather than starting directly with the larger $(4N+2)$ dimensional space, it is therefore convenient to isolate this universal fixed $b$ rim building block first. Writing the DS constraint $a^+ = 1$ explicitly as a delta functional $\Delta[a^+ - 1]$ and absorbing all field independent constants into $\mathcal{N}_2$, we take our reduced fixed-$b$ integral to be,
}

\begin{align}
    Z(\beta, b) = \frac{\mathcal{N}_2}{\mathrm{Vol}(LN_-)} \int_{\mathcal{M}_f[M_b]} \left(\prod_{a=1}^{2N} dt^a\right) \big|\operatorname{Pf}\Omega_{ab}(t)\big|\,\Delta[a^+ - 1]\,e^{-S_{\partial\Sigma_{\mathrm{Rim}}}[q_{\mathrm{DS}}]}.
    \label{eq:Z_2}
\end{align}
and reduce it completely in the remainder of this section and Section~\ref{sec:riccati_linearization} before embedding it into Section~\ref{sec:dynamical_neck}.

\subsection{Radial Parallel Transport and Collapse to the Rim}
\label{sec:radial_transport}

In the background gauge $D_{A_0}^\dagger v_a = 0$, the tangent 1-forms $v_a$ are difficult to write down explicitly. Fortunately, as we show in Appendix~\ref{app:G0_invariance}, the Atiyah-Bott symplectic form $\Omega$ on flat connections is strictly invariant under proper bulk gauge transformations $G_0$. We are therefore free to evaluate $\Omega_{ab}(t)$ using a much simpler representative of each equivalence class $[A_0] \in \mathcal{M}_f[M_b]$: radial parallel transport from the neck.

\subsubsection{Radial Parallel-Transport Parametrization}
Because $F = 0$, parallel transport is path independent within a given homotopy class. Define the radial open Wilson line $G(r, u) \in \mathrm{SL}(2,\mathbb{R})$ as the solution to
\begin{align}
    \partial_r G(r, u) = G(r, u)\,A_r(r, u), \qquad G(r_N, u) = \mathbbm{1},
    \label{eq:radial_Wilson_ODE}
\end{align}
so that $A_r(r, u) = G^{-1}\partial_r G$. Defining $\tilde{A}_u(r, u) := G A_u G^{-1} - (\partial_u G) G^{-1}$, the flatness equation $F_{ru} = 0$ implies $\partial_r \tilde{A}_u(r, u) = 0$. Evaluating $\tilde{A}_u$ at the neck $r = r_N$ (where $G(r_N, u) = \mathbbm{1}$) gives $\tilde{A}_u(r, u) = A_N(u)$, and solving for $A_u$ yields the flat connection representative:
\begin{align}
    A_0(r, u) = G^{-1}(A_N\,du)G + G^{-1}dG = \big(G^{-1}A_N G + G^{-1}\partial_u G\big)du + (G^{-1}\partial_r G)\,dr.
    \label{eq:radial_parallel_transport}
\end{align}

To match the asymptotic scaling on the rim \eqref{eq:radial_stripping} ($A_u(r_R, u) = \epsilon^{L_0} a(u) \epsilon^{-L_0}$ with $\epsilon = e^{-r_R}$), we strip off the radial factor from $G$ at the rim by decomposing,
\begin{align}
    G(r_R, u) = g(u)\,e^{r_R L_0} = g(u)\,\epsilon^{-L_0},
    \label{eq:G_rim_stripping}
\end{align}
where $g(u)$ is $O(1)$ and periodic on $S^1_\beta$ (since $A_r(r, u)$ is periodic), $g \in LG := C^\infty(S^1_\beta, \mathrm{SL}(2,\mathbb{R}))$. Substituting~\eqref{eq:G_rim_stripping} into~\eqref{eq:radial_parallel_transport} at $r = r_R$ ($dr = 0$) cancels the $\epsilon^{\pm L_0}$ factors and gives the $O(1)$ rim connection directly in terms of $g(u)$:
\begin{align}
    a(u) = g(u)^{-1} A_N g(u) + g(u)^{-1}\partial_u g(u).
    \label{eq:parallel_transport_a}
\end{align}

Notice that~\eqref{eq:parallel_transport_a} introduces a parametrization redundancy. Under a $u$ independent left multiplication $g(u) \mapsto h\,g(u)$ ($\partial_u h = 0$), the rim connection $a(u)$ is unchanged whenever $h$ commutes with $A_N$, i.e., $h \in \Stab_G(A_N) =: H$. For the fixed hyperbolic neck $A_N = \frac{b}{\beta}L_0$ ($b > 0$), the stabilizer is the subgroup
\begin{align}
    H = \left\{ \pm e^{s L_0} : s \in \mathbb{R} \right\} \cong \mathbb{R}\times\mathbb{Z}_2.
    \label{eq:stabilizer_H}
\end{align}
To avoid over counting {\color{editcolor}the rim connections $a(u)$ inside the fixed $b$ building block~\eqref{eq:Z_2}}, we quotient by this left redundancy within the zero winding (connected to identity) sector of $LG$,\footnote{Because $G(r, u)$ evolves from $G(r_N, u) = \mathbbm{1}$, the rim loop $g(u)$ is continuously contractible to the identity and carries zero $\mathrm{SL}(2,\mathbb{R})$ winding around $S^1_\beta$. (Higher winding components of $LG$ at the same hyperbolic holonomy belong to distinct topological sectors~\cite{Witten1988, BlauYoumans2024} which cannot be reached from $G(r_N, u) = \mathbbm{1}$ and we exclude here.) From now on, we write $LG/H$ as shorthand for the left quotient $H\backslash LG$, since $H$ acts on the left.} giving the one to one identification $\mathcal{M}_f[M_b] \cong LG/H$, under which the local coordinates $t^a$ on $\mathcal{M}_f[M_b]$ directly parametrize equivalence classes $[g](u; t) \in LG/H$.{\color{editcolor} The dynamics of the $H$ twist coordinate $s$ itself will be restored explicitly when we promote $b$ in Section~\ref{sec:dynamical_neck}.}

\subsubsection{Evaluating $\Omega_{ab}(t)$ and Switching to the $\xi$-Frame}
We now compute $v_a = \partial A_0 / \partial t^a$ on the representative~\eqref{eq:radial_parallel_transport}. At fixed neck length ($\partial A_N / \partial t^a = 0$), define the $\mathfrak{sl}(2,\mathbb{R})$ valued function $z_a(r, u; t) := G^{-1}\frac{\partial G}{\partial t^a}$. Using $\frac{\partial G^{-1}}{\partial t^a} = -z_a G^{-1}$, differentiating~\eqref{eq:radial_parallel_transport} gives
\begin{align}
    v_a(r, u; t) = \frac{\partial A_0}{\partial t^a}
    &= -z_a G^{-1}(A_N\,du)G + G^{-1}(A_N\,du)G z_a - z_a G^{-1}dG + G^{-1}d(G z_a) \notag\\
    &= dz_a + \big[G^{-1}(A_N\,du)G + G^{-1}dG,\, z_a\big] = D_{A_0} z_a.
    \label{eq:calculation_va}
\end{align}
This does not contradict the elimination of $G_0$: although $v_a = D_{A_0}z_a$ takes the local form of an infinitesimal gauge variation, $z_a$ does not vanish on the outer rim. Specifically, $G(r_N, u) = \mathbbm{1}$ implies $z_a(r_N, u; t) = 0$ at the neck, whereas~\eqref{eq:G_rim_stripping} gives at the rim
\begin{align}
    z_a(r_R, u; t) = \epsilon^{L_0}\!\left(g^{-1}\frac{\partial g}{\partial t^a}\right)\epsilon^{-L_0} =: \epsilon^{L_0}\xi_a(u; t)\,\epsilon^{-L_0} \neq 0.
    \label{eq:za_rim}
\end{align}
Every tangent mode $v_a$ is therefore a genuine large gauge transformation acting nontrivially on the outer rim (corresponding to the physical rim fluctuations in the first subcase of Case~3 in Section~\ref{sec:most_general_lambda}).

Substituting $v_a = D_{A_0} z_a$ into~\eqref{eq:gab_Omegaab} and using,
\begin{equation}
    d\Tr(z_a D_{A_0} z_b) = \Tr(D_{A_0} z_a \wedge D_{A_0} z_b) + \Tr(z_a D_{A_0}^2 z_b),
\end{equation} together with flatness ($D_{A_0}^2 z_b = [F[A_0], z_b] = 0$), Stokes' theorem on $\mathcal{M} = [r_N, r_R] \times S^1_\beta$ (orientation $dr \wedge du$) collapses the 2D integral onto the boundaries.
\begin{align}
    \Omega_{ab}(t)
    &= 2\alpha\int_{\mathcal{M}} \Tr(D_{A_0} z_a \wedge D_{A_0} z_b)
     = 2\alpha\oint_{\mathrm{Rim}} du\,\Tr(z_a D_{A_0} z_b) - 2\alpha\oint_{\mathrm{Neck}} du\,\Tr(z_a D_{A_0} z_b) \notag\\
    &= 2\alpha\oint_{\mathrm{Rim}} du\,\Tr(\xi_a D_a \xi_b)
     = 2\alpha\oint_{\mathrm{Rim}} du\,\Tr\!\left(\xi_a \frac{\partial a(u; t)}{\partial t^b}\right),
    \label{eq:Symplectic_form_delt}
\end{align}
where the neck term vanishes by $z_a(r_N) = 0$, the $\epsilon^{\pm L_0}$ factors cancel by cyclicity of the trace, and the last equality uses $D_a \xi_b = \partial_u \xi_b + [a, \xi_b] = \frac{\partial a}{\partial t^b}$ (obtained by restricting $v_b = D_{A_0}z_b = \frac{\partial A_0}{\partial t^b}$ to $r = r_R$).

Evaluating $\operatorname{Pf}\Omega_{ab}(t)$ directly in the coordinate basis $\{\partial/\partial t^a\}$ is still cumbersome. Instead, we pass to what is called left-invariant Maurer-Cartan 1-form $\xi := g^{-1}\delta g$, which defines a linear isomorphism $\xi : T_{[g]}(LG/H) \to V_g := \operatorname{Lie}(LG)/\mathbb{R}\chi_0$ (with $\chi_0 := g^{-1}L_0 g$ representing the constant $H$ shift $g \mapsto e^{s(t)L_0}g$). Since $\chi_0 = g(t)^{-1}L_0 g(t)$ depends on $t$, the quotient space $V_g = \mathrm{Lie}(LG)/\mathbb{R}\chi_0$ varies with $t$. Fixing a $t$ independent Fourier basis of the full algebra $\mathrm{Lie}(LG)$ (dimension $6K+3 := 2N+1$ for $K$ Fourier modes),\footnote{As is standard in continuum 2D BF reductions~\cite{Witten1991, SaadShenkerStanford2019}, the cutoff $K$ serves here purely for mode counting and checking even dimensionality. Since a sharp Fourier truncation is not closed under finite $\mathrm{Ad}_{h^{-1}}$ loop multiplication (which mixes mode $K$ with higher modes), the change of variables~\eqref{eq:measure_relation_frames}, \eqref{eq:measure_in_omega} and the Haar invariance in Appendix~\ref{app:frame_change} should be understood as formal continuum path integral manipulations, with the resulting infinite mode products evaluated via Riemann zeta regularization in Sections~\ref{sec:JT_benchmark}--\ref{sec:QM_measure}.} we pick a basis $\{T_A(t)\}_{A=1}^{2N}$ of $V_g$ normalized so that the change of basis matrix from that fixed basis to $\{\chi_0(t), T_1(t), \dots, T_{2N}(t)\}$ has unit determinant. Expanding $\xi = \sum_A T_A \otimes \xi^A$ then defines a vielbein type matrix $E^A{}_a(t)$ via $\xi_a = E^A{}_a(t) T_A$ and $\xi^A = E^A{}_a(t)\,\delta t^a$. Under this frame change, $\Omega_{ab}(t) = E^A{}_a \Omega_{AB}(\xi) E^B{}_b$ with
\begin{equation}
\Omega_{AB}(\xi) = 2\alpha \oint_{\mathrm{Rim}} du\,\mathrm{Tr}(T_A D_a T_B).
\label{eq:Symplectic_form_xi}
\end{equation}
By the standard Pfaffian identity $\mathrm{Pf}(E^T M E) = \det(E)\,\mathrm{Pf}(M)$, the measure transforms as
\begin{equation}
\left|\mathrm{Pf}\,\Omega_{ab}(t)\right| \prod_{a=1}^{2N} dt^a
= \left|\mathrm{Pf}\,\Omega_{AB}(\xi)\right| \left|\det E(t)\right| \prod_{a=1}^{2N} dt^a
= \left|\mathrm{Pf}\,\Omega_{AB}(\xi)\right| \mathcal{D}[\xi], \label{eq:measure_relation_frames}
\end{equation}
where $\mathcal{D}[\xi] := \bigwedge_{A=1}^{2N} \xi^A$ is the canonical right $LG$ invariant Haar measure on the space $LG/H$ (more precisely $H\backslash LG$, since $H$ acts on the left; see Appendix~\ref{app:frame_change} for the explicit bundle diagram and proof of this right invariance). The partition function~\eqref{eq:Z_2} thus becomes
\begin{align}
    Z(\beta, b) = \frac{\mathcal{N}_2}{\mathrm{Vol}(LN_-)} \int_{LG/H} \mathcal{D}[\xi]\,\big|\operatorname{Pf}\Omega(\xi)\big|\,\Delta[a^+ - 1]\,e^{-S_{\partial\Sigma_{\mathrm{Rim}}}[q_{\mathrm{DS}}]}.
    \label{eq:Z_3}
\end{align}

\subsection{Eliminating the $LN_-$ Redundancy and Reduction to $\Omega_\varepsilon$}
\label{sec:LN_minus_reduction}

We now gauge fix the residual $LN_-$ redundancy established in Case~2 of Section~\ref{sec:most_general_lambda}. From~\eqref{eq:LN_minus_action}, $X_\mu a^0 = 2\mu a^+ = 2\mu$ on the constraint surface $a^+ = 1$, so $a^0(u) = 0$ is a complete, global gauge slice ($\mu = 0$). Setting $\mathcal{F}[a^0](\mu) := a^0(\mu) = 0$ gives $\frac{\delta\mathcal{F}}{\delta\mu} = 2a^+ = 2$, yielding the Faddeev-Popov identity
\begin{align}
    1 = \int \mathcal{D}\mu\,\det(2\mathbbm{1})\,\Delta[a^0(\mu)].
    \label{eq:FP_LN_minus}
\end{align}
Because the Haar measure $\mathcal{D}[\xi]$, the symplectic form $\Omega(\xi)$ (under $D_a \mapsto h^{-1}D_a h$, $T_A \mapsto h^{-1}T_A h$), the constraint $\Delta[a^+ - 1]$, and the rim action $S_{\partial\Sigma_{\mathrm{Rim}}}[q_{\mathrm{DS}}]$ are all strictly invariant under $LN_-$, inserting~\eqref{eq:FP_LN_minus} into~\eqref{eq:Z_3} and performing an inverse $LN_-$ transformation factors out $\int \mathcal{D}\mu = \mathrm{Vol}(LN_-)$, canceling the denominator cleanly. Absorbing the field independent determinant $\det(2\mathbbm{1})$ into the normalization constant $\mathcal{N}_3$, we obtain
\begin{align}
    Z(\beta, b) = \mathcal{N}_3 \int_{LG/H} \mathcal{D}[\xi]\,\big|\operatorname{Pf}\Omega(\xi)\big|\,\Delta[a^+ - 1]\,\Delta[a^0]\,e^{-S_{\partial\Sigma_{\mathrm{Rim}}}[q_{\mathrm{DS}}]}.
    \label{eq:Z_4}
\end{align}

\subsubsection{Changing Frames to $(\varepsilon, \rho, \eta)$ and Evaluating the Delta Functionals}
To integrate out the delta functionals $\Delta[a^+ - 1]\,\Delta[a^0]$ cleanly, we shall switch from the frame $\xi = (\xi^+, \xi^0, \xi^-)$ to a frame aligned with $\delta a^+$ and $\delta a^0$. From $\delta a = D_a\xi = \partial_u\xi + [a, \xi]$ evaluated on the slice $a^+ = 1$, $a^0 = 0$, the component relations~\eqref{eq:Variation_ab_under_Xlambda} yield
\begin{align}
    \rho := \delta a^+ &= (\xi^+)' + \xi^0, \notag\\
    \eta := \delta a^0 &= (\xi^0)' + 2\xi^- - 2a^-\xi^+, \notag\\
    \delta a^- &= (\xi^-)' - a^-\xi^0.
    \label{eq:delta_a_from_xi}
\end{align}

Why do we use $\varepsilon := \xi^+$ rather than $\delta a^-$ as our third frame variable? Fixing the holonomy conjugacy class $[M_b]$ imposes a single constraint among the $6K + 3$ modes of $a(u)$. Written directly in terms of $a^-(u)$, this constraint ($\Tr\,\mathcal{P}\exp\oint a = 2\cosh(b/2)$) is nonlinear and nonlocal across the Fourier modes. By contrast, in the $\xi$ basis the exact same 1 dimensional reduction is the \emph{linear} quotient $\xi \sim \xi + c\chi_0$ by the stabilizer $H$: since $D_a\chi_0 = 0$, this shift satisfies $\delta a = 0$ (hence $\rho = \eta = 0$) and lives entirely in the $\varepsilon$ direction defined here. Choosing $\omega := (\varepsilon, \rho, \eta)$ therefore keeps all $2K + 1$ Fourier modes of $\rho = \delta a^+$ and $\eta = \delta a^0$ completely unconstrained, while cleanly isolating the $2K$ reduced modes inside $\varepsilon$.

The linear transformation $\omega = M\xi$ is lower triangular with constant diagonal entries:
\begin{align}
    \begin{pmatrix} \varepsilon \\ \rho \\ \eta \end{pmatrix}
    = \begin{pmatrix}
        1 & 0 & 0 \\
        \partial_u & 1 & 0 \\
        -2a^- & \partial_u & 2
      \end{pmatrix}
      \begin{pmatrix} \xi^+ \\ \xi^0 \\ \xi^- \end{pmatrix},
\end{align}
and inverts algebraically to,
\begin{align}
    \xi^+ = \varepsilon, \qquad
    \xi^0 = \rho - \varepsilon', \qquad
    \xi^- = \frac{1}{2}\varepsilon'' + a^-\varepsilon - \frac{1}{2}\rho' + \frac{1}{2}\eta.
    \label{eq:xi_inverted}
\end{align}
By the exact frame change rule in \eqref{eq:measure_relation_frames}, the Jacobian $|\det M|$ cancels identically between $\mathcal{D}[\xi]$ and $|\operatorname{Pf}\Omega(\xi)|$, giving
\begin{align}
    \mathcal{D}[\xi]\,\big|\operatorname{Pf}\Omega(\xi)\big|
    = \mathcal{D}[\omega]\,\big|\operatorname{Pf}\Omega(\omega)\big|
    = \mathcal{D}\varepsilon\,\mathcal{D}a^+\,\mathcal{D}a^0\,\big|\operatorname{Pf}\Omega(\omega)\big|.
    \label{eq:measure_in_omega}
\end{align}

Next, we express $\Omega(\xi_1, \xi_2) = 2\alpha\oint_{\mathrm{Rim}} du\,\Tr(\xi_1\,\delta_2 a)$ directly in terms of $\omega = (\varepsilon, \rho, \eta)$. Using the trace identities~\eqref{eq:sl2_traces},
\begin{align}
    \Tr(\xi_1\,\delta_2 a) = -\xi_1^+\delta_2 a^- + \frac{1}{2}\xi_1^0\delta_2 a^0 - \xi_1^-\delta_2 a^+.
\end{align}
Substituting~\eqref{eq:xi_inverted} into $\delta_2 a^- = (\xi_2^-)' - a^-\xi_2^0$ produces
\begin{align}
    \delta_2 a^- = -L_q\varepsilon_2 - \frac{1}{2}\rho_2'' - a^-\rho_2 + \frac{1}{2}\eta_2',
    \label{eq:delta2_a_minus}
\end{align}
where $L_q = L_{q_{\mathrm{DS}}}|_{a^0=0} = -\frac{1}{2}\partial_u^3 - 2a^-\partial_u - (a^-)' = -\frac{1}{2}\partial_u^3 + 2q\partial_u + q'$. Inserting~\eqref{eq:xi_inverted} and~\eqref{eq:delta2_a_minus} into $\Tr(\xi_1\,\delta_2 a)$ yields
\begin{align}
    \Tr(\xi_1\,\delta_2 a)
    &= \varepsilon_1\!\left(L_q\varepsilon_2 + \frac{1}{2}\rho_2'' + a^-\rho_2 - \frac{1}{2}\eta_2'\right)
     + \frac{1}{2}(\rho_1 - \varepsilon_1')\eta_2 \notag\\
    &\quad - \left(\frac{1}{2}\varepsilon_1'' + a^-\varepsilon_1 - \frac{1}{2}\rho_1' + \frac{1}{2}\eta_1\right)\rho_2.
\end{align}
Integrating around $S^1_\beta$, all cross terms between $\varepsilon$ and $(\rho, \eta)$ cancel identically upon integration by parts ($\oint\varepsilon_1\rho_2'' = \oint\varepsilon_1''\rho_2$ and $-\oint\varepsilon_1\eta_2' = \oint\varepsilon_1'\eta_2$), leaving a strictly block diagonal symplectic form:
\begin{align}
    \Omega(\omega_1, \omega_2)
    = \underbrace{2\alpha\oint_{\mathrm{Rim}} du\,\varepsilon_1 L_q\varepsilon_2}_{=:\;\Omega_\varepsilon(\varepsilon_1, \varepsilon_2)}
    + \underbrace{\alpha\oint_{\mathrm{Rim}} du \begin{pmatrix} \rho_1 & \eta_1 \end{pmatrix}
      \begin{pmatrix} -\partial_u & 1 \\ -1 & 0 \end{pmatrix}
      \begin{pmatrix} \rho_2 \\ \eta_2 \end{pmatrix}}_{=:\;\Omega_\perp((\rho_1,\eta_1),\,(\rho_2,\eta_2))}.
    \label{eq:Omega_block_diag}
\end{align}

Because of this block diagonal structure, the Pfaffian factorizes  as $|\operatorname{Pf}\Omega(\omega)| = |\operatorname{Pf}\Omega_\varepsilon|\,|\operatorname{Pf}\Omega_\perp|$. Remarkably, the transverse block $\Omega_\perp$ is strictly independent of $a^-(u)$ and has constant Pfaffian $|\operatorname{Pf}\Omega_\perp| = \det(\alpha\mathbbm{1})$. Performing the unconstrained integrals over $\mathcal{D}a^+\,\mathcal{D}a^0$ against $\Delta[a^+ - 1]\,\Delta[a^0]$ sets $a^+ = 1$ and $a^0 = 0$ (so $q_{\mathrm{DS}} = -a^- = q$), and absorbing the constant factor $|\operatorname{Pf}\Omega_\perp|$ into $\tilde{\mathcal{N}}$ yields the Drinfeld-Sokolov reduced path integral:
\begin{align}
    Z(\beta, b) = \tilde{\mathcal{N}} \int_{\mathcal{M}_{\mathrm{DS}}[M_b]} \mathcal{D}\varepsilon\,\big|\operatorname{Pf}\Omega_\varepsilon\big|\,e^{-S_{\partial\Sigma_{\mathrm{Rim}}}[q]},
    \label{eq:Z_5}
\end{align}
where
\begin{align}
    \mathcal{M}_{\mathrm{DS}}[M_b] = \left\{ [g] \in LG/H : a^+ = 1,\; a^0 = 0 \right\}, \qquad
    \Omega_\varepsilon(\varepsilon_1, \varepsilon_2) = 2\alpha\oint_{\mathrm{Rim}} du\,\varepsilon_1 L_q \varepsilon_2,
    \label{eq:Omega_DS}
\end{align}
and $S_{\partial\Sigma_{\mathrm{Rim}}}[q] = \frac{k\gamma}{2}\oint du\,(q(u) - m^2)^2$. Note that $\Omega_\varepsilon$ {is precisely the Kirillov-Kostant-Souriau / Stanford-Witten symplectic form on the Virasoro coadjoint orbit}~\cite{Kirillov1981, Witten1988, AlekseevShatashvili1989, StanfordWitten2017}.

\section{Developing Map, Miura-Riccati Linearization, and Exact \\Benchmarks}
\label{sec:riccati_linearization}

After the Drinfeld--Sokolov reduction ($a^+ = 1$, $a^0 = 0$), every point in $\mathcal{M}_{\mathrm{DS}}[M_b]$ corresponds to a periodic $2\times 2$ Hill connection with hyperbolic holonomy $[M_b]$. In this section, we construct the associated developing map $F(u)$ and boundary time $\tau(u)$ to establish the standard isomorphism $\mathcal{M}_{\mathrm{DS}}[M_b] \cong \widetilde{\operatorname{Diff}}^+(S^1)/H$~\cite{Kirillov1981, Witten1988, AlekseevShatashvili1989}. We then deviate from the usual Schwarzian treatment by introducing a Miura-Riccati variable $\phi(u)$, which simultaneously maps the quadratic rim action into $\phi^4$ form and brings the symplectic form $\Omega_\varepsilon$ into exact Darboux form. As an immediate consistency check, this yields a short Gaussian evaluation of the pure JT trumpet partition function without invoking localization, calibrating the overall measure normalization before we convert to the canonical quantum mechanical measure.

\subsection{Hill's Equation, Developing Map, and the $\operatorname{Diff}(S^1)/H$ Orbit}
\label{sec:developing_map}

To connect the gauge field holonomy $[M_b]$ directly to the monodromy of a second order scalar differential equation, we start from the rim parallel transport relation~\eqref{eq:parallel_transport_a}, rewritten as
\begin{align}
    \partial_u g(u) + A_N g(u) = g(u)\,a(u).
    \label{eq:boundary_Wilson_g}
\end{align}
To absorb the constant neck connection $A_N = \frac{b}{\beta}L_0$, we define the boundary Wilson line $\psi(u) \\:= e^{A_N u}g(u) \in \mathrm{SL}(2,\mathbb{R})$, namely
\begin{align}
    \psi(u) = \begin{pmatrix} e^{\frac{bu}{2\beta}} & 0 \\ 0 & e^{-\frac{bu}{2\beta}} \end{pmatrix} g(u),
    \qquad
    \partial_u\psi(u) = e^{A_N u}\big(A_N g(u) + \partial_u g(u)\big) = \psi(u)\,a(u).
    \label{eq:Hill_matrix_eqn}
\end{align}
Because $g(u) \in LG$ is periodic ($g(u + \beta) = g(u)$), $\psi(u)$ is quasi-periodic under $u \mapsto u + \beta$ with monodromy equal to the fixed neck holonomy representative given in ~\eqref{eq:holonomy_Mb}:
\begin{align}
    \psi(u + \beta) = e^{A_N \beta}\psi(u) = M_b\,\psi(u), \qquad M_b = \operatorname{diag}\!\left(e^{b/2},\, e^{-b/2}\right).
    \label{eq:psi_monodromy}
\end{align}

On the Drinfeld-Sokolov slice ($a^+ = 1$, $a^0 = 0$, $a^- = -q(u)$), the matrix~\eqref{eq:matrix_decomposition} takes the Hill form $a(u) = \begin{pmatrix} 0 & q(u) \\ 1 & 0 \end{pmatrix}$. Decomposing $\psi(u)$ into components as
\begin{align}
    \psi(u) = \begin{pmatrix} \chi_1(u) & \psi_1(u) \\ \chi_2(u) & \psi_2(u) \end{pmatrix},
\end{align}
the first order system~\eqref{eq:Hill_matrix_eqn} reads $\chi_i' = \psi_i$ and $\psi_i' = q\chi_i$ ($i = 1, 2$), so $\chi_1(u)$ and $\chi_2(u)$ are two linearly independent solutions of the scalar Hill equation with periodic potential $q(u)$:
\begin{align}
    \chi_1''(u) = q(u)\chi_1(u), \qquad \chi_2''(u) = q(u)\chi_2(u).
    \label{eq:Hill_scalar}
\end{align}
Since $g(u) \in \mathrm{SL}(2,\mathbb{R})$ and $\det(e^{A_N u}) = 1$, we have $\det\psi(u) = 1$ identically, fixing the Wronskian of the two solutions:
\begin{align}
    W(\chi_1, \chi_2) := \chi_1 \chi_2' - \chi_1' \chi_2 = 1.
    \label{eq:Wronskian}
\end{align}
Furthermore, the quasi-periodicity~\eqref{eq:psi_monodromy} becomes the monodromy of the Hill solutions:
\begin{align}
    \chi_1(u + \beta) = e^{b/2}\chi_1(u), \qquad \chi_2(u + \beta) = e^{-b/2}\chi_2(u),
    \label{eq:chi_monodromy}
\end{align}
showing explicitly that the gauge holonomy $[M_b]$ is literally the monodromy of the Hill operator $\partial_u^2 - q(u)$.

We now define the developing map $F(u)$ as the projective ratio of the two Hill solutions:
\begin{align}
    F(u) := -\frac{\chi_1(u)}{\chi_2(u)}, \qquad F : \mathbb{R} \longrightarrow \mathbb{R}P^1 \cong S^1 \quad \big(F(u+\beta) = e^b F(u)\big).
    \label{eq:developing_map}
\end{align}
Its defining properties follow immediately from~\eqref{eq:Hill_scalar}-\eqref{eq:chi_monodromy}:
\begin{enumerate}
    \item \textbf{Strict monotonicity:} By the unit Wronskian~\eqref{eq:Wronskian},
    \begin{align}
        F'(u) = -\frac{\chi_1'\chi_2 - \chi_1\chi_2'}{\chi_2^2} = \frac{1}{\chi_2(u)^2} > 0.
        \label{eq:F_prime}
    \end{align}
    \item \textbf{Hyperbolic monodromy and positivity:} From~\eqref{eq:chi_monodromy}, $F(u + \beta) = e^b F(u)$. Restricting to the smooth zero winding sector where $\chi_2(u)$ has no zeros on $S^1_{\beta}$, \footnote{As we restricted the path integral to the zero winding (Teichm\"uller) component of hyperbolic flat connections~\cite{Witten1988, BlauYoumans2024} where $\chi_2(u)$ has no zeroes, we can take $\chi_2(u)>0$ by fixing the gauge $\mathbb{Z}_2$ in \eqref{eq:stabilizer_H}.} strict monotonicity implies $F(u + \beta) > F(u)$, so $(e^b - 1)F(u) > 0$; for $b > 0$, this forces $F(u) > 0$.
    \item \textbf{Schwarzian relation:} Differentiating $\chi_2(u) = (F'(u))^{-1/2}$ twice gives,
    \begin{align}
        \chi_2'' = -\frac{1}{2}\{F(u), u\}\,\chi_2, \qquad \{F, u\} := \frac{F'''}{F'} - \frac{3}{2}\!\left(\frac{F''}{F'}\right)^2 = \mathrm{Sch}(F, u)
    \end{align}
    
    where $\{F, u\}$ is the Schwarzian derivative. Comparing with Hill's equation~\eqref{eq:Hill_scalar}, we recover
    \begin{align}
        q(u) = -\frac{1}{2}\mathrm{Sch}(F, u).
        \label{eq:q_Schwarzian}
    \end{align}
\end{enumerate}

To relate $F(u)$ to the tangent variable $\varepsilon = \xi^+$ of Section~\ref{sec:LN_minus_reduction}, observe that at fixed neck length ($\delta A_N = 0$), $\xi = g^{-1}\delta g = \psi^{-1}\delta\psi$. Using~\eqref{eq:matrix_decomposition}, the $L_+$ component $\varepsilon = (\psi^{-1}\delta\psi)^+$ is the $(2, 1)$ matrix entry. So, from $\psi^{-1} = \begin{pmatrix} \chi_2' & -\chi_1' \\ -\chi_2 & \chi_1 \end{pmatrix}$, we obtain $\varepsilon = -\chi_2\delta\chi_1 + \chi_1\delta\chi_2$. Comparing with $\delta F = -\delta(\chi_1/\chi_2) = \frac{-\chi_2\delta\chi_1 + \chi_1\delta\chi_2}{\chi_2^2} = \frac{\varepsilon}{\chi_2^2}$ and using~\eqref{eq:F_prime} gives,
\begin{align}
    \varepsilon = \frac{\delta F}{F'}.
    \label{eq:epsilon_F_relation}
\end{align}

\subsubsection{Boundary Time Parametrization}
Because $F(u) > 0$, $F'(u) > 0$, and $F(u + \beta) = e^b F(u)$, we can uniquely define a smooth, orientation preserving boundary reparametrization $\tau(u)$ of winding 1 by,
\begin{align}
    F(u) = e^{\frac{b}{\beta}\tau(u)}, \qquad \tau(u + \beta) = \tau(u) + \beta, \qquad \tau'(u) > 0.
    \label{eq:boundary_time}
\end{align}
Under the constant left multiplication stabilizer $H = \{e^{s L_0}\}$ of~\eqref{eq:stabilizer_H}, $g \mapsto e^{s L_0}g$ sends $\psi \mapsto e^{s L_0}\psi$, hence $\chi_1 \mapsto e^{s/2}\chi_1$ and $\chi_2 \mapsto e^{-s/2}\chi_2$. Consequently, $F(u) \mapsto e^s F(u)$, which acts on $\tau(u)$ as a constant shift:
\begin{align}
    \tau(u) \longmapsto \tau(u) + \frac{\beta}{b}\,s.
    \label{eq:H_action_tau}
\end{align}
Conversely, any equivalence class $[\tau] \in \widetilde{\operatorname{Diff}}^+(S^1)/H \cong \operatorname{Diff}^+(S^1)/U(1)$%
\footnote{More precisely, the lifted boundary time $\tau:\mathbb{R}\to\mathbb{R}$ obeying $\tau(u+\beta)=\tau(u)+\beta$ and $\tau'>0$ lies in the cover $\widetilde{\operatorname{Diff}}^+(S^1)$, where the stabilizer $H = \{e^{sL_0}\} \cong \mathbb{R}$ acts freely via~\eqref{eq:H_action_tau}. Its discrete subgroup $b\mathbb{Z}\subset H$ shifts $\tau\mapsto\tau+n\beta$, acting trivially on $\operatorname{Diff}^+(S^1) = \widetilde{\operatorname{Diff}}^+(S^1)/\mathbb{Z}$, so $\widetilde{\operatorname{Diff}}^+(S^1)/H \cong \operatorname{Diff}^+(S^1)/U(1)$ with $U(1)\cong H/b\mathbb{Z}$.}
reconstructs $F(u)$ via~\eqref{eq:boundary_time} up to the $H$ rescaling $F\mapsto e^s F$, hence the Hill solutions $\chi_2 = (F')^{-1/2}$ and $\chi_1 = -F(F')^{-1/2}$ and matrix $\psi$ up to $\psi \mapsto e^{sL_0}\psi$, and therefore uniquely determines the equivalence class $[g] = [e^{-A_N u}\psi] \in \mathcal{M}_{\mathrm{DS}}[M_b]$. On the zero winding hyperbolic (Teichm\"uller) sector ($\chi_2 > 0$), we therefore have the bijection
\begin{align}
    \mathcal{M}_{\mathrm{DS}}[M_b] \;\cong\; \widetilde{\operatorname{Diff}}^+(S^1)/H \;\cong\; \operatorname{Diff}^+(S^1)/U(1).
\end{align}

In the standard treatment of JT gravity~\cite{StanfordWitten2017, SaadShenkerStanford2019}, one continues from~\eqref{eq:Z_5} by changing frames to $\tau(u)$ and evaluating $|\operatorname{Pf}\Omega(\tau)|$ on $\operatorname{Diff}^+(S^1)/U(1)$, obtaining a path integral of the form,
\begin{align}
    \int_{\operatorname{Diff}^+(S^1)/U(1)}\mathcal{D}\tau\,|\operatorname{Pf}\Omega(\tau)|\,e^{-S_{\partial\Sigma}[\mathrm{Sch}(\tau, u)]}.
\end{align}
For our quadratic boundary action, instead, we will adopt the Riccati variable $\phi(u)$ defined in the next subsection.

\subsection{The Miura-Riccati Field and Global Bijection onto $\{\phi_\perp\}$}
\label{sec:riccati_bijection}

We now take the key step that both makes the $\phi^4$ structure of the boundary action manifest and simplifies the symplectic measure drastically. Since $F'(u) > 0$, we define a periodic scalar field $\phi(u)$, the Miura (or Riccati) variable associated with the Hill potential $q(u)$~\cite{Miura1968, DrinfeldSokolov1985}, by
\begin{align}
    \phi(u) := \frac{1}{2}\frac{F''(u)}{F'(u)} = \frac{1}{2}\partial_u \ln F'(u).
    \label{eq:Riccati_def}
\end{align}
Because $\phi(u)$ is a logarithmic derivative of $F'$, the monodromy $F'(u + \beta) = e^b F'(u)$ cancels out, making $\phi(u)$ strictly periodic on $S^1_\beta$: $\phi(u + \beta) = \phi(u)$. Directly differentiating~\eqref{eq:Riccati_def} expresses the Schwarzian~\eqref{eq:q_Schwarzian} as a Riccati relation:\footnote{\textcolor{editcolor}{The same Riccati relation (up to sign, $\mathcal{J} = -\phi$) appears in~\cite{Cardenas2024} when diagonalizing the asymptotic $\mathfrak{sl}(2,\mathbb{R})$ connection to extract classical KdV charges via a $1/\lambda$ expansion in the spectral parameter $\lambda$. Here, on the $b > 0$ trumpet at $\lambda = 0$, $\phi(u)$ is promoted directly into a global off shell path integral variable.}}
\begin{align}
    \{F, u\} = 2\phi'(u) - 2\phi(u)^2 \qquad \Longleftrightarrow \qquad q(u) = \phi(u)^2 - \phi'(u).
    \label{eq:Miura_map}
\end{align}

Substituting~\eqref{eq:Miura_map} into our quadratic rim action~\eqref{eq:Boundary_Action_Rim_compatible} (on the $a^0 = 0$ slice), the cross terms linear in $\phi'$ integrate to zero by periodicity ($\oint du\,\phi' = 0$ and $\oint du\,\phi^2\phi' = \frac{1}{3}\oint du\,\partial_u(\phi^3) = 0$), giving
\begin{align}
    S_{\partial\Sigma_{\mathrm{Rim}}}[\phi]
    &= \frac{k\gamma}{2}\oint_0^\beta du\,\big(\phi^2 - \phi' - m^2\big)^2 \notag\\
    &= \oint_0^\beta du\left(c_2(\phi')^2 + c_1\phi^2 + c_2\phi^4 + c_0\right),
    \label{eq:generic_quadratic_action}
\end{align}
with the explicit coupling dictionary\footnote{Note that replacing $-m^2$ by $+m^2$ in~\eqref{eq:Boundary_Action_Rim_compatible} simply flips the sign of $c_1$ to $+k\gamma m^2 > 0$, covering both double and single well $\phi^4$ potentials; the constant term $c_0\beta$ is solely a trivial vacuum energy shift $e^{-c_0\beta}$, which we track explicitly or set to zero when considering a generic polynomial action $\oint du\,(c_1 q + c_2 q^2)$.}
\begin{align}
    c_2 = \frac{k\gamma}{2} > 0, \qquad c_1 = -k\gamma m^2, \qquad c_0 = \frac{k\gamma}{2}m^4.
    \label{eq:coupling_dictionary}
\end{align}

{\color{editcolor}It is worth comparing this variable change with the standard linear Schwarzian case~\cite{EngelsoyMertensVerlinde2016, BagretsAltlandKamenev2016}, where introducing the field $\varphi := \ln F'$ (so that $\phi = \frac{1}{2}\varphi'$) turns the linear Schwarzian $\{F, u\} = \varphi'' - \frac{1}{2}(\varphi')^2$ into 1D Liouville quantum mechanics once the relation $F' = e^\varphi$ is enforced via a Lagrange multiplier. Here, because our rim action is quadratic in $q = \phi^2 - \phi'$, the Riccati variable $\phi$ itself gets a kinetic term $(\phi')^2$, turning the boundary action directly into a local 0+1D $\phi^4$ quantum mechanics without needing any auxiliary Lagrange multiplier.}

Very importantly{\color{editcolor}, though,} at fixed neck length $b$, the field $\phi(u)$ is not completely unconstrained: its zero mode is rigidly fixed by the holonomy $[M_b]$. Substituting~\eqref{eq:boundary_time} into~\eqref{eq:Riccati_def} gives
\begin{align}
    \phi(u) = \frac{1}{2}\partial_u \ln F'(u) = \frac{1}{2}\partial_u\ln\tau'(u) + \frac{b}{2\beta}\tau'(u).
    \label{eq:Riccati_in_tau}
\end{align}
Integrating around $S^1_\beta$ using the periodicity of $\tau'$ and the unit winding $\tau(\beta) - \tau(0) = \beta$ fixes the zero mode $\phi_0$ identically:
\begin{align}
    \phi_0 := \frac{1}{\beta}\oint_0^\beta du\,\phi(u) = \frac{1}{2\beta}\ln\tau'(u)\Big|_0^\beta + \frac{b}{2\beta^2}\big(\tau(\beta) - \tau(0)\big) = \frac{b}{2\beta}.
    \label{eq:zero_mode_lock}
\end{align}
We therefore decompose $\phi(u)$ into its locked zero mode and periodic zero mean fluctuation $\phi_\perp(u)$:
\begin{align}
    \phi(u) = \phi_0 + \phi_\perp(u), \qquad \phi_0 = \frac{b}{2\beta}, \qquad \oint_0^\beta du\,\phi_\perp(u) = 0.
    \label{eq:phi_decomposition}
\end{align}
This clarifies the role of the trumpet topology. On a fixed $b$ trumpet, the $H$ quotient removes one mode from $\operatorname{Diff}(S^1)$ (leaving $2K$ nonzero Fourier modes), which reappears here as the locked zero mode $\phi_0 = \frac{b}{2\beta}$. {\color{editcolor}This gives a third, purely physical motivation alongside the two bulk obstructions of the Dirichlet neck found in Section~\ref{sec:G0_reduction} to promote the geodesic neck length $b$ to a dynamical variable in Section~\ref{sec:dynamical_neck}, so that $\phi_0$ becomes an integrated degree of freedom.}

Before doing so, we verify that at every fixed $b > 0$ the domain of integration $\widetilde{\operatorname{Diff}}^+(S^1)/H$ maps bijectively onto the linear space $\{\phi_\perp\}$ of all (smooth) periodic zero mean functions:
\begin{itemize}
    \item \textbf{Forward map $[\tau] \mapsto \phi_\perp$:} From~\eqref{eq:Riccati_in_tau} and~\eqref{eq:zero_mode_lock},
    \begin{align}
        \phi_\perp(u) = \frac{1}{2}\frac{\tau''(u)}{\tau'(u)} + \frac{b}{2\beta}\big(\tau'(u) - 1\big),
    \end{align}
    which is manifestly invariant under the $H$ shift $\tau \mapsto \tau + c$ (since $\tau$ enters only through its derivatives) and integrates to zero over $S^1_\beta$.

    \item \textbf{Inverse map $\phi_\perp \mapsto [\tau]$:} Given any smooth periodic zero mean function $\phi_\perp(u)$, define its periodic antiderivative $\Phi_\perp(u) := \int_0^u ds\,\phi_\perp(s)$ ($\Phi_\perp(u + \beta) = \Phi_\perp(u)$). Integrating $\partial_u\ln F' = 2\phi = \frac{b}{\beta} + 2\phi_\perp$ gives
    \begin{align}
        F'(u) = \exp\!\left(c + \frac{b}{\beta}u + 2\Phi_\perp(u)\right) > 0, \qquad F'(u + \beta) = e^b F'(u),
        \label{eq:F_prime_inverse}
    \end{align}
    where $c \in \mathbb{R}$ is an integration constant. Using the monodromy of $F'$, we can reconstruct $F(u)$ uniquely as
    \begin{align}
        F(u) := \frac{1}{e^b - 1}\int_u^{u+\beta} F'(s)\,ds.
        \label{eq:F_inverse}
    \end{align}
   We can confirm all three required properties for $b > 0$:
    \begin{align}
        &\partial_u F(u) = \frac{F'(u + \beta) - F'(u)}{e^b - 1} = F'(u), \notag\\
        &F(u + \beta) = \frac{1}{e^b - 1}\int_u^{u+\beta} F'(s + \beta)\,ds = e^b F(u), \notag\\
        &F'(u) > 0 \;\text{ and }\; e^b - 1 > 0 \Longrightarrow F(u) > 0.
        \label{eq:F_inverse_checks}
    \end{align}
    Thus $\tau(u) = \frac{\beta}{b}\ln F(u)$ satisfies $\tau' > 0$ and $\tau(u + \beta) = \tau(u) + \beta$. Shifting the integration constant $c \mapsto c + s$ corresponds to the rescaling $F(u) \mapsto e^s F(u)$, hence shifting $\tau(u) \mapsto \tau(u) + \frac{\beta}{b}s$, which is precisely the stabilizer $H$ in~\eqref{eq:H_action_tau}.
\end{itemize}
Therefore, at every fixed $b > 0$, we obtain:
\begin{align}
    \mathcal{M}_{\mathrm{DS}}[M_b] \;\cong\; \widetilde{\operatorname{Diff}}^+(S^1)/H \;\cong\; \{\phi_\perp\}.
    \label{eq:global_bijection}
\end{align}

\subsection{Darboux Flattening of the Symplectic Form}
\label{sec:darboux_flattening}

We now apply the frame changing relation~\eqref{eq:measure_relation_frames} one last time to express $\mathcal{D}\varepsilon\,|\operatorname{Pf}\Omega_\varepsilon|$ in~\eqref{eq:Z_5} directly in terms of $\phi_\perp(u)$.

Varying~\eqref{eq:Riccati_def} and substituting $\delta F = F'\varepsilon$ from~\eqref{eq:epsilon_F_relation} gives the mapping between $\varepsilon$ and $\delta\phi$:
\begin{align}
    \delta\phi = \frac{1}{2}\partial_u\!\left(\frac{\delta F'}{F'}\right)
    = \frac{1}{2}\partial_u\!\left(\frac{(F'\varepsilon)'}{F'}\right)
    = \frac{1}{2}\partial_u\!\left(\varepsilon' + \frac{F''}{F'}\varepsilon\right)
    = \frac{1}{2}\partial_u(\partial_u + 2\phi)\varepsilon.
    \label{eq:variation_riccati}
\end{align}
Note that, integrating around $S^1_\beta$, $\delta\phi$ automatically preserves the zero mode $\phi_0 = \frac{b}{2\beta}$:
\begin{align}
    \beta\,\delta\phi_0 = \oint_0^\beta du\,\delta\phi(u) = \frac{1}{2}(\partial_u + 2\phi)\varepsilon\Big|_0^\beta = 0,
\end{align}
so $\delta\phi = \delta\phi_\perp$.

The remarkable property of the Miura-Riccati variable is that the third order operator $L_q = -\frac{1}{2}\partial_u^3 + 2q\partial_u + q'$ in $\Omega_\varepsilon$ factorizes completely in terms of $\phi$~\cite{DrinfeldSokolov1985}. Varying the Miura map~\eqref{eq:Miura_map} ($q = \phi^2 - \phi'$) and substituting~\eqref{eq:variation_riccati} gives
\begin{align}
    \delta q = 2\phi\,\delta\phi - \partial_u\delta\phi = -(\partial_u - 2\phi)\delta\phi = -\frac{1}{2}(\partial_u - 2\phi)\partial_u(\partial_u + 2\phi)\varepsilon.
    \label{eq:delta_q_factorized}
\end{align}
Comparing with $\delta q = -\delta a^- = +L_q\varepsilon$ from~\eqref{eq:delta2_a_minus} (and~\eqref{eq:X_eps_qDS}) yields the exact factorization
\begin{align}
    L_q = -\frac{1}{2}(\partial_u - 2\phi)\partial_u(\partial_u + 2\phi).
    \label{eq:factorized_Lq}
\end{align}

Substituting~\eqref{eq:delta_q_factorized} into the Drinfeld-Sokolov reduced symplectic form~\eqref{eq:Omega_DS} now flattens it completely:
\begin{align}
    \Omega_\varepsilon(\varepsilon_1, \varepsilon_2)
    &= 2\alpha\oint_0^\beta du\,\varepsilon_1 L_q \varepsilon_2 \notag\\
    &= -2\alpha\oint_0^\beta du\,\varepsilon_1(\partial_u - 2\phi)\delta_2\phi \notag\\
    &= 2\alpha\oint_0^\beta du\,\big[(\partial_u + 2\phi)\varepsilon_1\big]\delta_2\phi \notag\\
    &= 4\alpha\oint_0^\beta du\,\big(\partial_u^{-1}\delta_1\phi_\perp + c\big)\delta_2\phi_\perp \notag\\
    &= 4\alpha\oint_0^\beta du\,(\partial_u^{-1}\delta_1\phi_\perp)(\delta_2\phi_\perp),
    \label{eq:Omega_DS_phi_derivation}
\end{align}
where we integrated by parts in moving to the third line, integrated~\eqref{eq:variation_riccati} once to obtain $(\partial_u + 2\phi)\varepsilon_1 = 2\partial_u^{-1}\delta_1\phi_\perp + 2c$, and dropped the integration constant $c$ because $\oint_0^\beta du\,\delta_2\phi_\perp = 0$. Expressed as a 2-form,
\begin{align}
    \Omega_{\mathrm{DS}}(\phi_\perp) = 2\alpha\oint_0^\beta du\,(\partial_u^{-1}\delta\phi_\perp) \wedge \delta\phi_\perp.
    \label{eq:Omega_DS_riccati}
\end{align}
Remarkably, every trace of nonlinear field dependence and even all explicit $b$ dependence has disappeared from $\Omega_{\mathrm{DS}}$.\footnote{In terms of $\varphi := \ln F'$, we have $\delta\phi_\perp = \frac{1}{2}\delta\varphi'$ with $\delta\varphi$ periodic at fixed $b$, so~\eqref{eq:Omega_DS_riccati} reads $\Omega_{\mathrm{DS}} = \frac{\alpha}{2}\oint_0^\beta du\,\delta\varphi\wedge\delta\varphi'$. This global Darboux flattening (``bosonization'') of hyperbolic Virasoro coadjoint orbits via the coordinate $U = \frac{b}{\beta}\tau + \ln\tau' = \ln F' + \mathrm{const}$ ($U' = 2\phi$) was established directly on the coadjoint orbit by Alekseev, Chekeres, and Youmans~\cite{AlekseevChekeresYoumans2024} (Theorem~2, Eqs.~(21)--(23)), extending the flat Alekseev-Shatashvili structure~\cite{AlekseevShatashvili1989} (see also~\cite{BagretsAltlandKamenev2016}) to the $b > 0$ hyperbolic orbit. Here we recover it directly from the bulk $\mathrm{SL}(2,\mathbb{R})$ BF Drinfeld-Sokolov reduction and apply it to the interacting quadratic boundary theory.}

To write the Liouville measure explicitly, we expand $\phi_\perp(u)$ in real Fourier modes with $\omega_n := \frac{2\pi n}{\beta}$ ($n \ge 1$):
\begin{align}
    \phi_\perp(u) = \sum_{n=1}^\infty \big(p_n \cos(\omega_n u) + q_n \sin(\omega_n u)\big).
    \label{eq:phi_fourier}
\end{align}
Since $\partial_u^{-1}\cos(\omega_n u) = \frac{1}{\omega_n}\sin(\omega_n u)$ and $\partial_u^{-1}\sin(\omega_n u) = -\frac{1}{\omega_n}\cos(\omega_n u)$, we have
\begin{align}
    \partial_u^{-1}\delta\phi_\perp = \sum_{n=1}^\infty \frac{1}{\omega_n}\big(dp_n \sin(\omega_n u) - dq_n \cos(\omega_n u)\big).
\end{align}
Substituting into~\eqref{eq:Omega_DS_riccati} and using the orthogonality relations ($\oint_0^\beta \cos^2(\omega_n u)\,du = \oint_0^\beta \sin^2(\omega_n u)\,du = \frac{\beta}{2}$) yields the exact Darboux form:
\begin{align}
    \Omega_{\mathrm{DS}}(\phi_\perp)
    &= 2\alpha\sum_{n,m=1}^\infty \frac{1}{\omega_n}\oint_0^\beta du\big(dp_n\sin(\omega_n u) - dq_n\cos(\omega_n u)\big) \notag\\
    &\hspace{3.4cm}\wedge \big(dp_m\cos(\omega_m u) + dq_m\sin(\omega_m u)\big)
    \notag\\
    &= \sum_{n=1}^\infty \frac{2\alpha\beta}{\omega_n}\,dp_n \wedge dq_n.
    \label{eq:Omega_DS_Fourier}
\end{align}
The symplectic measure in~\eqref{eq:Z_5} therefore becomes directly
\begin{align}
    \mathcal{D}\varepsilon\,\big|\operatorname{Pf}\Omega_\varepsilon\big|
    = \mathcal{D}\phi_\perp\,\big|\operatorname{Pf}\Omega_{\mathrm{DS}}(\phi_\perp)\big|
    = \prod_{n=1}^\infty \left(\frac{2\alpha\beta}{\omega_n}\,dp_n\,dq_n\right)
    =: \mathcal{D}_{\mathrm{symp}}\phi_\perp,
    \label{eq:symp_measure_Fourier}
\end{align}
and our fixed neck trumpet path integral~\eqref{eq:Z_5} takes the explicit form
\begin{align}
    Z(\beta, b) = \tilde{\mathcal{N}} \int_{\{\phi_\perp\}} \prod_{n=1}^\infty \left(\frac{2\alpha\beta}{\omega_n}\,dp_n\,dq_n\right) e^{-S_{\partial\Sigma_{\mathrm{Rim}}}[\phi_\perp + \phi_0]}, \qquad \phi_0 = \frac{b}{2\beta}.
    \label{eq:Z_6_riccati}
\end{align}

\subsection{Calibration Benchmark: Exact Pure JT Trumpet Without Localization}
\label{sec:JT_benchmark}

Before proceeding to the quadratic action, we test the flattened measure~\eqref{eq:Z_6_riccati} on standard linear JT gravity on the trumpet. There, the boundary action is linear in $q(u)$:
\begin{align}
    S_{\partial\Sigma}^{\mathrm{JT}} = -\gamma\oint_0^\beta du\,\mathrm{Sch}(F, u) = 2\gamma\oint_0^\beta du\,q(u) = 2\gamma\oint_0^\beta du\,\big(\phi^2 - \phi'\big) = 2\gamma\oint_0^\beta du\,\phi(u)^2.
    \label{eq:JT_action_riccati}
\end{align}
Inserting $\phi(u) = \frac{b}{2\beta} + \phi_\perp(u)$ and the Fourier expansion~\eqref{eq:phi_fourier} turns the action into a purely quadratic diagonal sum:
\begin{align}
    S_{\partial\Sigma}^{\mathrm{JT}} = \frac{\gamma b^2}{2\beta} + \gamma\beta\sum_{n=1}^\infty (p_n^2 + q_n^2).
\end{align}
Because~\eqref{eq:Z_6_riccati} integrates over the unconstrained linear space $\{\phi_\perp\}$, the entire path integral is an exact product of elementary Gaussian integrals requiring no localization argument~\cite{StanfordWitten2017}:
\begin{align}
    Z_{\mathrm{trumpet}}^{\mathrm{JT}}(\beta, b)
    &= \tilde{\mathcal{N}}\,e^{-\frac{\gamma b^2}{2\beta}} \prod_{n=1}^\infty \left(\frac{2\alpha\beta}{\omega_n}\int_{-\infty}^{\infty} dp_n \int_{-\infty}^{\infty} dq_n\,e^{-\gamma\beta(p_n^2 + q_n^2)}\right) \notag\\
    &= \tilde{\mathcal{N}}\,e^{-\frac{\gamma b^2}{2\beta}} \prod_{n=1}^\infty \left(\frac{\alpha\beta}{\gamma n}\right)
     = \tilde{\mathcal{N}}\,\sqrt{\frac{\gamma}{2\pi\alpha\beta}}\,e^{-\frac{\gamma b^2}{2\beta}},
    \label{eq:JT_trumpet_exact}
\end{align}
where in the last step we applied standard Riemann zeta regularization~\cite{Hawking1977} ($\prod_{n=1}^\infty c = c^{\zeta(0)} = c^{-1/2}$ and $\prod_{n=1}^\infty n = e^{-\zeta'(0)} = \sqrt{2\pi}$). This reproduces the exact trumpet partition function of Saad, Shenker, and Stanford~\cite{SaadShenkerStanford2019} mode by mode (matching the constant coupling Gaussian orbit integral of~\cite{AlekseevChekeresYoumans2024}, Section~5.1), fixing the overall constant normalization to $\tilde{\mathcal{N}} = 1$.

Note that every factor absorbed into $\tilde{\mathcal{N}}$ (the Hodge decomposition constant~\eqref{eq:measure_sqrt_detg}, the $LN_-$ Faddeev-Popov determinant $\det(2\mathbbm{1})$, and $|\operatorname{Pf}\Omega_\perp| = \det(\alpha\mathbbm{1})$) depends solely on the bulk gauge group and the DS reduction, not on the choice of boundary action $S_{\partial\Sigma_{\mathrm{Rim}}}[q]$; hence, keeping the same zeta regularized scheme~\cite{Hawking1977} (without introducing additional finite boundary counterterms), we can carry the normalization $\tilde{\mathcal{N}} = 1$ over to our quadratic model.\footnote{Note also that this global real Gaussian flattening is special to the hyperbolic trumpet ($b > 0$), where $F(u) > 0$ has no poles and $\mathcal{M}_{\mathrm{DS}}[M_b] \cong \{\phi_\perp\}$; on the disk ($b = 2\pi i$, elliptic monodromy), $F(u) = \tan(\frac{\pi}{\beta}\tau(u))$ develops poles on $S^1_\beta$, so the smooth real Riccati bijection~\eqref{eq:global_bijection} will not apply anymore.}

Furthermore, we can readily extend this Miura-Riccati representation to evaluate the trumpet path integral for an arbitrary, positive, $\beta$ periodic dilaton profile $\gamma(u) > 0$,\footnote{For an alternative non-localization evaluation of the constant coupling linear Schwarzian path integral on the disk via the Wiener measure on $\ln F'$, see~\cite{BelokurovShavgulidze2017,BelokurovShavgulidze2019}.}
\begin{equation}
    S_{\partial\Sigma_{\mathrm{Rim}}}^{\mathrm{JT}}[\phi;\,\gamma(u)]
    = 2\oint_0^\beta du\,\gamma(u)\,q_{\mathrm{DS}}(u)
    \;\xrightarrow{a^0 = 0}\;
    2\oint_0^\beta du\,\gamma(u)\,\big(\phi(u)^2 - \phi'(u)\big).
    \label{eq:JT_action_timedep}
\end{equation}
Because $q_{\mathrm{DS}}(u)$ is $LN_-$ invariant, the action~\eqref{eq:JT_action_timedep} preserves $LN_-$ gauge invariance (shifting the Robin condition to $b^0 = \frac{2}{k}(\gamma a^0 -\gamma')$ consistently with $D_a b = 0$), leaving the entire symplectic measure calculation up to~\eqref{eq:Omega_DS_riccati} unchanged while deforming the residual $U(1)$ rim symmetry (Case~3, $\varepsilon_0 \neq 0$) from rigid $u$ translations to the $\gamma$ dependent flow $\varepsilon(u) \propto \gamma(u)$.

Integrating $-2\gamma\phi'$ by parts on $S^1_\beta$ and completing the square yields
\begin{equation}
    S_{\partial\Sigma_{\mathrm{Rim}}}^{\mathrm{JT}}[\phi;\,\gamma(u)]
    = \oint_0^\beta du\,2\gamma(u)\left(\phi(u) + \frac{\gamma'(u)}{2\gamma(u)}\right)^2
      - \frac{1}{2}\oint_0^\beta du\,\frac{\gamma'(u)^2}{\gamma(u)}.
\end{equation}
Defining $\psi(u) := \phi(u) + \frac{1}{2}\partial_u\ln\gamma(u)$, the total derivative preserves the zero mode $\psi_0 = \phi_0 = \frac{b}{2\beta}$ and acts as a field independent ($\delta\gamma = 0$) translation on $\{\phi_\perp\}$, leaving $\Omega_{\mathrm{DS}}$ strictly invariant. Next, we introduce a rescaled boundary clock $v(u) \in [0,\beta)$ and 1-form field $\tilde{\phi}(v)$ via
\begin{equation}
    \frac{dv}{du} = \frac{\gamma_{\mathrm{eff}}}{\gamma(u)},
    \qquad
    \frac{1}{\gamma_{\mathrm{eff}}} := \frac{1}{\beta}\oint_0^\beta \frac{du}{\gamma(u)},
    \qquad
    \tilde{\phi}(v)\,dv := \psi(u)\,du.
    \label{eq:JT_clock_reparam}
\end{equation}
Under this linear change of variables, the zero mode is preserved ($\frac{1}{\beta}\oint_0^\beta \tilde{\phi}(v)\,dv = \frac{b}{2\beta}$), the quadratic action reduces to the constant coupling form $2\gamma_{\mathrm{eff}}\oint_0^\beta dv\,\tilde{\phi}(v)^2$ of~\eqref{eq:JT_action_riccati}, and because $\delta\psi(u)\,du = \delta\tilde{\phi}(v)\,dv$ implies $\int_0^u \delta\psi(s)\,ds = \int_0^{v(u)}\delta\tilde{\phi}(\tilde{s})\,d\tilde{s}$, the symplectic form~\eqref{eq:Omega_DS_riccati} is strictly invariant:
\begin{equation}
    \Omega_{\mathrm{DS}}
    = 2\alpha\oint_0^\beta du\,\big(\partial_u^{-1}\delta\psi\big)\wedge\delta\psi
    = 2\alpha\oint_0^\beta dv\,\big(\partial_v^{-1}\delta\tilde{\phi}\big)\wedge\delta\tilde{\phi}.
\end{equation}
Consequently, the symplectic volume form $\mathcal{D}\phi_\perp\,|\operatorname{Pf}\Omega_{\mathrm{DS}}|$ is preserved identically. Evaluating the remaining constant $\gamma_{\mathrm{eff}}$ Gaussian integral via~\eqref{eq:JT_trumpet_exact} (at $\alpha = 1$) gives the exact generating functional of all connected Schwarzian stress tensor correlators on the trumpet:
\begin{equation}
    Z_{\mathrm{trumpet}}^{\mathrm{JT}}\big[\beta, b;\,\gamma(u)\big]
    = \sqrt{\frac{\gamma_{\mathrm{eff}}}{2\pi\beta}}\,
      \exp\!\left(-\frac{\gamma_{\mathrm{eff}}\,b^2}{2\beta}
      + \frac{1}{2}\oint_0^\beta du\,\frac{\gamma'(u)^2}{\gamma(u)}\right).
    \label{eq:JT_trumpet_timedep}
\end{equation}
As an immediate check, defining the boundary stress tensor as $T(u) := \gamma\,\mathrm{Sch}(F, u) = -2\gamma\,q(u)$ (so $\langle T(u_1)\cdots T(u_n)\rangle_c = \gamma^n\,\delta^n\ln Z / \delta\gamma(u_1)\cdots\delta\gamma(u_n)|_{\gamma=\mathrm{const}}$) and expanding $\gamma_{\mathrm{eff}}[\gamma + \delta\gamma] = \gamma + \overline{\delta\gamma} + \frac{1}{\gamma}(\overline{\delta\gamma}^2 - \overline{\delta\gamma^2}) + O(\delta\gamma^3)$ directly yields the exact one and two point correlators on the trumpet:
\begin{align}
    \langle T(u)\rangle &= \frac{1}{2\beta} - \frac{\gamma b^2}{2\beta^2} = -\partial_\beta \ln Z_{\mathrm{trumpet}}^{\mathrm{JT}}(\beta, b), \\
    \langle T(u_1)\,T(u_2)\rangle_c &= \left(\frac{1}{2\beta^2} - \frac{\gamma b^2}{\beta^3}\right) + \gamma\left(-\partial_{u_1}^2 + \frac{b^2}{\beta^2} - \frac{1}{\gamma\beta}\right)\delta(u_1 - u_2).
    \label{eq:JT_T_correlators}
\end{align}
At separated times ($u_1 \neq u_2$), $\langle T(u_1)\,T(u_2)\rangle_c$ reduces to the time independent thermodynamic energy variance $\partial_\beta^2\ln Z_{\mathrm{trumpet}}^{\mathrm{JT}}(\beta, b)$, while the $\delta$ function piece gives the Ward identity contact terms. In terms of $\mathrm{Sch}(F, u) = \gamma^{-1}T(u)$, setting $\gamma = 1/2$ matches the convention of~\cite{MertensTuriaciVerlinde2017} (Eq.~(1.1)) and yields
$\langle\mathrm{Sch}(F,u)\rangle = \frac{1}{\beta} - \frac{b^2}{2\beta^2}$
and
$\langle\langle\mathrm{Sch}(F,u_1)\,\mathrm{Sch}(F,u_2)\rangle\rangle = -2\delta''(u_{12}) - 4\langle\mathrm{Sch}(F,u_1)\rangle\,\delta(u_{12}) + \frac{2}{\beta^2} - \frac{2b^2}{\beta^3}$,
whose universal contact terms agree identically with the disk correlators in Appendix~A, Eqs.~(A.6) and~(A.9) of~\cite{MertensTuriaciVerlinde2017}. \footnote{The classical terms match under $b \to 2\pi i$, while the one loop contributions $\frac{1}{\beta}$ and $\frac{2}{\beta^2}$ replace the disk values $\frac{3}{\beta}$ and $\frac{6}{\beta^2}$ due to the single rather than three zero modes on the trumpet topology.}

\subsection{Conversion to the Canonical Quantum Mechanical Measure}
\label{sec:QM_measure}

Returning to our quadratic action~\eqref{eq:generic_quadratic_action} with $\tilde{\mathcal{N}} = 1$, our fixed neck partition function~\eqref{eq:Z_6_riccati} is,
\begin{align}
    Z(\beta, b) = \int_{\{\phi_\perp\}} \prod_{n=1}^\infty \left(\frac{2\alpha\beta}{\omega_n}\,dp_n\,dq_n\right) \exp\!\left(-\oint_0^\beta du\left[c_2(\phi')^2 + c_1\phi^2 + c_2\phi^4 + c_0\right]\right).
    \label{eq:Z_7_quadratic}
\end{align}
In standard discussions of 0+1D quantum mechanics, one often writes a formal flat Fourier measure $\prod_n dp_n dq_n$, since overall $\beta$-dependent prefactors drop out of normalized correlation functions. Here, however, we want an exact match of the partition function itself and because $b = 2\beta\phi_0$ will soon be integrated over, every factor of $\beta$, $c_2$, and $\alpha$ in the measure is relevant. We therefore convert $\mathcal{D}_{\mathrm{symp}}\phi_\perp$ explicitly into the canonical quantum mechanical path integral measure $\mathcal{D}_{\mathrm{QM}}\phi_\perp$.

To determine $\mathcal{D}_{\mathrm{QM}}\phi$, we use the standard fact that the canonical path integral measure for a 1D particle of mass $m_{\mathrm{QM}}$ in any potential $V(\phi)$ is identical to that of a free particle, $S_{\mathrm{free}}[\phi] = \frac{m_{\mathrm{QM}}}{2}\oint_0^\beta du\,(\phi')^2 = \frac{m_{\mathrm{QM}}}{2}\oint_0^\beta du\,(\phi_\perp')^2$ (with $m_{\mathrm{QM}} = 2c_2 = k\gamma$ for~\eqref{eq:Z_7_quadratic}). Because $S_{\mathrm{free}}$ is independent of the zero mode $\phi_0$, the free particle partition function factorizes as
\begin{align}
    Z_{\mathrm{QM}}^{\mathrm{free}}(\beta) = \left(\int_{-\infty}^{\infty} \mathcal{C}_0\,d\phi_0\right)\left(\int \mathcal{D}_{\mathrm{QM}}\phi_\perp\,e^{-S_{\mathrm{free}}[\phi_\perp]}\right).
    \label{eq:Z_free_factorized}
\end{align}
Comparing against the exact canonical trace for $H_{\mathrm{free}} = \frac{p^2}{2m_{\mathrm{QM}}}$,
\begin{align}
    Z_{\mathrm{QM}}^{\mathrm{free}}(\beta) = \Tr\!\big(e^{-\beta H_{\mathrm{free}}}\big) = \int_{-\infty}^{\infty} d\phi_0\,\langle\phi_0|e^{-\beta H_{\mathrm{free}}}|\phi_0\rangle = \int_{-\infty}^{\infty} d\phi_0\,\sqrt{\frac{m_{\mathrm{QM}}}{2\pi\beta}},
    \label{eq:Z_free_canonical}
\end{align}
identifies $\mathcal{C}_0 = \sqrt{\frac{m_{\mathrm{QM}}}{2\pi\beta}}$ and fixes the nonzero mode normalization $\int \mathcal{D}_{\mathrm{QM}}\phi_\perp\,e^{-S_{\mathrm{free}}[\phi_\perp]} = 1$. Expanding $S_{\mathrm{free}}[\phi_\perp]$ in the Fourier modes~\eqref{eq:phi_fourier},
\begin{align}
    S_{\mathrm{free}}[\phi_\perp] = \frac{m_{\mathrm{QM}}}{2}\oint_0^\beta du\,(\phi_\perp')^2 = \sum_{n=1}^\infty \frac{m_{\mathrm{QM}}\beta\omega_n^2}{4}(p_n^2 + q_n^2),
\end{align}
each mode pair integrates to,
\begin{align}
    \int_{-\infty}^{\infty} dp_n \int_{-\infty}^{\infty} dq_n\,\exp\!\left(-\frac{m_{\mathrm{QM}}\beta\omega_n^2}{4}(p_n^2 + q_n^2)\right) = \frac{4\pi}{m_{\mathrm{QM}}\beta\omega_n^2}.
\end{align}
Writing $\mathcal{D}_{\mathrm{QM}}\phi_\perp = \prod_{n=1}^\infty (f_n\,dp_n\,dq_n)$, the unit normalization fixes $f_n = \frac{m_{\mathrm{QM}}\beta\omega_n^2}{4\pi}$, yielding the exact canonical measure
\begin{align}
    \mathcal{D}_{\mathrm{QM}}\phi = \sqrt{\frac{m_{\mathrm{QM}}}{2\pi\beta}}\,d\phi_0 \prod_{n=1}^\infty \left(\frac{m_{\mathrm{QM}}\beta\omega_n^2}{4\pi}\,dp_n\,dq_n\right).
    \label{eq:QM_measure_exact}
\end{align}

To compare, we compute the ratio $R := \mathcal{D}_{\mathrm{symp}}\phi_\perp / \mathcal{D}_{\mathrm{QM}}\phi_\perp$ for $m_{\mathrm{QM}} = 2c_2$:
\begin{align}
    R = \prod_{n=1}^\infty \frac{2\alpha\beta / \omega_n}{\frac{c_2\beta\omega_n^2}{2\pi}}
      = \prod_{n=1}^\infty \frac{4\pi\alpha}{c_2\omega_n^3}
      = \prod_{n=1}^\infty \left(\frac{\alpha\beta^3}{2\pi^2 c_2}\,\frac{1}{n^3}\right).
    \label{eq:measure_ratio_product}
\end{align}
Applying the same Riemann zeta regularization~\cite{Hawking1977} used in~\eqref{eq:JT_trumpet_exact} ($\prod_{n=1}^\infty c = c^{-1/2}$ and $\prod_{n=1}^\infty n^{-3} \\= (2\pi)^{-3/2}$) gives
\begin{align}
    R = \sqrt{\frac{2\pi^2 c_2}{\alpha}}\,\beta^{-3/2} \cdot \frac{1}{(2\pi)^{3/2}} = \sqrt{\frac{c_2}{4\pi\alpha}}\,\beta^{-3/2}.
    \label{eq:measure_ratio_result}
\end{align}
Substituting $\mathcal{D}_{\mathrm{symp}}\phi_\perp = R\,\mathcal{D}_{\mathrm{QM}}\phi_\perp$ into~\eqref{eq:Z_7_quadratic} yields our exact fixed neck formula:
\begin{align}
    Z(\beta, b) = \sqrt{\frac{c_2}{4\pi\alpha}}\,\beta^{-3/2} \int_{\{\phi_\perp\}} \mathcal{D}_{\mathrm{QM}}\phi_\perp\,\exp\!\left(-\oint_0^\beta du\left[c_2(\phi')^2 + c_1\phi^2 + c_2\phi^4 + c_0\right]\right)\Bigg|_{\phi_0 = \frac{b}{2\beta}}.
    \label{eq:Z_8_master_fixed_b}
\end{align}

Comparing the prefactor $\sqrt{\frac{c_2}{4\pi\alpha}}\,\beta^{-3/2} = \frac{1}{2\beta\sqrt{\alpha}}\sqrt{\frac{m_{\mathrm{QM}}}{2\pi\beta}}$ with the canonical zero mode factor $\mathcal{C}_0 = \sqrt{\frac{m_{\mathrm{QM}}}{2\pi\beta}}$ in~\eqref{eq:QM_measure_exact} yields a direct physical interpretation of the fixed neck amplitude:
\begin{equation}
    Z(\beta, b)
    = \frac{1}{2\beta\sqrt{\alpha}}\,Z_{\phi^4}^{\mathrm{QM}}\!\left(\beta \;\Big|\; \phi_0 = \frac{b}{2\beta}\right),
    \label{eq:Z_fixed_magnetization}
\end{equation}
where $Z_{\phi^4}^{\mathrm{QM}}(\beta \mid \phi_0) := \mathcal{C}_0 \int_{\{\phi_\perp\}}\mathcal{D}_{\mathrm{QM}}\phi_\perp\,e^{-S_{\partial\Sigma_{\mathrm{Rim}}}[\phi_0 + \phi_\perp]}$ is the fixed magnetization partition function of 0+1D $\phi^4$ quantum mechanics at time averaged field $\phi_0 = \frac{1}{\beta}\oint_0^\beta \phi(u)\,du$. Thus the geodesic throat length $b$ (neck size) directly encodes the boundary magnetization zero mode.

\section{Dynamical Neck Geometry and Equivalence to $\phi^4$ Quantum Mechanics}
\label{sec:dynamical_neck}

In the fixed neck formula~\eqref{eq:Z_8_master_fixed_b}, the nonzero mode measure already matches the canonical quantum-mechanical measure $\mathcal{D}_{\mathrm{QM}}\phi_\perp$, while the zero mode $\phi_0 = \frac{b}{2\beta}$ remains frozen {\color{editcolor}and, as we saw in Section~\ref{sec:G0_reduction}, the fixed neck Dirichlet setup alone could not support a standalone even dimensional bulk reduction.} In this section, we elevate the geodesic neck length $b$ to a dynamical variable, extend our symmetry classification and symplectic reduction to $\delta b \neq 0$, {\color{editcolor}close the remaining bulk obstructions of Section~\ref{sec:G0_reduction},} and establish the exact equivalence of the resulting partition function to the full 0+1D $\phi^4$ quantum mechanics.

\subsection{Promoting the Neck Modulus and Restoring the Zero Mode}
\label{sec:zero_mode_restoration}

Because the missing scalar zero mode $\phi_0 = \frac{b}{2\beta}$ is directly proportional to a geometric quantity (the proper length $b$ of the inner geodesic neck) restoring the $\phi_0$ integration has an immediate gravitational interpretation: summing over the neck geometry of the trumpet. Consider a dynamical neck setup that integrates the fixed $b$ partition function~\eqref{eq:Z_8_master_fixed_b} over positive neck lengths $b > 0$ (required both geometrically and for the global bijection~\eqref{eq:global_bijection}) with some weight $W(b)$:
\begin{align}
    Z_{\mathrm{dyn}}(\beta) = \int_0^{\infty} db\,W(b)\,Z(\beta, b).
    \label{eq:Z_dyn_ansatz}
\end{align}
Changing variables from $b$ to $\phi_0$ via $b = 2\beta\phi_0$ ($db = 2\beta\,d\phi_0$) and substituting~\eqref{eq:Z_8_master_fixed_b} gives
\begin{align}
    Z_{\mathrm{dyn}}(\beta) = \int_0^{\infty} d\phi_0\,\sqrt{\frac{c_2}{\pi\alpha\beta}}\,W(2\beta\phi_0) \int_{\{\phi_\perp\}} \mathcal{D}_{\mathrm{QM}}\phi_\perp\,e^{-S_{\partial\Sigma_{\mathrm{Rim}}}[\phi]}.
\end{align}
Remarkably, recalling $m_{\mathrm{QM}} = 2c_2$, the prefactor $\sqrt{\frac{c_2}{\pi\beta}} = \sqrt{\frac{m_{\mathrm{QM}}}{2\pi\beta}}$ matches the exact zero mode factor $\mathcal{C}_0$ of the canonical quantum mechanical measure~\eqref{eq:QM_measure_exact} identically, leaving only $1/\sqrt{\alpha}$:
\begin{align}
    Z_{\mathrm{dyn}}(\beta) = \frac{1}{\sqrt{\alpha}} \int_{\phi_0 > 0} \mathcal{D}_{\mathrm{QM}}\phi\,W(2\beta\phi_0)\,\exp\!\left(-\oint_0^\beta du\left[c_2(\phi')^2 + c_1\phi^2 + c_2\phi^4 + c_0\right]\right).
    \label{eq:Z_8_weighted_over_b}
\end{align}

Before concluding that~\eqref{eq:Z_8_weighted_over_b} reproduces the 0+1D $\phi^4$ model, {\color{editcolor}the following points (including the two Dirichlet obstructions diagnosed in Section~\ref{sec:G0_reduction})} must be justified rigorously:
\begin{enumerate}
    \item We naively integrated over $b$ in~\eqref{eq:Z_dyn_ansatz} without checking how allowing $\delta b \neq 0$ modifies the neck boundary conditions, which actually resolves the Case~4 odd-dimensionality / twist obstruction of Section~\ref{sec:G0_reduction}, and extends the Atiyah-Bott symplectic form of Section~\ref{sec:bulk_reduction} (where $\delta A_N = 0$ was used repeatedly).
    \item The resulting dynamical neck setup must generate the weight $W(b)$ from the path integral itself, rather than inserting $W(b) = 1$ by hand, {\color{editcolor}while ultimately eliminating the Dirichlet boundary incompatibility with $\mathcal{J} = *T$ so that the bulk Pfaffian reduction~\eqref{eq:sqrt_detg_Pf} holds strictly.}
    \item The geometric positivity condition $b > 0$ restricts the zero mode domain to $\phi_0 > 0$ rather than $\phi_0 \in \mathbb{R}$, whose effect on the $\phi^4$ partition function must be accounted for.
\end{enumerate}
{\color{editcolor}We first construct the minimal local BF deformation in Sections~\ref{sec:extended_symmetries}-\ref{sec:extended_symplectic} (resolving point~1 and generating $W(b)$), resolve point~3 in Section~\ref{sec:phi4_equivalence}, and finally resolve the remaining $\mathcal{J}$ invariance requirements of point~2 completely in Section~\ref{sec:hybrid_double_trumpet}.}

\subsection{Local Mixed Neck Boundary Condition and Extended Symmetry Classification}
\label{sec:extended_symmetries}

First, note that adding a neck boundary term $S_{\mathrm{neck}}$ to make the variational principle well posed leaves the canonical symplectic potential $\theta^c$ in~\eqref{eq:theta_c} and symplectic form $\Omega^c$ in~\eqref{eq:Canonical_Symplectic_Form} completely unchanged, provided $S_{\mathrm{neck}}$ contains no Euclidean time derivatives $\partial_u$. We can therefore apply the exact same canonical machinery from Section~\ref{sec:symmetries}.

Relaxing the Dirichlet condition~\eqref{eq:Dirichlet_neck} ($\delta A_N = 0$) leaves the second line of the full variation~\eqref{eq:action_full_variation} nonzero at the neck $r = r_N$:
\begin{align}
    \delta S_{\mathrm{bulk}}\Big|_{r_N} = k\oint_0^\beta du\,\Tr(B_N\,\delta A_N) = k\oint_0^\beta du\left(\frac{1}{2}B_N^0\,\delta A_N^0 - B_N^-\,\delta A_N^+ - B_N^+\,\delta A_N^-\right).
    \label{eq:delta_S_neck_raw}
\end{align}
Using the BF-JT dictionary~\eqref{eq:bf_jt_dictionary}, imposing $A_N^+ = A_N^- = 0$ still enforces the local geodesic frame conditions ($e_u^2 = 0$, $\omega_u = 0$), while $A_N^0(u) = e_u^1(u)$ encodes the induced proper metric along the neck. Importantly, once $A_N^0(u)$ is allowed to vary freely (rather than fixed by Dirichlet BC), belonging to the hyperbolic holonomy class $[M_b]$ with $M_b = \operatorname{diag}(e^{b/2}, e^{-b/2})$ only fixes the circle integral $\oint_0^\beta du\,A_N^0(u) = b$, not $A_N^0(u)$ directly:
\begin{align}
    A_N(u) = A_N^0(u)L_0 = \left(\frac{b}{\beta} + A_{N,\perp}^0(u)\right)L_0, \qquad \oint_0^\beta du\,A_{N,\perp}^0(u) = 0.
    \label{eq:AN_general_Cartan}
\end{align}

To allow $\delta A_N^0 \neq 0$ (and hence $\delta b \neq 0$), we introduce the simplest tension boundary term at the neck,
\begin{align}
    S_{\mathrm{neck}} = -\frac{k\mu_0}{2}\oint_0^\beta du\,A_N^0(u) = -\frac{k\mu_0}{2}\,b,
    \label{eq:S_neck}
\end{align}
where $\mu_0$ is a constant neck tension parameter (which vanishes for a tensionless neck, $\mu_0 = 0$). Since $S_{\mathrm{neck}}$ contains no $u$ derivatives, $\Omega^c$ is unchanged. Combining~\eqref{eq:delta_S_neck_raw} and $\delta S_{\mathrm{neck}}$ gives the total neck variation,
\begin{align}
    \delta(S_{\mathrm{bulk}} + S_{\mathrm{neck}})\Big|_{r_N} = k\oint_0^\beta du\left[\frac{1}{2}(B_N^0 - \mu_0)\,\delta A_N^0 - B_N^-\,\delta A_N^+ - B_N^+\,\delta A_N^-\right].
    \label{eq:delta_S_neck_total}
\end{align}
We therefore impose the local mixed boundary condition instead (Neumann on $A_N^0$, Dirichlet on $A_N^\pm$):
\begin{align}
    B_N^0(u) = \mu_0, \qquad A_N^+(u) = A_N^-(u) = 0,
    \label{eq:mixed_neck_BC}
\end{align}
leaving $A_N^0(u)$ (with $\oint_0^\beta A_N^0 > 0$) and $B_N^\pm(u)$ completely unconstrained. In first order JT language~\eqref{eq:bf_jt_dictionary}, this sets the normal dilaton component $\phi^1 = n^a\partial_a\Phi = \mu_0$ along the geodesic neck while letting the proper length $b$ fluctuate freely.\footnote{As we discuss in Section~\textcolor{editcolor}{\ref{sec:hybrid_double_trumpet}}, fixing $A_N^\pm = 0$ directly as Dirichlet conditions actually breaks the local $\mathrm{SO}(2)$ frame rotation invariance at the neck since it treats $e^1_u, e^2_u$ asymmetrically and freezes transverse off-shell wiggles of the neck boundary, treating it as a frame fixed geodesic neck in BF theory rather than a freely fluctuating metric JT worldline. {\color{editcolor}For the same reason, $\delta A_N^\pm = 0$ still prevents $\mathcal{J} = *T$ from strictly preserving $T\mathcal{M}_f$ on the transverse modes, which we resolve completely in Section~\ref{sec:hybrid_double_trumpet}.} Therefore, this choice is not ``natural'' in the metric formulation sense.}

We now update the symmetry classification of Section~\ref{sec:most_general_lambda}. Because the rim and neck are disconnected, Cases~1, 2, and~3 (which all have $\lambda_N = 0$) are completely unaffected. For neck transformations ($\lambda_R = 0$, $\lambda_N \neq 0$), we check compatibility with~\eqref{eq:mixed_neck_BC} using~\eqref{eq:gauge_transformation_Neck}:
\begin{itemize}
    \item Preserving $B_N^0(u) = \mu_0$ requires $\delta_\lambda B_N^0 = 2B_N^+\lambda_N^- - 2B_N^-\lambda_N^+ = 0$. Since $B_N^+(u)$ and $B_N^-(u)$ are independent free fields, this forces $\lambda_N^+(u) = \lambda_N^-(u) = 0$.
    \item With $\lambda_N^\pm = 0$, the remaining condition $\delta_\lambda A_N^\pm = 0$ is satisfied identically on $A_N^\pm = 0$ without restricting $\lambda_N^0(u)$.
\end{itemize}
Consequently, the most general neck parameter compatible with~\eqref{eq:mixed_neck_BC} is an arbitrary periodic function:
\begin{align}
    \lambda_N(u) = s(u)L_0, \qquad s(u) \in C^\infty(S^1_\beta).
    \label{eq:most_general_lambda_neck_Neumann}
\end{align}
Under this transformation, $\delta_\lambda A_N^0(u) = s'(u)$, so $S_{\mathrm{neck}}$ is strictly invariant,
$$\delta_\lambda S_{\mathrm{neck}} = -\frac{k\mu_0}{2}\oint_0^\beta du\,s'(u) = 0$$
Evaluating the canonical symplectic form~\eqref{eq:Omega_c_bulk} with $\lambda_R = 0$ gives,
\begin{align}
    \Omega^c(X_\lambda, \delta) = +k\Tr\big(s(u)L_0\,\delta B_N(u)\big) = \frac{k}{2}\,s(u)\,\delta B_N^0(u) = 0,
    \label{eq:Omega_c_LH_vanishes}
\end{align}
because $B_N^0(u) = \mu_0$ is fixed ($\delta B_N^0 = 0$).

Therefore, Case~4 of Section~\ref{sec:most_general_lambda} is replaced by a genuine residual gauge redundancy: the full loop group $LH := \{e^{s(u)L_0} : s(u) \in C^\infty(S^1_\beta)\}$, whose volume $\mathrm{Vol}(LH) = \mathrm{Vol}(LH/H)\,\mathrm{Vol}(H)$ must be quotiented out in the definition of the dynamical neck path integral. Decomposing $s(u) = s_0 + s_\perp(u)$ into its constant zero mode ($s_0 \in \mathbb{R}$, generating $H \subset LH$) and its zero mean part ($\oint_0^\beta s_\perp = 0$, generating $LH/H$) reveals two separate roles:
\begin{enumerate}
   
 \item \textbf{Zero mean sector $LH/H$ (restoring $A_N = \frac{b}{\beta} L_0$):} Under $s_\perp(u)$, $\delta_\lambda A_N = s_\perp'(u) L_0$ leaves the neck length $b = \oint A_N^0$ invariant and shifts only the zero mean piece linearly, $\delta_\lambda A_{N,\perp}^0 = s_\perp'(u)$. We can therefore gauge fix $A_{N,\perp}^0(u) = 0$ via $F(s_\perp) = A_{N,\perp}^0 + s_\perp' = 0$, restoring the constant neck representative $A_N(u) = \frac{b}{\beta} L_0$ by gauge choice rather than by a Dirichlet constraint. Because $\Omega_c(X_{s_\perp L_0}, \delta) = 0$ and $A_{N,\perp}^0$ does not alter the holonomy $[M_b]$, this gauge fixing can be performed directly at the bulk $(A,B)$ stage\eqref{eq:Z_0}-\eqref{eq:Z_1}: integrating out $\mathcal{D}A_{N,\perp}^0$ against $\Delta[A_{N,\perp}^0]$ sets $A_{N,\perp}^0 = 0$, canceling $\operatorname{Vol}(LH/H)$ against the quotient leaving behind the Faddeev-Popov determinant
\begin{equation}
    \det\nolimits'(\partial_u)
    = \prod_{n=1}^{\infty} \omega_n^2
    = \prod_{n=1}^{\infty} \left(\frac{2\pi n}{\beta}\right)^2
    = \beta
\end{equation}
under the same Riemann zeta regularization used in \eqref{eq:JT_trumpet_exact} and~\eqref{eq:measure_ratio_result}. Importantly, in the $L^2(S^1_\beta)$ normalized measures, we have
\begin{equation}
    \mathcal{D}A_N^0 = (\sqrt{\beta}\,dA_{N,0}^0)\,\mathcal{D}A_{N,\perp}^0 \qquad \operatorname{Vol}(LH) = (\sqrt{\beta}\int ds_0)\,\operatorname{Vol}(LH/H)
\end{equation}

Substituting $A_{N,0}^0 = b/\beta$ cancels both the $\sqrt{\beta}$ normalization factors and $\det\nolimits'(\partial_u) = \beta$ of the quotient volume exactly.
\begin{equation}
    \frac{1}{\operatorname{Vol}(LH)}
    \int \mathcal{D}A_N^0\,(\cdots)
    \xrightarrow{A_{N,\perp}^0 = 0}
    \frac{\det\nolimits'(\partial_u)}{\sqrt{\beta}\int ds_0}
    \int_0^\infty \left(\sqrt{\beta}\,\frac{db}{\beta}\right)(\cdots)
    = \frac{1}{\int ds_0}\int_0^\infty db\,(\cdots).
\end{equation}
So, there remains no extra $b$ or $\beta$ dependent factor and the prefactor $\tilde{\mathcal{N}} = 1$ is preserved.

    \item \textbf{Zero mode sector $H$ (twist gauge fixing):} The constant mode $s_0 \in \mathbb{R}$ is precisely the stabilizer $H = \{e^{s_0 L_0}\}$ that previously appeared only as a parametrization redundancy of $g(u)$ in Section~\ref{sec:radial_transport} (and carried a nonzero charge $Q_N$ under Dirichlet BC). Under the local Neumann condition~\eqref{eq:mixed_neck_BC}, $H$ is now promoted to a genuine gauge redundancy. Its Faddeev-Popov identity is simply,
    \begin{align}
        1 = \int_{-\infty}^{\infty} ds_0\,\delta(s_0).
        \label{eq:FP_H}
    \end{align}
    Factoring out $\mathrm{Vol}(H)$ cancels the leftover quotient volume $\int ds_0$ and leaves behind a single delta function $\delta(s_0)$ inside the path integral over the extended flat connection coordinates $(t^a; s, b)$ that we construct next.
\end{enumerate}

\subsection{Extended Symplectic Form and Exact Block-Pfaffian Factorization}
\label{sec:extended_symplectic}

We now verify how releasing $b$ ($\delta b \neq 0$) and unfreezing the twist $H$ modifies the Atiyah-Bott symplectic form $\Omega$ on the space of flat connections {\color{editcolor}(resolving Obstruction~1 of Section~\ref{sec:G0_reduction})}. Having already consumed $LH/H$ to gauge fix $A_N = \frac{b}{\beta}L_0$, we keep $H$ unfrozen until~\eqref{eq:FP_H} is applied. The moduli space of flat connections with free $b > 0$ and unfrozen twist $s \in \mathbb{R}$ is therefore enlarged from $LG/H$ (dimension $2N = 6K + 2$) to $LG \times \mathbb{R}_+$ (now {\color{editcolor}genuinely} even dimension $2N + 2 = 6K + 4$), parametrized by the extended chart $(t^1, \dots, t^{2N};\, s, b)$. Here $(s, b)$ form the standard Fenchel-Nielsen twist-length pair~\cite{Wolpert1983}: $b$ encodes the angular neck holonomy $A_N(b) = \frac{b}{\beta}L_0$, while we factor the constant $H$ twist manifestly out of the rim Wilson line~\eqref{eq:G_rim_stripping} by writing,
\begin{align}
    g(u; s, t) = e^{s L_0} g_0(u; t), \qquad g_0(u; t) \in LG/H.
    \label{eq:g_factorized_s}
\end{align}

The first modification enters in the tangent 1-form $v_i = \partial A_0 / \partial x^i$ of~\eqref{eq:calculation_va}, where now $\partial A_N / \partial x^i \neq 0$ along the $b$ direction. Retaining $G(r_N, u) = \mathbbm{1}$ and the definition $z_i := G^{-1}\partial_i G$ (with $z_i(r_N) = 0$ and $z_i(r_R) = \epsilon^{L_0}\xi_i\epsilon^{-L_0}$), differentiating~\eqref{eq:radial_parallel_transport} yields
\begin{align}
    v_i = \frac{\partial A_0}{\partial x^i} = D_{A_0} z_i + G^{-1}\frac{\partial A_N}{\partial x^i}G\,du = D_{A_0} z_i + \frac{\delta_i b}{\beta}\,\hat{\chi}_0\,du,
    \label{eq:extended_vi}
\end{align}
where we defined $\hat{\chi}_0 := G^{-1}L_0 G$, which satisfies $D_{A_0}\hat{\chi}_0 = 0$ throughout $\mathcal{M}$ and reduces on the rim to $\hat{\chi}_0(r_R, u) = \epsilon^{L_0}\chi_0(u)\epsilon^{-L_0}$ with $\chi_0 = g^{-1}L_0 g$.

Substituting~\eqref{eq:extended_vi} into the Atiyah-Bott symplectic form~\eqref{eq:Omega_AB} produces two extra cross terms proportional to $\delta b$:
\begin{align}
    \Omega_{\mathrm{ext}}(v_1, v_2)
    &= 2\alpha\int_{\mathcal{M}} \Tr(D_{A_0} z_1 \wedge D_{A_0} z_2) \notag\\
    &\quad + \frac{2\alpha\,\delta_2 b}{\beta}\int_{\mathcal{M}} \Tr(D_{A_0} z_1 \wedge \hat{\chi}_0\,du)
- \frac{2\alpha\,\delta_1 b}{\beta}\int_{\mathcal{M}} \Tr(D_{A_0} z_2 \wedge \hat{\chi}_0\,du).
\end{align}
Using $D_{A_0}\hat{\chi}_0 = 0$, each cross term is an exact 2-form, $$\Tr(D_{A_0} z_1 \wedge \hat{\chi}_0\,du) = d\big(\Tr(z_1\hat{\chi}_0)\,du\big)$$ 
Applying Stokes' theorem on $\mathcal{M} = [r_N, r_R] \times S^1_\beta$ (orientation $dr \wedge du$), dropping the neck terms via $z_i(r_N) = 0$, and canceling $\epsilon^{\pm L_0}$ by cyclicity of the trace collapses $\Omega_{\mathrm{ext}}$ completely onto the rim:
\begin{align}
    \Omega_{\mathrm{ext}}(v_1, v_2)
    &= 2\alpha\oint_{\mathrm{Rim}} du\,\Tr(\xi_1 D_a \xi_2)
     + \frac{2\alpha\,\delta_2 b}{\beta}\oint du\,\Tr(z_1\hat{\chi}_0)\Big|_{r_N}^{r_R}
     \notag\\
     &- \frac{2\alpha\,\delta_1 b}{\beta}\oint du\,\Tr(z_2\hat{\chi}_0)\Big|_{r_N}^{r_R} \notag\\
    &= 2\alpha\oint_{\mathrm{Rim}} du\,\Tr(\xi_1 D_a \xi_2)
     + \frac{2\alpha\,\delta_2 b}{\beta}\oint_{\mathrm{Rim}} du\,\Tr(\xi_1\chi_0)
- \frac{2\alpha\,\delta_1 b}{\beta}\oint_{\mathrm{Rim}} du\,\Tr(\xi_2\chi_0).
    \label{eq:Omega_ext_rim}
\end{align}

To evaluate the Pfaffian of $\Omega_{\mathrm{ext}}$, we can compute its matrix elements in the new basis $(\partial_s, \partial_b, \partial_{t^a})$. From~\eqref{eq:g_factorized_s}, the coordinate variations satisfy,
\begin{align}
    \delta_s s &= 1, & \delta_s b &= 0, & \xi_s &= g^{-1}\frac{\partial g}{\partial s} = \chi_0(u), \notag\\
    \delta_b s &= 0, & \delta_b b &= 1, & \xi_b &= 0, \notag\\
    \delta_{t^a} s &= 0, & \delta_{t^a} b &= 0, & \xi_a &= g^{-1}\frac{\partial g}{\partial t^a}.
\end{align}
Substituting into~\eqref{eq:Omega_ext_rim} and using $D_a\chi_0 = 0$ and $\Tr(\chi_0^2) = \Tr(L_0^2) = \frac{1}{2}$ yields,
\begin{align}
    \Omega_{\mathrm{ext}}(\partial_s, \partial_b) &= \frac{2\alpha}{\beta}\oint_0^\beta du\,\Tr(\chi_0^2) = \alpha, \notag\\
    \Omega_{\mathrm{ext}}(\partial_s, \partial_{t^a}) &= 2\alpha\oint_0^\beta du\,\Tr(\chi_0 D_a\xi_a) = -2\alpha\oint_0^\beta du\,\Tr\big((D_a\chi_0)\xi_a\big) = 0, \notag\\
    \Omega_{\mathrm{ext}}(\partial_b, \partial_{t^a}) &= -\frac{2\alpha}{\beta}\oint_0^\beta du\,\Tr(\xi_a\chi_0) =: C_a, \notag\\
    \Omega_{\mathrm{ext}}(\partial_{t^a}, \partial_{t^{a'}}) &= 2\alpha\oint_0^\beta du\,\Tr(\xi_a D_a\xi_{a'}) = \Omega_{aa'}(t)\Big|_{\text{fixed }b}.
    \label{eq:Omega_ext_components}
\end{align}
Grouping the cross terms into the column vector $C = (C_1, \dots, C_{2N})^T$ ($2N = 6K + 2$), the $(2N + 2)\times(2N + 2)$ matrix $\Omega_{\mathrm{ext}}$ takes the following block form,
\begin{align}
    \Omega_{\mathrm{ext}} = \begin{pmatrix}
        0 & +\alpha & 0 \\
        -\alpha & 0 & C^T \\
        0 & -C & \Omega_{(t)}\big|_{\text{fixed }b}
    \end{pmatrix}.
    \label{eq:Omega_ext_matrix}
\end{align}

Remarkably, $C$ terms does not even enter the full determinant and so does the Pfaffian, due to the specific form of $\Omega_{\mathrm{ext}}$.
\begin{align}
    \det\Omega_{\mathrm{ext}} = \alpha^2\det\!\left(\Omega_{(t)}\big|_{\text{fixed }b}\right)
    \qquad \Longrightarrow \qquad
    \big|\operatorname{Pf}\Omega_{\mathrm{ext}}(t; s, b)\big| = \alpha\,\big|\operatorname{Pf}\Omega_{ab}(t)\big|_{\text{fixed }b}.
    \label{eq:Pfaffian_factorization}
\end{align}
{\color{editcolor}Notice also that setting $\delta b = 0$ drops the second row and column of~\eqref{eq:Omega_ext_matrix}, leaving the first row and column identically zero, which verifies directly the degeneracy $\partial_s \in \ker\Omega|_{\text{fixed }b}$ behind Obstruction~1 of Section~\ref{sec:G0_reduction}! Once $b$ is promoted, $(s,b)$ pair non-degenerately with $\Omega_{\mathrm{ext}}(\partial_s, \partial_b) = \alpha$, and the extended symplectic measure} factorizes cleanly into the Fenchel-Nielsen measure $(\alpha\,ds\,db)$ times the exact fixed $b$ measure reduced in Sections~\ref{sec:bulk_reduction}-\ref{sec:riccati_linearization}:
\begin{align}
    \left(\prod_{a=1}^{2N} dt^a\right) ds\,db\,\big|\operatorname{Pf}\Omega_{\mathrm{ext}}(t; s, b)\big|
    = (\alpha\,ds\,db)\,\Big(\mathcal{D}[\xi]\,\big|\operatorname{Pf}\Omega(\xi)\big|\Big)\Big|_{\text{fixed }b}.
    \label{eq:extended_measure_factorized}
\end{align}
Because all subsequent frame changes in Sections~\ref{sec:LN_minus_reduction}-\ref{sec:QM_measure} act strictly within the fixed $b$ subspace, the factor $(\alpha\,ds\,db)$ carries through the same. {\color{editcolor}(We emphasize, however, that because the local mixed condition~\eqref{eq:mixed_neck_BC} still pins $A_N^\pm = 0$ (and $A_{N,\perp}^0 = 0$ after $LH/H$ gauge fixing) Obstruction~2 of Section~\ref{sec:G0_reduction} is not yet fully removed at the level of the Hodge splitting: thus here we adopt the Atiyah-Bott symplectic measure $|\operatorname{Pf}\Omega_{\mathrm{ext}}|$ directly, and we will recover the exact same measure from a completely boundary unconstrained Hodge reduction in Section~\ref{sec:hybrid_double_trumpet}.)}

Combining~\eqref{eq:extended_measure_factorized}, the $H$ twist gauge fixing $\delta(s)$ from~\eqref{eq:FP_H}, the neck tension factor $e^{-S_{\mathrm{neck}}} = e^{+\frac{k\mu_0}{2}b}$ from~\eqref{eq:S_neck}, and the fixed $b$ path integral formula~\eqref{eq:Z_8_master_fixed_b} (via~\eqref{eq:Z_8_weighted_over_b} with $W(b) = \alpha e^{\frac{k\mu_0}{2}b}$) yields the dynamical neck partition function:
\begin{align}
    Z_{\mathrm{dyn}}(\beta)
    &= \sqrt{\alpha}\int_{-\infty}^{\infty} ds\,\delta(s) \int_{\phi_0 > 0} \mathcal{D}_{\mathrm{QM}}\phi\,\exp\!\left(k\mu_0\beta\phi_0 - \oint_0^\beta du\left[c_2(\phi')^2 + c_1\phi^2 + c_2\phi^4 + c_0\right]\right) \notag\\
    &= \sqrt{\alpha}\int_{\phi_0 > 0} \mathcal{D}_{\mathrm{QM}}\phi\,\exp\!\left(-\oint_0^\beta du\left[c_2(\phi')^2 + c_1\phi^2 + c_2\phi^4 - k\mu_0\phi + c_0\right]\right),
    \label{eq:Z_9_final}
\end{align}
where we used $\beta\phi_0 = \oint_0^\beta du\,\phi(u)$ to naturally rewrite the neck tension term as a local linear source $-k\mu_0\phi(u)$.

Finally, we fix the normalization constant $\alpha$ of the Atiyah--Bott form~\eqref{eq:Omega_AB}. From~\eqref{eq:Omega_ext_components}, the symplectic pairing on the Fenchel-Nielsen coordinates $(s, b)$ is $\Omega_{\mathrm{ext}}|_{s,b} = \alpha\,ds \wedge db$. Matching this to the canonical Weil-Petersson symplectic form $\omega_{\mathrm{WP}} = ds \wedge db$~\cite{Wolpert1983, Goldman1984, SaadShenkerStanford2019} fixes
\begin{align}
    \alpha = 1,
    \label{eq:alpha_equals_one}
\end{align}
which simultaneously matches the standard trumpet normalization $\sqrt{\frac{\gamma}{2\pi\beta}}e^{-\frac{\gamma b^2}{2\beta}}$ in~\eqref{eq:JT_trumpet_exact} and sets $\sqrt{\alpha} = 1$ in~\eqref{eq:Z_9_final}.

\subsection{Exact Equivalence to 0+1D $\phi^4$ Quantum Mechanics}
\label{sec:phi4_equivalence}

Setting the neck tension to zero ($\mu_0 = 0$, corresponding to zero normal dilaton flux $B_N^0 = 0$, $S_{\mathrm{neck}} = 0$ and zero linear source for $\phi(u)$) together with $\alpha = 1$, our dynamical neck BF partition function~\eqref{eq:Z_9_final} takes the exact canonical quantum mechanical form
\begin{align}
    Z_{\mathrm{dyn}}(\beta) = \int_{\phi_0 > 0} \mathcal{D}_{\mathrm{QM}}\phi\,\exp\!\left(-\oint_0^\beta du\left[\frac{m_{\mathrm{QM}}}{2}(\phi')^2 + V(\phi)\right]\right),
    \label{eq:Z_dyn_half_space}
\end{align}
describing a 1D quantum particle with mass and quartic potential fixed directly by the BF rim parameters~\eqref{eq:coupling_dictionary}:
\begin{align}
    m_{\mathrm{QM}} = 2c_2 = k\gamma > 0, \qquad
    V(\phi) = \frac{k\gamma}{2}\big(\phi^2 - m^2\big)^2 = c_2\phi^4 + c_1\phi^2 + c_0.
    \label{eq:QM_Hamiltonian_dictionary}
\end{align}
(As noted in Section~\ref{sec:riccati_bijection}, replacing $-m^2$ with $+m^2$ in~\eqref{eq:Boundary_Action_Rim_compatible} yields the single well potential $\frac{k\gamma}{2}(\phi^2 + m^2)^2$ with $c_1 > 0$, while keeping $\mu_0 \neq 0$ turns on an explicit linear source term $-k\mu_0\phi$.)

We can now address the remaining positivity restriction $\phi_0 > 0$ inherited from $b > 0$. At $\mu_0 = 0$, both the Euclidean action $S[\phi] = \oint_0^\beta du\big[\frac{m_{\mathrm{QM}}}{2}(\phi')^2 + V(\phi)\big]$ and the canonical measure~\eqref{eq:QM_measure_exact} are strictly invariant under the global $\mathbb{Z}_2$ reflection $\phi(u) \mapsto -\phi(u)$ (acting on Fourier modes as $(\phi_0, p_n, q_n) \mapsto (-\phi_0, -p_n, -q_n)$). Since the single hyperplane $\phi_0 = 0$ has measure zero in the $\phi_0$ integral, splitting the full unconstrained $\phi^4$ path integral into $\phi_0 > 0$ and $\phi_0 < 0$ yields two identical halves:
\begin{align}
    Z_{\phi^4}^{\mathrm{QM}}(\beta)
    &= \int_{\phi_0 > 0} \mathcal{D}_{\mathrm{QM}}\phi\,e^{-S[\phi]} + \int_{\phi_0 < 0} \mathcal{D}_{\mathrm{QM}}\phi\,e^{-S[\phi]}
     = 2 \int_{\phi_0 > 0} \mathcal{D}_{\mathrm{QM}}\phi\,e^{-S[\phi]}.
\end{align}
Consequently, our dynamical neck quadratic BF partition function is exactly equal to half the partition function of the unconstrained 0+1D $\phi^4$ quantum mechanical model:
\begin{align}
    Z_{\mathrm{dyn}}(\beta) = \frac{1}{2}\,Z_{\phi^4}^{\mathrm{QM}}(\beta) = \frac{1}{2}\,\Tr\!\left(e^{-\beta H_{\phi^4}}\right), \qquad
    H_{\phi^4} = \frac{p^2}{2m_{\mathrm{QM}}} + \frac{k\gamma}{2}(\phi^2 - m^2)^2.
    \label{eq:exact_duality}
\end{align}

Geometrically, the restriction to $\phi_0 > 0$ (and hence the factor of $\frac{1}{2}$) originates at the holonomy gauge choice~\eqref{eq:holonomy_Mb},\eqref{eq:Dirichlet_neck}. The bulk $\mathrm{SL}(2,\mathbb{R})$ reflection $w = \bigl(\begin{smallmatrix}0 & 1 \\ -1 & 0\end{smallmatrix}\bigr)$ conjugates $M_b = e^{b L_0}$ into $M_{-b} = e^{-b L_0}$, leaving $q(u)$ invariant while swapping the two independent solutions $(\chi_1, \chi_2) \mapsto (\chi_2, -\chi_1)$ in~\eqref{eq:Hill_scalar} and mapping $\phi = -\chi_2'/\chi_2$ ($\phi_0 = +\frac{b}{2\beta}$) to the conjugate Riccati variable $\tilde{\phi} = -\chi_1'/\chi_1$ ($\tilde{\phi}_0 = -\frac{b}{2\beta}$). Restricting to $b > 0$ fixes this discrete redundancy, while the $\mathbb{Z}_2$ invariance $\phi \mapsto -\phi$ of~\eqref{eq:Z_dyn_half_space} identifies the resulting integral over half of the space with exactly half of the unconstrained $\phi^4$ partition function.

\par In particular, the energy spectrum $\{E_n\}$, spectral gaps, and all $\beta$ derivative thermodynamic observables (such as internal energy $E = -\partial_\beta\ln Z_{\mathrm{dyn}}$ and heat capacity) match those of the unconstrained $\phi^4$ anharmonic oscillator identically, while the overall factor of $\frac{1}{2}$ only shifts the free energy by $+\frac{\ln 2}{\beta}$ and the thermodynamic entropy by a constant $-\ln 2$. Similarly, normalized expectation values of any $\mathbb{Z}_2$ even observable $\mathcal{O}_{\mathrm{even}}[\phi]$ coincide identically with the full $\phi^4$ theory, whereas $\mathbb{Z}_2$ odd insertions (such as $\langle \phi_0 \rangle = \langle b \rangle/(2\beta) > 0$) directly reflect the geometric constraint on the neck length.

\par Finally, we specify the parameter space of the dual model. From the way we set up the quadratic action in the very beginning, \eqref{eq:Boundary_Action_Rim_compatible} the kinetic and quartic coefficients in $S_{\partial\Sigma_{\mathrm{Rim}}}[\phi] = \oint_0^\beta du\big(c_2(\phi')^2 + c_1\phi^2 + c_2\phi^4 + c_0\big)$ both equal $c_2 = \frac{k\gamma}{2} > 0$. Nevertheless, there is no fine tuning between the couplings of the dual quantum mechanics. Because, rescaling to a canonically normalized, unit mass field $\tilde{\phi}(u) := \sqrt{m_{\mathrm{QM}}}\,\phi(u) = \sqrt{2c_2}\,\phi(u)$ converts the canonical measure~\eqref{eq:QM_measure_exact} directly into the unit mass path integral measure $\mathcal{D}_{\mathrm{QM}}^{(1)}\tilde{\phi}$ with no leftover Jacobian, and brings the action to the standard form
\begin{equation}
    S_{\partial\Sigma_{\mathrm{Rim}}}[\tilde{\phi}]
    = \oint_0^\beta du\left(\frac{1}{2}(\tilde{\phi}')^2 + \frac{1}{2}\omega^2\tilde{\phi}^2 + g\,\tilde{\phi}^4 + c_0\right),
    \quad
    \omega^2 := \frac{c_1}{c_2} \in \mathbb{R},
    \quad
    g := \frac{1}{4c_2} = \frac{1}{2k\gamma} > 0.
    \label{eq:phi4_canonical_rescaled}
\end{equation}
Varying $(c_2, c_1)$ therefore spans the entire unconstrained two parameter family of 0+1D $\mathbb{Z}_2$ symmetric $\phi^4$ quantum mechanics including the single well anharmonic oscillator ($\omega^2 > 0$), the pure quartic oscillator ($\omega^2 = 0$), and the double well model ($\omega^2 < 0$, with $\omega^2 = -2m^2$ for our benchmark action \eqref{eq:coupling_dictionary}) equally and non-perturbatively at all finite $\beta > 0$.

\subsection{Covariant Realization: Hybrid Double Trumpet and Fluctuating-Length (Anti FZZT) Boundary}
\label{sec:hybrid_double_trumpet}

It is important to note the physical {\color{editcolor}and mathematical} scope of the local mixed neck condition~\eqref{eq:mixed_neck_BC} ($B_N^0 = \mu_0$, $A_N^\pm = 0$) we used above. While this condition is local in BF variables, yields a well posed variational principle, {\color{editcolor}cures Obstruction~1 of Section~\ref{sec:G0_reduction}}, and preserves the exact block Pfaffian factorization~\eqref{eq:Pfaffian_factorization} with flat weight $W(b) = 1$ (at $\mu_0 = 0$), fixing $A_N^\pm = 0$ directly as Dirichlet conditions breaks the local $\mathrm{SO}(2)$ frame rotation invariance at the neck and freezes transverse off shell fluctuations of the inner boundary{\color{editcolor}; and, as noted in Section~\ref{sec:extended_symplectic}, leaves Obstruction~2 ($\mathcal{J}$ invariance of the Hodge decomposition) unresolved on those Dirichlet fixed modes}. In other words, it describes a frame fixed geodesic neck in BF theory rather than a freely fluctuating dynamical boundary in metric JT gravity.

\par If instead one imposes a local $\mathrm{SO}(2)$ covariant geodesic boundary condition such as $K = 0$, $\partial_n\Phi = \mu$ on the neck (a dynamical end of the world brane~\cite{GaoJafferisKolchmeyer2022,BelaeyMarianiMertens2023}), the transverse neck fluctuations remain active in the Atiyah-Bott symplectic form and produce a nontrivial determinant contribution $W_{\mathrm{EOW}}(b) = \frac{e^{-\mu b}}{2\sinh(b/2)}$, which both breaks the flat measure and diverges in the UV as $b \to 0$.

We now show that the exact flat weight $W(b) = 1$ and more generally the linear source weight $W(b) = e^{-zb}$ admits a completely $\mathrm{SO}(2)$ covariant realization within our pure BF framework without adding bulk matter (preserving the bulk structure), negative tension branes, or UV divergences {\color{editcolor} and simultaneously closes Obstruction~2 of Section~\ref{sec:G0_reduction}}. The idea is to eliminate the interior neck boundary altogether by gluing our quadratic rim trumpet across the shared minimal geodesic of length $b$ to a standard linear JT trumpet (therefore a "half wormhole"), and then switching the auxiliary left asymptotic boundary from fixed length to fixed boundary cosmological constant. Luckily, this setup corresponds to attaching our trumpet to a  physically viable background object called $FZZT$ branes, equivalently calculating the genus-zero amplitude between $Z(\beta)$ in \eqref{eq:Z_8_master_fixed_b} and an anti FZZT brane, \cite{OkuyamaSakai2021} which is a very natural operation in the dual matrix ensemble. 

\subsubsection{Hybrid double trumpet and $(4N+2)\times(4N+2)$ Pfaffian factorization.}
Consider the hyperbolic cylinder topology,
\begin{equation}
    \mathcal{M}_{\mathrm{DT}} = [r_L, r_R] \times S^1_1,
    \qquad r \in [r_L, r_R] \;\;(r_L \to -\infty,\; r_R \to +\infty),
    \qquad \theta \sim \theta + 1,
\end{equation}
with bulk orientation $dr \wedge d\theta$. We use a common dimensionless angle coordinate $\theta\in [0,1]$ to allow the two asymptotic rims to carry independent renormalized lengths $\beta$ (right) and $\beta_L$ (left).
\begin{itemize}
    \item {Right rim ($r = r_R \to +\infty$, outward normal $+\partial_r$):} Let $u_R := \beta\theta \in [0,\beta)$ and the asymptotic factor $\epsilon_R = e^{-r_R}$, and impose our quadratic $LN_-$ invariant Robin boundary condition of Section~\ref{sec:rim_action} ($a_R^+ = 1$, $S_{\partial\Sigma_{\mathrm{Rim}_R}} = \frac{k\gamma}{2}\oint_0^\beta du_R\,(q_{\mathrm{DS},R} - m^2)^2$).
    \item {Left rim ($r = r_L \to -\infty$, outward normal $-\partial_r$):} Let (outward oriented boundary time) $\tilde{u}_L := -\beta_L\theta$ ($\tilde{u}_L \sim \tilde{u}_L + \beta_L$, so $A_{\tilde{u}_L} = -\frac{1}{\beta_L}A_\theta$) and the asymptotic factor $\epsilon_L = e^{r_L} \to 0$, stripping the radial scaling as $A_{\tilde{u}_L}(r_L) = \epsilon_L^{+L_0} a_L(\tilde{u}_L)\epsilon_L^{-L_0}$ and $B(r_L) = \epsilon_L^{L_0} b_L(\tilde{u}_L)\epsilon_L^{-L_0}$. Since $\int_0^1 d\theta\,\delta A_\theta = \int_0^{-\beta_L} d\tilde{u}_L\,\delta A_{\tilde{u}_L} = -\oint_0^{\beta_L} d\tilde{u}_L\,\delta A_{\tilde{u}_L}$, the left boundary term in $\delta S_{\mathrm{bulk}}$ takes the identical form $-k\oint_0^{\beta_L} d\tilde{u}_L\,\Tr(b_L\,\delta a_L)$ (now with a minus because its orientation is adapted). On this auxiliary rim we impose the standard asymptotic boundary condition $a_L^+ = 1$, $b_L^+ = \gamma_L$, $b_L^0 = \gamma_L a_L^0$ (leaving $b_L^-$ free off shell), with action $S_{\partial\Sigma_{\mathrm{Rim}_L}}^{\mathrm{JT}} = 2\gamma_{\mathrm{JT},L}\oint_0^{\beta_L} d\tilde{u}_L\,q_{\mathrm{DS},L}$ ($\gamma_{\mathrm{JT},L} := \frac{k\gamma_L}{2}$). Both Robin conditions are conserved under $LN_-^{(L)}$ ($\delta_{\mu_L} b_L^+ = 0$ and $\delta_{\mu_L}(b_L^0 - \gamma_L a_L^0) = 2\mu_L(b_L^+ - \gamma_L) = 0$), and $\frac{1}{2}\partial_{\tilde{u}_L}a_L^0$ inside $q_{\mathrm{DS},L}$ similarly generates the boundary corner term $+\frac{k}{2}b_L^+\delta a_L^0$ in $\Omega^c$ that cancels the bulk $LN_-^{(L)}$ charge as in~\eqref{eq:Omega_c_LN_minus}.
\end{itemize}
Crucially, because \emph{both} boundaries are asymptotic $\mathrm{AdS}_2$ rims satisfying $a_R^+ = 1$ and $a_L^+ = 1$, the gauge group splits into $G_0$ (vanishing at both $r_L$ and $r_R$) together with the residual $LN_-^{(R)} \times LN_-^{(L)}$ boundary symmetries. Thus both $a_R^0 = 0$ and $a_L^0 = 0$ arise strictly by genuine $LN_-$ gauge fixing, with zero ad-hoc $\mathrm{SO}(2)$ breaking anywhere on $\mathcal{M}_{\mathrm{DT}}$. {\color{editcolor}Even more importantly for our bulk machinery, prior to imposing the asymptotic DS constraints via the explicit delta functionals $\Delta[a_R^+ - 1]\,\Delta[a_L^+ - 1]$, \emph{no} Dirichlet boundary condition $\delta A_u = 0$ is placed on either $r_L$ or $r_R$. Consequently, in the Hodge decomposition~\eqref{eq:Hodge_decomp} with $\lambda|_{\partial\mathcal{M}_{\mathrm{DT}}} = \chi|_{\partial\mathcal{M}_{\mathrm{DT}}} = 0$, the compatible structure $\mathcal{J} = *T$ strictly preserves the full tangent space $T_{[A_0]}\mathcal{M}_f^{\mathrm{DT}}$, removing Obstruction~2 of Section~\ref{sec:G0_reduction} completely.}

Now, instead of anchoring radial parallel transport at the left end (which is now at $-\infty$) we anchor it at an interior reference slice $r = 0 \in (r_L, r_R)$ via $\partial_r G = G A_r$ with $G(0,\theta) = \mathbbm{1}$. Since $h \in G_0$ is unconstrained in the interior (arbitrary bulk gauge transformation), $G_0$ brings $A_\theta(0,\theta)$ to its constant hyperbolic representative $b L_0$ ($b > 0$), giving $A_0(r,\theta) = G^{-1}(b L_0\,d\theta)G + G^{-1}dG$. Writing $G(r_R,\theta) = g_R(\theta)\epsilon_R^{-L_0}$ and $G(r_L,\theta) = g_L(\theta)\epsilon_L^{-L_0}$ yields the exact parallel-transport relation~\eqref{eq:parallel_transport_a} on the right rim, while on the left rim we obtain
\begin{align}
    a_L(\tilde{u}_L)
    &= g_L(\tilde{u}_L)^{-1}\!\left(-\frac{b}{\beta_L}L_0\right)g_L(\tilde{u}_L)
      + g_L(\tilde{u}_L)^{-1}\partial_{\tilde{u}_L}g_L(\tilde{u}_L) \notag\\
    &= \hat{g}_L(\tilde{u}_L)^{-1}\!\left(+\frac{b}{\beta_L}L_0\right)\hat{g}_L(\tilde{u}_L)
      + \hat{g}_L(\tilde{u}_L)^{-1}\partial_{\tilde{u}_L}\hat{g}_L(\tilde{u}_L),
\end{align}
where $\hat{g}_L := w\,g_L$ uses the constant reflection element $w = \bigl(\begin{smallmatrix}0 & 1 \\ -1 & 0\end{smallmatrix}\bigr) \in \mathrm{SL}(2,\mathbb{R})$ ($w^{-1}L_0 w = -L_0$) and leaves $\xi_L := g_L^{-1}\delta g_L = \hat{g}_L^{-1}\delta\hat{g}_L$ unchanged.

Because $b L_0$ at $r = 0$ is stabilized by constant conjugation as before, there is a single diagonal parametrization redundancy now acting on both $(g_R, g_L) \mapsto (e^{c L_0}g_R, e^{c L_0}g_L)$ under $e^{c L_0}\in H_{\mathrm{diag}} \cong \mathbb{R}$. Quotienting by the same $H_{\mathrm{diag}}$ from the two leaves behind the relative "phase" that is encoded by the \emph{relative twist} $s$ between the two rims as a genuine physical modulus:
\begin{equation}
    g_R(\theta;\, s, t_R) = e^{s L_0}\,g_{R,0}(\theta;\, t_R),
    \qquad
    g_{R,0} \in LG/H,
    \qquad
    g_L(\theta;\, t_L) \in LG/H.
\end{equation}
{With Fourier cutoff $K$ ($2N = 6K + 2$), the total dimension of the reduced space $\mathcal{M}_f^{\mathrm{DT}}$ is $\dim\mathcal{M}_f^{\mathrm{DT}} = 2N + 2N + 2 = 4N + 2$ (even), {\color{editcolor}so both assumptions of Section~\ref{sec:G0_reduction} hold strictly and $\sqrt{\det g} = |\operatorname{Pf}\Omega_{\mathrm{DT}}|$ is now holds for any auxiliary 2D metric.}} In particular, the new chart encodes $(g_R, g_L,b)/H$ where each rim connection carries $6K +3$ free $d.o.f.$, quotienting eliminates $1$ and the geodesic neck $b$ we need to integrate over brings a new independent variable $+1$ giving $12K+6 = 4N + 2$. Equivalently, $a_R(\theta)$ and $a_L(\theta)$ each has $6K+3$ including the holonomy representatives $b_R$ and $b_L$, bulk flatness locks in $b_R = b_L$ and the open radial wilson line connecting the two asymptotic boundaries carries $+1$ non-redundant d.o.f that is the relative twist $s$ thus again $12K+6$. In short, $(b,s)$ are the Fenchel-Nielsen coordinate pair of the cylinder's interior throat and each copy of $2N$ are the independent edge modes living on the rims.

Following the same algebra we carried out in extension by the twist-length pair, varying $A_0$ gives the same $b$ contribution (here from $A_\theta(0,\theta)$), $v_i = D_{A_0}z_i + (\delta_i b)\hat{\chi}_0\,d\theta$ with $z_i = G^{-1}\partial_i G$ and $\hat{\chi}_0 = G^{-1}L_0 G$. Evaluating $\Omega_{\mathrm{DT}}(v_1, v_2) = 2\alpha\int_{\mathcal{M}_{\mathrm{DT}}}\Tr(v_1 \wedge v_2)$ by Stokes' theorem on $[r_L, r_R] \times S^1_1$ (noting that the minus sign from the lower endpoint $r_L$ cancels against $D_{A_\theta(r_L)} = -\beta_L D_{a_L}$ and $z_i(r = 0) = 0$ instead of $z_i(r_L) = 0$) yields,
\begin{equation}
\begin{aligned}
    \Omega_{\mathrm{DT}}(v_1, v_2)
    &= 2\alpha\oint_0^\beta du_R\,\Tr(\xi_{R,1} D_{a_R}\xi_{R,2})
      + 2\alpha\oint_0^{\beta_L} d\tilde{u}_L\,\Tr(\xi_{L,1} D_{a_L}\xi_{L,2}) \\
    &\quad + 2\alpha(\delta_2 b)\!\left(\frac{1}{\beta}\oint_0^\beta du_R\,\Tr(\xi_{R,1}\chi_R)
      - \frac{1}{\beta_L}\oint_0^{\beta_L} d\tilde{u}_L\,\Tr(\xi_{L,1}\chi_L)\right)
      - (1 \leftrightarrow 2),
\end{aligned}
\end{equation}
where $\chi_{R,L} := g_{R,L}^{-1}L_0 g_{R,L}$. In the basis $(\partial_s, \partial_b, \partial_{t_R^a}, \partial_{t_L^{a'}})$, the matrix elements directly generalize~\eqref{eq:Omega_ext_matrix} to the $(4N+2)\times(4N+2)$ skew symmetric block matrix (the left/right rims are independent)
\begin{equation}
    \Omega_{\mathrm{DT}} =
    \begin{pmatrix}
        0 & +\alpha & 0 & 0 \\
        -\alpha & 0 & C_R^T & C_L^T \\
        0 & -C_R & \Omega_{\mathrm{Rim}}^{(R)}\big|_{\text{fixed }b} & 0 \\
        0 & -C_L & 0 & \Omega_{\mathrm{Rim}}^{(L)}\big|_{\text{fixed }b}
    \end{pmatrix},
    \label{eq:Omega_DT_matrix}
\end{equation}
with $C_{R,a} := -\frac{2\alpha}{\beta}\oint_0^\beta du_R\,\Tr(\xi_{R,a}\chi_R)$ and $C_{L,a'} := +\frac{2\alpha}{\beta_L}\oint_0^{\beta_L} d\tilde{u}_L\,\Tr(\xi_{L,a'}\chi_L)$. Nicely the Pfaffian factorizes over the two rims and the same $\alpha$ factor as the contribution of the twist-length pair of the throat. The result is independent of the $C_{R,L}$.
\begin{equation}
    \big|\operatorname{Pf}\Omega_{\mathrm{DT}}(t_R, t_L;\, s, b)\big|
    = \alpha\,\big|\operatorname{Pf}\Omega_{\mathrm{Rim}}^{(R)}(t_R)\big|_{\text{fixed }b}\,
      \big|\operatorname{Pf}\Omega_{\mathrm{Rim}}^{(L)}(t_L)\big|_{\text{fixed }b}.
    \label{eq:Pfaffian_DT_factorization}
\end{equation}
{\color{editcolor}This exact factorization retroactively grounds the entire fixed $b$ single rim reduction of Sections~\ref{sec:bulk_reduction}-\ref{sec:riccati_linearization}: each rim factor $\big|\operatorname{Pf}\Omega_{\mathrm{Rim}}(t)\big|_{\text{fixed }b}$ on $\mathcal{M}_f[M_b] \cong LG/H$ drops straight out of the valid, boundary unconstrained double trumpet bulk reduction~\eqref{eq:Pfaffian_DT_factorization}, with zero reliance on any Dirichlet neck boundary condition.}

As shown in Section~\ref{sec:developing_map}~\eqref{eq:H_action_tau} (and mentioned in case 4), the relative twist $s$ shifts the right boundary time by $\tau_R(u_R) \mapsto \tau_R(u_R) + \frac{\beta}{b}s$ at fixed $\tau_L$. Shifting $s \mapsto s + b$ rotates the right rim by one full period ($\tau_R \mapsto \tau_R + \beta$) relative to the left, a $2\pi$ Dehn twist around the minimal geodesic of circumference $b$ that winds the radial Wilson line once around the neck ($e^{sL_0} \mapsto e^{(s+b)L_0}$) while returning both rims exactly to themselves. Because this discrete integer family of twists ($s \sim s + nb$, $n \in \mathbb{Z}$) describes the same hyperbolic geometry (which is a large diffeomorphism not continuously connected to the identity in $G_0$), quotienting by it restricts the physical twist to a single period $s \in [0, b)$. Integrating out $s$ at $\alpha = 1$ then generates the canonical Weil-Petersson gluing measure $\int_0^b ds\,db = b\,db$. Finally, carrying out the independent $LN_-^{(R)} \times LN_-^{(L)}$ reductions and using our exact linear JT trumpet~\eqref{eq:JT_trumpet_exact} on the left rim yields the exact hybrid double trumpet:
\begin{equation}
    Z_{\mathrm{DT}}(\beta, \beta_L)
    = \int_0^\infty b\,db\; Z(\beta, b)\, Z_{\mathrm{trumpet}}^{\mathrm{JT}}(\beta_L, b),
    \qquad
    Z_{\mathrm{trumpet}}^{\mathrm{JT}}(\beta_L, b)
    = \sqrt{\frac{\gamma_{\mathrm{JT},L}}{2\pi\beta_L}}\,e^{-\frac{\gamma_{\mathrm{JT},L} b^2}{2\beta_L}}.
    \label{eq:Z_DT_hybrid}
\end{equation}
(Setting the right rim to standard linear JT as a calibration check reproduces the JT double trumpet $\int_0^\infty b\,db\,Z_{\mathrm{trumpet}}^{\mathrm{JT}}(\beta, b)\,Z_{\mathrm{trumpet}}^{\mathrm{JT}}(\beta_L, b) = \frac{\sqrt{\beta\beta_L}}{2\pi(\beta + \beta_L)}$~\cite{SaadShenkerStanford2019} with unit normalization.)

\subsubsection{{Fluctuating-length (anti FZZT)} boundary and recovering exact $\phi^4$.}
\begin{figure}[h]
\centering
\resizebox{0.96\textwidth}{!}{%
\begin{tikzpicture}[scale=0.88]
  % (A) Hybrid double trumpet with Laplace-transformed auxiliary linear-JT rim
  \node[lab, anchor=west] at (-0.35, 1.45)
    {\textbf{(A)} Hybrid double trumpet with Laplace transformed auxiliary linear JT rim};
  \draw[surf] (0,0.9) .. controls (1.0,0.38) and (1.5,0.28) .. (2.0,0.28)
                      .. controls (2.5,0.28) and (3.0,0.38) .. (4.0,0.9);
  \draw[surf] (0,-0.9) .. controls (1.0,-0.38) and (1.5,-0.28) .. (2.0,-0.28)
                       .. controls (2.5,-0.28) and (3.0,-0.38) .. (4.0,-0.9);
  \wig{0,0}{0.25}{0.9}
  \wigcol{auxcol}{4,0}{0.25}{0.9}
  \draw[geo] (2.0,0) ellipse (0.085 and 0.28);
  \node[lab, asymcol] at (0,-1.25) {$\beta$ (quadratic)};
  \node[lab] at (2.0,-0.58) {$b$};
  \node[lab, auxcol] at (4.0,-1.25) {$\beta_L$ (linear JT)};
  \node[lab, align=left, anchor=west] at (4.7, 0)
    {$\displaystyle \int_0^\infty b\,db\; Z(\beta,b)
       \left[\int_0^\infty \frac{d\beta_L}{\beta_L}\,e^{-\xi\beta_L}\,Z_{\mathrm{trumpet}}^{\mathrm{JT}}(\beta_L, b)\right]$\\[6pt]
     $\displaystyle = \int_0^\infty b\,db\; Z(\beta,b)\left[\frac{e^{-zb}}{b}\right]$};

  % (B) Collapsed smooth geodesic anti-FZZT brane boundary
  \begin{scope}[yshift=-3.7cm]
    \node[lab, anchor=west] at (-0.35, 1.78)
      {\textbf{(B)} Equivalent half wormhole: closed geodesic ending on an anti FZZT brane};

    \begin{scope}[yshift=-0.42cm]
      \sheet{2.48}{-0.85}{0.75}{sheetA}{\textcolor{anticol}{anti-FZZT $z$}}
      \trumpet{0}{0}{0.87}
      \neck{2.61}{0}{0.87}{anti}
      \node[lab, asymcol] at (0,-1.18) {$\beta$};
      \node[lab] at (2.61,-0.56) {$b$};
      \node[lab, align=left, anchor=west] at (4.7, 0)
        {$\displaystyle = \int_0^\infty db\; e^{-zb}\,Z(\beta, b) \;=\; Z_{\mathrm{HW}}(\beta;\, z)$};
    \end{scope}
  \end{scope}
\end{tikzpicture}}
\caption{Two equivalent pictures of the $\chi = 0$ anti FZZT half wormhole~\eqref{eq:Z_HW_phi4} (adapting~\cite{OkuyamaSakai2021}). \textbf{(A)} Integrating out the auxiliary linear JT rim $\beta_L$ with weight $+\int_0^\infty\frac{d\beta_L}{\beta_L}e^{-\xi\beta_L}$ ($\xi = z^2/(2\gamma_{\mathrm{JT},L})$) produces the geodesic wavefunction $\psi_{\mathrm{IR}}(b;z) = e^{-zb}/b$, whose $1/b$ cancels the Weil--Petersson twist factor $b$ from $b\,db$. \textbf{(B)} The resulting geometry is our quadratic trumpet ending on a smooth closed geodesic of length $b$ with weight $M(b) = +e^{-zb}$ (the dashed sheet labels the boundary condition $z$).}
\label{fig:antiFZZT_derivation}
\end{figure}
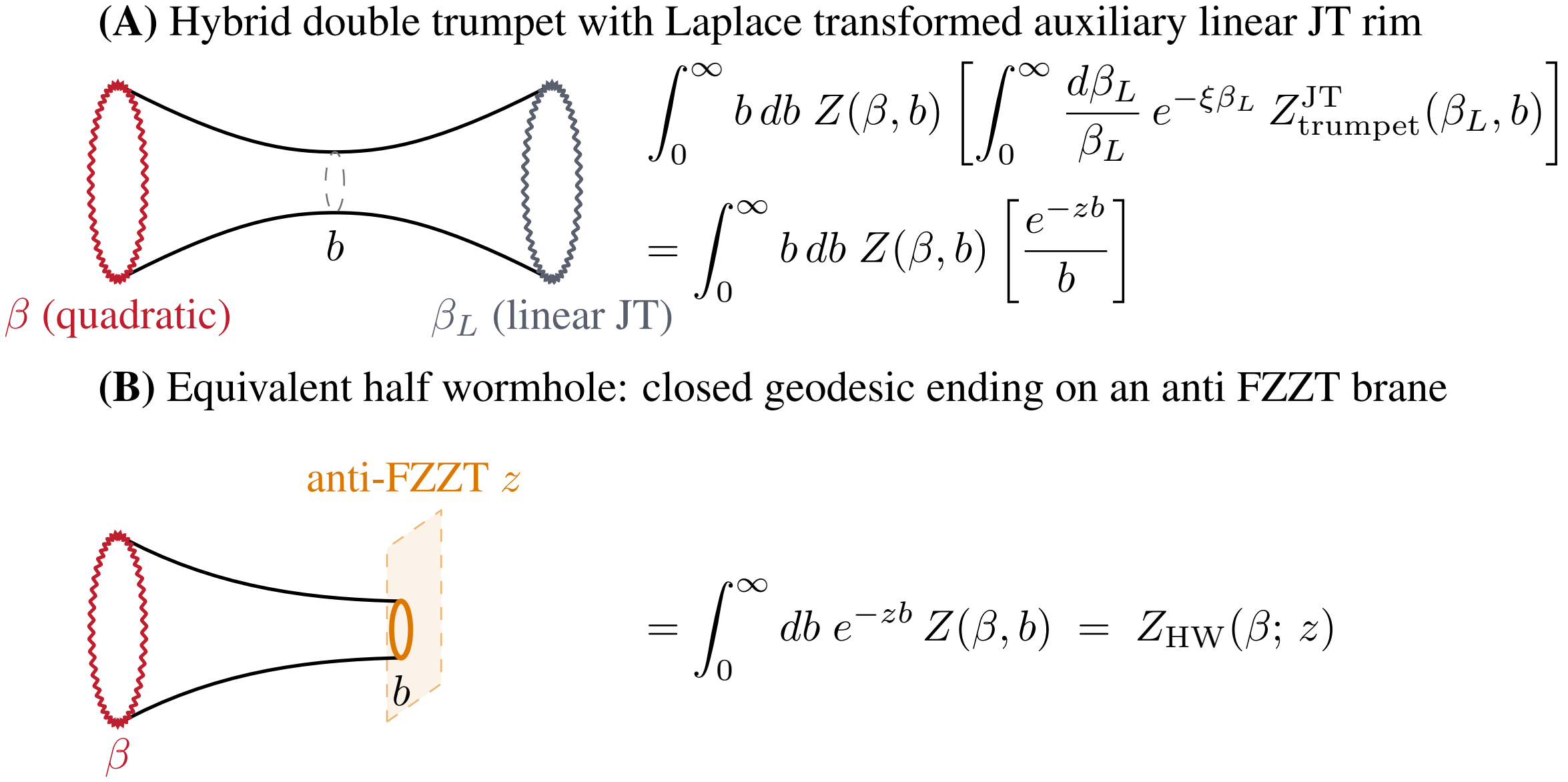

On the auxiliary left rim, we now move from the fixed length ensemble ($\beta_L$ is fixed) to the unmarked fluctuating length ensemble weighted by a boundary cosmological constant $\xi = \frac{z^2}{2\gamma_{\mathrm{JT},L}} \ge 0$ ($z \ge 0$). Dividing by $\mathrm{Vol}(U(1)_L) = \beta_L$ to quotient out the Euclidean time translations of this unmarked left circle, the left trumpet collapses via the substitution $t = \sqrt{\frac{\gamma_{\mathrm{JT},L}}{2\beta_L}}\,b$ into a Gaussian integral:
\begin{equation}
    \psi_{\mathrm{IR}}(b;\, z)
    := \int_0^\infty \frac{d\beta_L}{\beta_L}\,e^{-\frac{z^2}{2\gamma_{\mathrm{JT},L}}\beta_L}\,
       Z_{\mathrm{trumpet}}^{\mathrm{JT}}(\beta_L, b)
    = \frac{2\,e^{-zb}}{\sqrt{\pi}\,b}\int_0^\infty dt\,e^{-\left(t - \frac{zb}{2t}\right)^2}
    = \frac{e^{-zb}}{b},
    \label{eq:anti_FZZT_kernel}
\end{equation}
where every dependence on $\gamma_{\mathrm{JT},L}$ cancels identically and the integral converges absolutely even at $z = 0$. In the language of 2D topological/JT gravity~\cite{SaadShenkerStanford2019,OkuyamaSakai2021}, $\psi_{\mathrm{IR}}(b; z) = +\frac{e^{-zb}}{b}$ is precisely the geodesic wavefunction of a bosonic {anti FZZT brane} (corresponding to an inverse determinant insertion $\det(\xi + H)^{-1}$ in the dual matrix ensemble integral, as opposed to the minus sign of a fermionic FZZT determinant), and the fluctuating length linear JT rim serves as an $SO(2)$ covariant way of deriving this universal IR brane kernel (see Figure \ref{fig:antiFZZT_derivation}).

Now, integrating~\eqref{eq:Z_DT_hybrid} with $+\int_0^\infty \frac{d\beta_L}{\beta_L}e^{-\frac{z^2}{2\gamma_{\mathrm{JT},L}}\beta_L}$ (laplace transform) cancels the WP twist factor $b$ against the $1/b$ in~\eqref{eq:anti_FZZT_kernel}, yielding the covariant genus-zero boundary to brane ('half wormhole'~\cite{SaadShenkerStanfordYao2021}) amplitude~\cite{OkuyamaSakai2021},
\begin{equation}
\begin{aligned}
    Z_{\mathrm{HW}}(\beta;\, z)
    &:= \int_0^\infty \frac{d\beta_L}{\beta_L}\,e^{-\frac{z^2}{2\gamma_{\mathrm{JT},L}}\beta_L}\,Z_{\mathrm{DT}}(\beta, \beta_L)
     = \int_0^\infty db\; e^{-zb}\,Z(\beta, b) \\
    &= \int_{\phi_0 > 0} \mathcal{D}_{\mathrm{QM}}\phi\;
       \exp\!\left(-\oint_0^\beta du\left[c_2(\phi')^2 + c_1\phi^2 + c_2\phi^4 + 2z\phi + c_0\right]\right).
\end{aligned}
\label{eq:Z_HW_phi4}
\end{equation}

Thus the brane tension $z$ couples directly as a uniform external field $h = 2z$ to the zero mode $\phi_0$, generating all connected moments $\langle\phi_0^n\rangle$ via $(-\frac{1}{2\beta}\partial_z)^n\ln Z_{\mathrm{HW}}(\beta; z)$. Sending $z \to 0^+$ (a tensionless unmarked asymptotic boundary) recovers strictly $W(b) = 1$ and the exact $\phi^4$ partition function,
\begin{equation}
    Z_{\mathrm{HW}}(\beta;\, 0) = \frac{1}{2}\,Z_{\phi^4}^{\mathrm{QM}}(\beta) = \frac{1}{2}\operatorname{Tr}_{\mathcal{H}_{\phi^4}}\!\big(e^{-\beta\hat{H}_{\phi^4}}\big),
    \label{eq:Z_HW_zero_z}
\end{equation}
in a covariant manner. Moreover, using the elementary inequality $(\phi^2 - m^2)^2 \ge \frac{1}{2}\phi^4 - m^4$ together with Jensen's inequality ($\frac{1}{\beta}\oint_0^\beta \phi^4\,du \ge \phi_0^4 = \frac{b^4}{16\beta^4}$), the quartic potential bounds the large neck length tail as $Z(\beta, b) \le \sqrt{\frac{c_2}{4\pi}}\,\beta^{-3/2}\exp(c_0\beta - \frac{c_2}{32\beta^3}b^4)$ (with leading large $b$ exponent $-\frac{c_2}{16\beta^3}b^4$). Consequently, although the auxiliary $\beta_L$ integral~\eqref{eq:anti_FZZT_kernel} converges only for $\operatorname{Re}(z^2) \ge 0$ and (since the integrand depends only on $z^2$, reducing to $e^{-|z|b}/b$ for $z \in \mathbb{R}$) gives $e^{-zb}/b$ only on the right wedge $|\arg z| \le \frac{\pi}{4}$, the resulting $b$ integral~\eqref{eq:Z_HW_phi4} defines an entire function of $z \in \mathbb{C}$ by analytic continuation from $z > 0$. Evaluating this analytic continuation at $\pm z$ (using $\phi \mapsto -\phi$ to map the $-z$ sector onto $\phi_0 < 0$), we remove the $\mathbb{Z}_2$ half space restriction and get the full partition function $Z_{\mathrm{HW}}(\beta; +z) + Z_{\mathrm{HW}}(\beta; -z) = \operatorname{Tr}_{\mathcal{H}_{\phi^4}}\!\big(e^{-\beta(\hat{H}_{\phi^4} + 2z\hat{\phi})}\big)$ as well.

\subsubsection{Scope in the full topological sum and non-perturbative disk suppression.}
\label{sec:topological_scope}

To locate the $\chi = 0$ half wormhole~\eqref{eq:Z_HW_phi4} inside the full gravitational path integral, we restore the topological Einstein-Hilbert weight $e^{S_0 \chi} = g_s^{-\chi}$ (defining the genus counting parameter $g_s := e^{-S_0}$). Because our quadratic boundary condition modifies only the outer asymptotic rim $\mathcal{O}_R(\beta)$ while leaving the interior BF bulk unchanged, every connected hyperbolic surface of genus $g$ with one quadratic asymptotic rim and $m$ unmarked geodesic boundaries (holes) ending on a single anti FZZT brane of parameter $z$ ($M(b) = +e^{-zb}$) decomposes by cutting along the unique closed geodesic of length $b$ homotopic to the outer rim (except for the disk sector at $g = 0, m = 0$). Following the FZZT expansion of~\cite{OkuyamaSakai2021}, inserting one anti FZZT determinant $\det(\xi + H)^{-1} = \exp(-\Tr\ln(\xi + H)) = \sum_{m=0}^\infty \frac{1}{m!}(-\Tr\ln(\xi+H))^m$ in the background yields the normalized one point topological expansion,
\begin{equation}
    \langle \mathcal{O}_R(\beta) \rangle_{\mathrm{anti\text{-}FZZT}(z)}
    = \underbrace{g_s^{-1}\,Z_{\mathrm{disk}}(\beta)}_{(g=0,\,m=0)}
      + \underbrace{Z_{\mathrm{HW}}(\beta;\, z)}_{(g=0,\,m=1)}
      + \sum_{\substack{g \ge 0,\, m \ge 0 \\ 2g + m \ge 2}} \frac{g_s^{\,2g - 1 + m}}{m!}\,Z_{g,m}(\beta;\, z),
    \label{eq:topological_expansion_1bdy}
\end{equation}
where for every topology ($2g + m \ge 2$, $\chi = 1 - 2g - m \le -1$), our fixed $b$ quadratic trumpet $Z(\beta, b)$ glues directly onto the Weil-Petersson volume $V_{g, 1+m}$~\cite{SaadShenkerStanford2019, OkuyamaSakai2021}:
\begin{equation}
    Z_{g,m}(\beta;\, z)
    = \int_0^\infty b\,db\; Z(\beta, b) \int_0^\infty \left(\prod_{j=1}^m db_j\,e^{-z b_j}\right) V_{g, 1+m}(b, b_1, \dots, b_m).
    \label{eq:Z_gm_gluing}
\end{equation}
In this bookkeeping, a \emph{brane} is a background boundary condition labeled by $z$ (one determinant factor), whereas $m \in \{0, 1, 2, \dots\}$ counts the number of \emph{brane boundaries} (geodesic holes) ending on it, each lowering $\chi$ by $1$ and costing one power of $g_s = e^{-S_0}$, with $1/m!$ accounting for identical unmarked holes.

\paragraph{Position in the $k \times m$ topological matrix and relation to EOW branes.}
In Figure~\ref{fig:km_table} (Appendix~\ref{app:km_table}), we organize the full space of single rim geometries as a $k \times m$ grid (following~\cite{OkuyamaSakai2021, GaoJafferisKolchmeyer2022}), where row $k$ has $k$ anti FZZT branes $z_1, \dots, z_k$ simultaneously in the background (so each hole independently chooses its brane with summed weight $M^{(k)}(b) = \sum_{i=1}^k e^{-z_i b}$) and column $m$ counts geometries with $m$ holes. Our $\phi^4$ half wormhole $Z_{\mathrm{HW}}(\beta; z)$ sits at the highlighted entry $(k=1, m=1)$ at genus $g = 0$. Comparing the two natural directions away from this entry clarifies why it plays a distinguished role:
\begin{enumerate}
    \item \textbf{Moving down column $m = 1$ ($k \to \infty$, linear sum over brane labels):} Keeping a single hole ($m=1$) while taking an infinite tower of anti FZZT branes at $z_n = \mu + n + \frac12$ ($n = 0, 1, 2, \dots$) replaces $e^{-zb}$ by
    \begin{equation}
        M^{(\infty)}(b) = \sum_{n=0}^{\infty} e^{-(\mu + n + \frac12)b} = \frac{e^{-\mu b}}{2\sinh(b/2)} = M_{\mathrm{EOW}}(b),
    \end{equation}
    recovering exactly the single dynamical EOW brane loop of Gao, Jafferis, and Kolchmeyer\\~\cite{GaoJafferisKolchmeyer2022} (as noted in~\cite{OkuyamaSakai2021}). This directly explains why the EOW loop diverges as $1/b$ for $b \to 0$ and spoils the flat weight $W(b)=1$. The UV divergence comes from the infinite tail of the tower $\sum_n e^{-z_n b} \sim 1/b$, whereas restricting to a single anti FZZT brane ($k = 1$) leaves a single exponential $e^{-zb}$ with no $b \to 0$ singularity. (Taking the full $k \to \infty$ limit of every column $m \ge 2$ likewise reproduces the multi loop EOW expansion of~\cite{GaoJafferisKolchmeyer2022}, including mixed geometries whose holes end on different members of the tower.)

    \item \textbf{Moving across row $k = 1$ (summing over $m \ge 1$ and $g \ge 0$, nonlinear dressing):} Because all $m = 0$ geometries (the smooth disk $Z_{\mathrm{disk}}(\beta)$ and pure higher genus handles $V_{g,1}$) are completely independent of the brane parameter $z$, subtracting the background without any branes $\langle\mathcal{O}_R(\beta)\rangle_0$ isolates the connected sector with branes $\langle\mathcal{O}_R(\beta)\rangle_{\mathrm{anti\text{-}FZZT}(z)} - \langle\mathcal{O}_R(\beta)\rangle_0$. Cutting every $m \ge 1$ surface along the minimal geodesic neck of length $b$ packs all multi-hole and higher-genus geometries beyond the neck into a single effective weight $M_{\mathrm{eff}}(b; z)$:
    \begin{equation}
       \Delta_z \langle \mathcal{O}_R(\beta) \rangle
:= \langle\mathcal{O}_R(\beta)\rangle_{\mathrm{anti\text{-}FZZT}(z)} - \langle\mathcal{O}_R(\beta)\rangle_0
        = \int_0^\infty db\; Z(\beta, b)\,M_{\mathrm{eff}}(b;\, z),
        \label{eq:connected_brane_response}
    \end{equation}
    where
    \begin{equation}
        M_{\mathrm{eff}}(b;\, z)
        = e^{-z b}
          + b \sum_{\substack{g \ge 0,\, m \ge 1 \\ 2g + m \ge 2}} \frac{e^{(1 - 2g - m)S_0}}{m!}
            \int_0^\infty \left(\prod_{j=1}^m db_j\,e^{-z b_j}\right) V_{g, 1+m}(b, b_1, \dots, b_m).
        \label{eq:Meff_cap}
    \end{equation}
    Unlike the linear $k$ tower yielding EOW loops, the $m$ sum is nonlinear in $M(b) = e^{-zb}$ because multiple holes interact through $V_{g, 1+m}$. Since $V_{g, 1+m}$ is a polynomial of degree $6g + 2m - 4$ in the geodesic lengths $(b, b_1, \dots, b_m)$ and our quartic trumpet $Z(\beta, b) \sim \exp(-\frac{c_2}{16\beta^3}b^4)$ keeps all $b$ moments finite, the $m$ integrals over $b_j$ yield a leading small $z$ scaling $M_{\mathrm{eff}}^{(g,m)}(b; z) \sim b\,z\,(e^{-S_0}/z^3)^{2g+m-1}$. For instance, using $V_{0,3}(b, b_1, b_2) = 1$, the first correction ($g=0, m=2$) evaluates explicitly to
    \begin{equation}
        M_{\mathrm{eff}}(b;\, z) = e^{-z b} + \frac{e^{-S_0}}{2 z^2}\,b + \mathcal{O}\!\left(b\,\frac{e^{-2S_0}}{z^5}\right).
        \label{eq:Meff_expansion}
    \end{equation}
    Notice that the dimensionless topological loop parameter is $e^{-S_0}/z^3$ (matching the Airy/FZZT WKB action $\sim z^3 e^{S_0}$ of~\cite{OkuyamaSakai2021}).  Consequently, for a single brane ($K = 1$, as opposed to the heavy brane 't Hooft regime $K \sim e^{S_0}$ where all $m$ contribute at $O(1)$), taking the planar limit $S_0 \to \infty$ before $z \to 0^+$ inside the regime
    \begin{equation}
        e^{-S_0/3} \ll z \ll \langle b \rangle^{-1}
        \label{eq:probe_window}
    \end{equation}
suppresses every $2g + m \ge 2$ correction at any fixed order in the genus expansion (the relative error from $(g=0, m=2)$ is $\frac{e^{-S_0}\langle b\rangle}{2z^2} = \frac{1}{2}(z\langle b\rangle)(e^{-S_0}/z^3) \ll 1$) while keeping $e^{-zb} \to 1$ over the typical neck lengths $b \lesssim \langle b\rangle$ where $Z(\beta, b)$ is concentrated.
\end{enumerate}

Importantly, in the connected brane response~\eqref{eq:connected_brane_response} (or even more directly in the single hole connected correlator $\langle\mathcal{O}_R(\beta)\,(-\Tr\ln(\xi+H))\rangle_c$, which projects directly onto the column $m=1$ so that multi hole terms $m \ge 2$ are absent and corrections start only at genus $g=1$, $O(e^{-2S_0}/z^5)$), our $(k=1, m=1, g=0)$ half wormhole $Z_{\mathrm{HW}}(\beta; z)$ is the \emph{unique leading order term} in the probe limit~\eqref{eq:probe_window} across the \emph{entire} unconstrained parameter space $(\omega^2, g, \beta)$ of 0+1D $\phi^4$ quantum mechanics; at weak or strong coupling, single well or double well, and any finite $\beta > 0$.

\paragraph{Unsubtracted one point sum and non-perturbative disk action barrier.}
A separate question is how our $\chi = 0$ half wormhole compares against the $m = 0, g = 0$ smooth hyperbolic disk ($\chi = +1$, weight $e^{+S_0}$) if one does \emph{not} subtract $\langle\mathcal{O}_R(\beta)\rangle_0$ in~\eqref{eq:topological_expansion_1bdy}. Our quadratic boundary condition does not kinematically forbid the smooth disk: the steps of Sections~\ref{sec:rim_action}--\ref{sec:LN_minus_reduction} carry over to the disk up through~\eqref{eq:Z_5}--\eqref{eq:Omega_DS}, where the holonomy changes from hyperbolic ($M_b$, $b > 0$) to $M_{\mathrm{disk}} = -\mathbbm{1} \in \mathrm{SL}(2,\mathbb{R})$ ($b = 2\pi i$ from the rotating rim frame, trivial in $\mathrm{PSL}(2,\mathbb{R})$) with orbit $\mathcal{M}_{\mathrm{DS}}[-\mathbbm{1}] \cong \operatorname{Diff}_+(S^1)/\mathrm{PSL}(2,\mathbb{R})$.

However, for our \emph{double well} action ($c_1 = -k\gamma m^2 < 0$, $m > 0$), while the trumpet can achieve zero classical action $S_{\partial\Sigma_{\mathrm{Rim}}}^{\mathrm{cl}} = 0$ at $b_* = 2\beta m$, every configuration on the disk orbit is separated from zero by an action cost. To prove this directly from~\eqref{eq:Z_5}--\eqref{eq:Omega_DS}, we note that any disk configuration has developing map $F(u) = \tan\!\big(\frac{\pi}{\beta}\tau(u)\big)$ with $\tau(u+\beta) = \tau(u) + \beta$ and $\tau' > 0$. The corresponding Hill solution $\chi_2(u) := \cos\!\big(\frac{\pi}{\beta}\tau(u)\big)\big(\frac{\pi}{\beta}\tau'(u)\big)^{-1/2}$ satisfies $\chi_2''(u) = q(u)\chi_2(u)$ as before, but is now antiperiodic ($\chi_2(u+\beta) = -\chi_2(u)$), so it vanishes at some $u_0 \in [0,\beta)$ with $\chi_2(u_0) = \chi_2(u_0+\beta) = 0$. Rewriting Hill's equation as $-\chi_2'' + (q - m^2)\chi_2 = -m^2\chi_2$, multiplying by $\chi_2$, and integrating over $I = [u_0, u_0+\beta]$ yields
\begin{equation}
    \|\chi_2'\|_2^2 + m^2\|\chi_2\|_2^2
    = -\int_{u_0}^{u_0+\beta} (q - m^2)\chi_2^2\,du
    \;\le\; \|q - m^2\|_2\,\|\chi_2\|_4^2.
\end{equation}
Letting $N := \|\chi_2\|_2^2$ and $G(u) := N^{-1}\int_{u_0}^u \chi_2(s)^2\,ds - \frac{1}{2}$ (so $G' = \chi_2^2/N$, $G$ runs from $-\frac{1}{2}$ to $+\frac{1}{2}$, and $\int_I G^2\chi_2^2\,du = N\int_I G^2 G'\,du = \frac{N}{12}$), integrating by parts with $\chi_2(u_0) = \chi_2(u_0+\beta) = 0$ gives $\|\chi_2\|_4^4 = N\int_I G'\chi_2^2\,du = -2N\int_I G\chi_2\chi_2'\,du \le 2N\|G\chi_2\|_2\|\chi_2'\|_2 = \frac{1}{\sqrt{3}}\|\chi_2\|_2^3\|\chi_2'\|_2$, hence $\|\chi_2\|_4^2 \le 3^{-1/4}\|\chi_2\|_2^{3/2}\|\chi_2'\|_2^{1/2}$. Setting $x := \|\chi_2'\|_2/\|\chi_2\|_2 > 0$ gives $\|q - m^2\|_2 \ge 3^{1/4}(x^{3/2} + m^2 x^{-1/2}) \ge \frac{4}{\sqrt{3}}m^{3/2}$ (attained at $x = m/\sqrt{3}$), giving the exact lower bound
\begin{equation}
    S_{\partial\Sigma_{\mathrm{Rim}}}^{\mathrm{disk}}[q]
    = \frac{k\gamma}{2}\|q - m^2\|_2^2
    \;\ge\; \frac{8}{3}\,k\gamma m^3
    \label{eq:disk_action_barrier}
\end{equation}
for every configuration on the disk orbit. Consequently, even without subtracting $\langle\mathcal{O}_R(\beta)\rangle_0$, in the double well regime $1 \ll z^{-3} \ll e^{S_0} \ll e^{\frac{8}{3}k\gamma m^3}$ (weak dimensionless anharmonicity $\frac{g}{|\omega|^3} = \frac{1}{4\sqrt{2}\,k\gamma m^3} \ll S_0^{-1}$, with $\beta m \ll \frac{8}{3}k\gamma m^3 - S_0$) the lower bound~\eqref{eq:disk_action_barrier} exponentially suppresses the Boltzmann weight $e^{-S_{\partial\Sigma_{\mathrm{Rim}}}^{\mathrm{disk}}[q]}$ of every smooth disk configuration below the zero action $\chi = 0$ half wormhole. Turning this action bound into a full partition function statement, however, requires an analysis of the disk path integral left open in Section~\ref{sec:discussion}.\footnote{For the single well case $(q_{\mathrm{DS}} + m^2)^2$, the disk $q_{\mathrm{disk}} = -\frac{\pi^2}{\beta^2}$ gives zero action at $\beta = \pi/m$. At high temperature ($\beta < \frac{\pi}{m}$), using $x \ge \frac{\pi}{\beta}$ for $\chi_2$ vanishing at the endpoints yields $S_{\partial\Sigma_{\mathrm{Rim}}}^{\mathrm{disk}}[q] \ge \frac{\sqrt{3}\,k\gamma\beta}{2\pi}\big(\frac{\pi^2}{\beta^2} - m^2\big)^2$, which grows as $\frac{\sqrt{3}\,k\gamma\pi^3}{2\beta^3}$ and exponentially suppresses the disk weight once $\frac{\sqrt{3}\,k\gamma\pi^3}{2\beta^3} \gg S_0$. This hints toward a high temperature transition from disk to half wormhole dominance, to be clarified once the full disk integral is evaluated.}

\section{Discussion and Outlook}
\label{sec:discussion}

In this paper, we formulated a quadratic boundary deformation of Euclidean Jackiw-Teitelboim gravity directly inside the first order $\mathrm{SL}(2,\mathbb{R})$ BF gauge theory and established an exact, non-perturbative path integral equivalence to 0+1D $\phi^4$ quantum mechanics. Carrying the derivation through off-shell required three ingredients: constructing the strictly $LN_-$ invariant rim functional $q_{\mathrm{DS}} = \frac{1}{2}\Tr(a^2) + \frac{1}{2}\partial_u a^0$ so that $a^0 = 0$ remains a valid gauge fixing compatible with the stationary KdV equation $L_q(q - m^2) = 0$; passing on the fixed holonomy ($b > 0$) Drinfeld-Sokolov slice to the periodic Miura-Riccati field $\phi = \frac{1}{2}\partial_u\ln F'$, which simultaneously converts the quadratic action into local $\phi^4$ form, flattens the Virasoro coadjoint symplectic form into $b$ independent Darboux coordinates, and locks the zero mode to the geodesic neck length via $\phi_0 = \frac{b}{2\beta}$; and restoring the $\phi_0$ integration covariantly by eliminating the interior Dirichlet neck on a hybrid double trumpet whose auxiliary linear JT rim is Laplace transformed into a bosonic anti FZZT brane. The resulting genus-zero half wormhole satisfies $Z_{\mathrm{HW}}(\beta; 0) = \frac{1}{2}\operatorname{Tr}_{\mathcal{H}_{\phi^4}}(e^{-\beta\hat{H}_{\phi^4}})$ across the full unconstrained parameter space $(\omega^2, g)$ at all finite $\beta > 0$, while appearing as the unique leading term of the connected brane response $\Delta_z\langle\mathcal{O}_R(\beta)\rangle$ in the probe limit $e^{-S_0/3} \ll z \ll \langle b\rangle^{-1}$ (while a lower bound $S_{\partial\Sigma_{\mathrm{Rim}}}^{\mathrm{disk}}[q] \ge \frac{8}{3}k\gamma m^3$ imposes a non-perturbative action barrier suppressing disk Boltzmann weights in the double well regime $k\gamma m^3 \gg S_0$).

\noindent Several concrete observations and natural directions follow directly from this construction:

\paragraph{Uniqueness of the quadratic deformation inside the KdV hierarchy.}
At the level of the reduced Drinfeld-Sokolov slice, the Darboux flattening $\mathcal{D}_{\mathrm{symp}}\phi_\perp$ does not depend on the choice of boundary action and therefore applies to any functional built from the higher KdV Hamiltonians $H_n[q]$~\cite{PerezTempoTroncoso2016, Cardenas2024} (although in the BF formulation for $n \ge 3$, higher time derivatives of $q_{\mathrm{DS}}$ introduce additional corner terms into $\Omega^c$ whose $LN_-$ charge cancellation must be checked beyond $n = 2$). Under the Miura map $q = \phi^2 - \phi'$, each KdV Hamiltonian $H_n$ transforms directly into the corresponding modified KdV (mKdV) functional in $\phi$. For example, the next member of the hierarchy is,
\begin{equation}
    H_3[q] = \oint_0^\beta du\left(\frac{1}{2}q^3 + \frac{1}{4}(q')^2\right)
    = \oint_0^\beta du\left(\frac{1}{4}(\phi'')^2 + \frac{5}{2}\phi^2(\phi')^2 + \frac{1}{2}\phi^6\right),
\end{equation}
where all the terms that are odd in $\phi'$ cancel identically upon integration by parts on $S^1_\beta$. This highlights a special structural role of our quadratic case ($n = 2$): while $n = 1$ (linear JT) gives $\phi$ no kinetic term (leading instead to 1D Liouville quantum mechanics in $\varphi = \ln F'$) and $n \ge 3$ produces higher derivative Euclidean actions containing $(\phi^{(n-1)})^2$, the quadratic action $n = 2$ is the \emph{unique} member of the KdV hierarchy whose Miura-Riccati variable yields a standard, local, second order 0+1D quantum mechanics with a canonical Hamiltonian $\hat{H}_{\phi^4} = \frac{\hat{p}^2}{2m_{\mathrm{QM}}} + V(\hat{\phi})$. At the same time, our exact equivalence addresses the open suggestion in Section~9 of~\cite{Cardenas2024} to extend Duistermaat-Heckman localization to the KdV hierarchy. At least on the hyperbolic trumpet and half wormhole sectors, for $n = 2$, the exact gravitational path integral maps without approximation to the 0+1D $\phi^4$ anharmonic oscillator, whose perturbative expansion in $1/(k\gamma)$ already has nonvanishing multi loop corrections around the unique classical saddle in the single well (and fixed $b$) regime, in addition to non-perturbative tunneling in the double well. Hence, no localization argument onto classical critical points yielding one loop exactness can hold at $n = 2$ (while whether the disk sector behaves similarly remains open). Nevertheless, even without localization, the flat measure remains exact across the entire hierarchy thus providing a starting point for studying the higher derivative case generated by $H_n$ ($n \ge 3$) and linear combinations $\sum_n g_n H_n$.

\paragraph{Matrix integral interpretation and the smooth hyperbolic disk.}
Because our boundary deformation modifies only the outer asymptotic rim while leaving the topological $\mathrm{SL}(2,\mathbb{R})$ BF bulk the same, every connected hyperbolic topology with a geodesic neck (the hybrid double trumpet~\eqref{eq:Z_DT_hybrid}, the anti FZZT half wormhole~\eqref{eq:Z_HW_phi4}, and all higher genus or multi hole surfaces~\eqref{eq:Z_gm_gluing} with $2g + m \ge 2$) simply glues our fixed $b$ quadratic trumpet $Z(\beta, b)$ onto the exact, undeformed Weil-Petersson volumes $V_{g, 1+m}$ of standard JT gravity~\cite{SaadShenkerStanford2019, OkuyamaSakai2021}. Recall that in standard JT gravity~\cite{SaadShenkerStanford2019}, the linear trumpet~\eqref{eq:Z_DT_hybrid} is the Fourier cosine transform of the Boltzmann weight $e^{-\beta_L E}$,
\begin{equation}
    Z_{\mathrm{trumpet}}^{\mathrm{JT}}(\beta_L, b)
    = \int_0^\infty \frac{ds}{\pi}\,\cos(bs)\,e^{-\beta_L E},
    \qquad E = \frac{s^2}{2\gamma_{\mathrm{JT},L}},
\end{equation}
so gluing $Z_{\mathrm{trumpet}}^{\mathrm{JT}}$ onto $V_{g, n}$ evaluates correlators of $\operatorname{Tr}(e^{-\beta_L H})$ in the dual JT matrix integral. Since the bulk gluing integrals are unchanged, replacing $Z_{\mathrm{trumpet}}^{\mathrm{JT}}$ on the outer rim by $Z(\beta, b)$ does not deform the underlying JT random matrix ensemble itself, instead, on every hyperbolic surface with $b > 0$, it replaces $\operatorname{Tr}(e^{-\beta H})$ by a new trace observable $\operatorname{Tr}\,f_\beta(H)$ in the same undeformed JT matrix integral, where $f_\beta(E)$ is again the inverse cosine transform of $Z(\beta, b)$. Evaluating our analytic continuation of $Z_{\mathrm{HW}}(\beta; z)$ from Section~\ref{sec:hybrid_double_trumpet} at imaginary brane parameter $z = \pm i s$ (using $e^{-isb} + e^{+isb} = 2\cos(bs)$) directly gives this observable in terms of the $\phi^4$ Hamiltonian:
\begin{equation}
    f_\beta(E) = 2\int_0^\infty db\,\cos(bs)\,Z(\beta, b)
    = Z_{\mathrm{HW}}(\beta;\, +is) + Z_{\mathrm{HW}}(\beta;\, -is)
    = \operatorname{Tr}_{\mathcal{H}_{\phi^4}}\!\Big(e^{-\beta(\hat{H}_{\phi^4} + 2is\hat{\phi})}\Big),
\end{equation}
with $s = \sqrt{2\gamma_{\mathrm{JT},L}E}$. The one topology in the full topological sum~\eqref{eq:topological_expansion_1bdy} not covered by this geodesic gluing is the smooth hyperbolic disk ($g = 0, m = 0$), which has no interior neck ($M_{\mathrm{disk}} = -\mathbbm{1}$, orbit $\mathcal{M}_{\mathrm{DS}}[-\mathbbm{1}] \cong \operatorname{Diff}_+(S^1)/\mathrm{PSL}(2,\mathbb{R})$). On the disk, the developing map $F(u) = \tan(\frac{\pi}{\beta}\tau(u))$ diverges whenever $\cos(\frac{\pi}{\beta}\tau(u)) = 0$, so the Riccati variable $\phi = \frac{1}{2}\partial_u\ln F'$ acquires poles on $S^1_\beta$ and our bijection~\eqref{eq:global_bijection} breaks down. Beyond the one loop fluctuations around the constant saddle~\cite{Cardenas2024} and the lower bound~\eqref{eq:disk_action_barrier}, evaluating the exact off-shell disk amplitude $Z_{\mathrm{disk}}(\beta)$ thus remains open. Completing the matrix ensemble description of the full topological sum (specifically testing whether $Z_{\mathrm{disk}}(\beta)$ matches the undeformed JT disk expectation value $e^{S_0}\int_0^\infty dE\,\rho_0(E)\,f_\beta(E)$ with $\rho_0(E) = \frac{\gamma_{\mathrm{JT},L}}{2\pi^2}\sinh(2\pi\sqrt{2\gamma_{\mathrm{JT},L}E})$~\cite{SaadShenkerStanford2019}, and analyzing multi boundary and higher genus correlators of $\operatorname{Tr}\,f_\beta(H)$ such as the quadratic double trumpet $\int_0^\infty b\,db\,Z(\beta_1,b)\,Z(\beta_2,b)$) is a natural next direction.

\paragraph{Lorentzian continuation, tunneling, and metric interpretation.} Our entire derivation is formulated in Euclidean signature on $S^1_\beta$. On the quantum mechanical side, \begin{equation}
2Z_{\mathrm{HW}}(\beta; 0) = \operatorname{Tr}_{\mathcal{H}_{\phi^4}}(e^{-\beta\hat{H}_{\phi^4}})
\end{equation}
defines a manifestly unitary 0+1D theory with a purely discrete, energy spectrum that is bounded below $\{E_n\}$ (in contrast both to the continuous disk spectrum of linear JT gravity~\cite{SaadShenkerStanford2019} and to the trivial $\beta$ independent tensionless linear JT half wormhole $\int_0^\infty db\,Z_{\mathrm{trumpet}}^{\mathrm{JT}}(\beta, b) = \frac{1}{2}$). In the double well regime ($c_1 < 0$), the two degenerate classical vacua $\phi(u) \equiv \pm m$ correspond to the two constant neck saddles $b_* = \pm 2\beta m$ related by the bulk Weyl reflection $w = \bigl(\begin{smallmatrix}0 & 1 \\ -1 & 0\end{smallmatrix}\bigr)$ (Section~\ref{sec:phi4_equivalence}). For non-constant configurations, any real periodic solution of the unconstrained zero source equation $\frac{\delta S}{\delta\phi} = k\gamma(\partial_u + 2\phi)(q - m^2) = 0$ on $S^1_\beta$ oscillates symmetrically about $\phi = 0$, so its zero mode $\phi_0 = 0$ sits at the $b \to 0^+$ limit of our chart (though it still solves $L_q(q - m^2) = 0$~\eqref{eq:quadratic_eom} algebraically). Inside the $b > 0$ domain itself, non-constant periodic saddles at fixed $b > 0$ obey $(\partial_u + 2\phi)(q - m^2) = \mathrm{const}$ and hence still map directly to non-constant solutions of $L_q(q - m^2) = 0$ via~\eqref{eq:factorized_Lq}, while zero source tunneling at finite $\beta$ proceeds through asymmetric off-shell kink-antikink paths with $\phi_0 > 0$. In this way, preserving the full stationary KdV solution space~\eqref{eq:quadratic_eom} rather than truncating to $q' = 0$ accommodates both the degenerate constant neck saddles and the non-constant Euclidean tunneling sector of the dual $\phi^4$ theory; at the current stage, however, all of these saddles and the resulting discrete spectrum are apparent only in first order BF and Riccati variables, leaving their direct spacetime geometry obscured. Therefore, translating our off-shell $LN_-$ invariant nonlinear Robin conditions~\eqref{eq:Robin_BC_Rim} into second order metric JT variables $(g_{\mu\nu}, \Phi)$ and clarifying the Lorentzian gravitational meaning of both this discrete $\phi^4$ spectrum and the double well tunneling sector remain interesting open questions.

\paragraph{Higher dimensional ($\mathrm{AdS}_3$) and supersymmetric generalizations.}
Finally, because the 2D KdV boundary conditions descend directly from the 3D $\mathrm{AdS}_3$ KdV hierarchy in $\mathrm{SL}(2,\mathbb{R}) \times \mathrm{SL}(2,\mathbb{R})$ Chern-Simons gravity~\cite{PerezTempoTroncoso2016}, it is natural to ask whether our off shell $LN_-$ invariant boundary action and Miura-Riccati Darboux flattening can be lifted to 3D gravity on a solid torus or two boundary Euclidean torus wormhole, mapping each $\mathrm{SL}(2,\mathbb{R})$ sector of the quadratic KdV boundary deformation onto an interacting 1+1D mKdV field theory. Similarly, extending our construction to $\mathcal{N} = 1$ $\mathrm{OSp}(1|2,\mathbb{R})$ supersymmetric BF gravity and super JT branes~\cite{BelaeyMarianiMertens2023} via the super Miura transformation would provide a natural supersymmetric counterpart to the bosonic reduction established here.
\newpage
\section*{Acknowledgments}
The author is grateful to Hakan Akg\"un and Tuncer G\"okalp Ela\c{c}maz for valuable discussions.

\paragraph{Note on AI assistance.} While the core formulation and ideas of this work are the author's own, AI language models (primarily Google Gemini) were used as research and writing aids for background learning, literature searches, and phrasing/editing of the text, and also suggested the anti FZZT brane realization of the dynamical boundary in Section~\ref{sec:hybrid_double_trumpet}. All mathematical derivations, checks, and physical claims were carried out and verified by the author, who assumes full responsibility for the content of the manuscript.

\appendix
\section{Technical Details of the Bulk Symplectic Reduction}
\label{app:technical_details}

\subsection{$G_0$-Invariance of the Atiyah-Bott Symplectic Form}
\label{app:G0_invariance}

In Section~\ref{sec:radial_transport}, we replaced the background-gauge representatives ($D_{A_0}^\dagger v_a = 0$) by the radial parallel-transport representatives~\eqref{eq:radial_parallel_transport} when evaluating $\Omega_{ab}(t)$. To verify that $\Omega$ is invariant under proper bulk gauge transformations $h \in G_0$ ($h|_{\partial\mathcal{M}} = \mathbbm{1}$), consider shifting two flat tangent vectors $v_1, v_2$ ($D_{A_0} v_1 = D_{A_0} v_2 = 0$) by infinitesimal proper gauge transformations $v_i \mapsto v_i + D_{A_0}\lambda_i$ with $\lambda_i|_{\partial\mathcal{M}} = 0$. The change in the integrand of~\eqref{eq:Omega_AB} is
\begin{align}
    \Tr\big((v_1 + D_{A_0}\lambda_1)\wedge(v_2 + D_{A_0}\lambda_2)\big) - \Tr(v_1 \wedge v_2)
    &= \Tr(D_{A_0}\lambda_1 \wedge v_2) + \Tr(v_1 \wedge D_{A_0}\lambda_2) \notag\\
    &+ \Tr(D_{A_0}\lambda_1 \wedge D_{A_0}\lambda_2) \notag\\
    &= d\Tr(\lambda_1 v_2 - v_1 \lambda_2 + \lambda_1 D_{A_0}\lambda_2),
\end{align}
where we used $D_{A_0} v_1 = D_{A_0} v_2 = 0$ and $D_{A_0}^2 \lambda_2 = [F[A_0], \lambda_2] = 0$. By Stokes' theorem, the integral of this exact 2-form over the spacetime $\mathcal{M}$ vanishes identically because $\lambda_1|_{\partial\mathcal{M}} = \lambda_2|_{\partial\mathcal{M}} = 0$. 

\subsection{Frame Change to $\xi = g^{-1}\delta g$ and Right-Invariance of the Haar Measure}
\label{app:frame_change}

Here we provide the explicit linear algebra structure behind the frame change~\eqref{eq:Symplectic_form_xi}-\eqref{eq:measure_relation_frames}. Under the radial parallel-transport bijection $\mathcal{M}_f[M_b] \cong LG/H$, the coordinate chart $t^a$ induces dual bases $\{\partial/\partial t^a\}$ of $T_{[g]}(LG/H)$ and $\{\delta t^a\}$ of $T^*_{[g]}(LG/H)$. For $g(u; t) \in LG$, the object $\xi_a := g^{-1}\frac{\partial g}{\partial t^a}$ takes values in $\operatorname{Lie}(LG) = C^\infty(S^1_\beta, \mathfrak{sl}(2,\mathbb{R}))$. Under a $t$ dependent left multiplication by the stabilizer $H$, $g(u; t) \mapsto e^{s(t)L_0}g(u; t)$, we find
\begin{align}
    \xi_a \longmapsto \tilde{\xi}_a = \xi_a + \frac{\partial s(t)}{\partial t^a}\,\chi_0, \qquad \chi_0 := g^{-1}L_0 g,
\end{align}
so quotienting by $H$ identifies the equivalence class $[\xi_a]$ as an element of $V_g := \operatorname{Lie}(LG)/\mathbb{R}\chi_0$, giving the isomorphism $T_{[g]}(LG/H) \cong V_g$.

Viewing $\xi_a$ as the $\partial/\partial t^a$ component of the Maurer-Cartan 1-form 
\begin{equation}
    \xi := g^{-1}\delta g \in V_g \otimes T^*_{[g]}(LG/H)
\end{equation} makes the frame change more transparent. Because $\chi_0(t) = g^{-1}L_0 g$ depends on $t$, the quotient space $V_g$ varies with $[g]$. Fixing a $t$ independent Fourier basis of $\mathrm{Lie}(LG)$ (dimension $2N+1$), we choose a basis $\{T_A(t)\}_{A=1}^{2N}$ of $V_g$ normalized so that the $(2N+1)\times(2N+1)$ change of basis matrix $M(t)$ from that fixed basis has $\det M(t) = 1$ (columns are $\{\chi_0(t), T_1(t), \cdots , T_{2N}(t)\}$). Then, in this basis we can expand,
\begin{align}
    \xi &= \sum_{A=1}^{2N}\sum_{a=1}^{2N} E^A{}_a(t)\,T_A \otimes \delta t^a \notag\\
        &= \sum_{a=1}^{2N} \left(\sum_{A=1}^{2N} E^A{}_a(t)\,T_A\right)\otimes \delta t^a =: \sum_{a=1}^{2N} \xi_a \otimes \delta t^a \notag\\
        &= \sum_{A=1}^{2N} T_A \otimes \left(\sum_{a=1}^{2N} E^A{}_a(t)\,\delta t^a\right) =: \sum_{A=1}^{2N} T_A \otimes \xi^A.
    \label{eq:xi_tensor_expansion}
\end{align}
Thus $E^A{}_a(t)$ defines both the change of basis $\xi_a = E^A{}_a T_A$ on $V_g$ and the coframe $\xi^A = E^A{}_a \delta t^a$ on $T^*_{[g]}(LG/H)$, with dual tangent frame $e_A := (E^{-1})^a{}_A \frac{\partial}{\partial t^a}$ obeying $\xi^A(e_B) = \delta^A_B$ and $\xi(e_A) = T_A$. These maps can be summarized diagrammatically as follows:

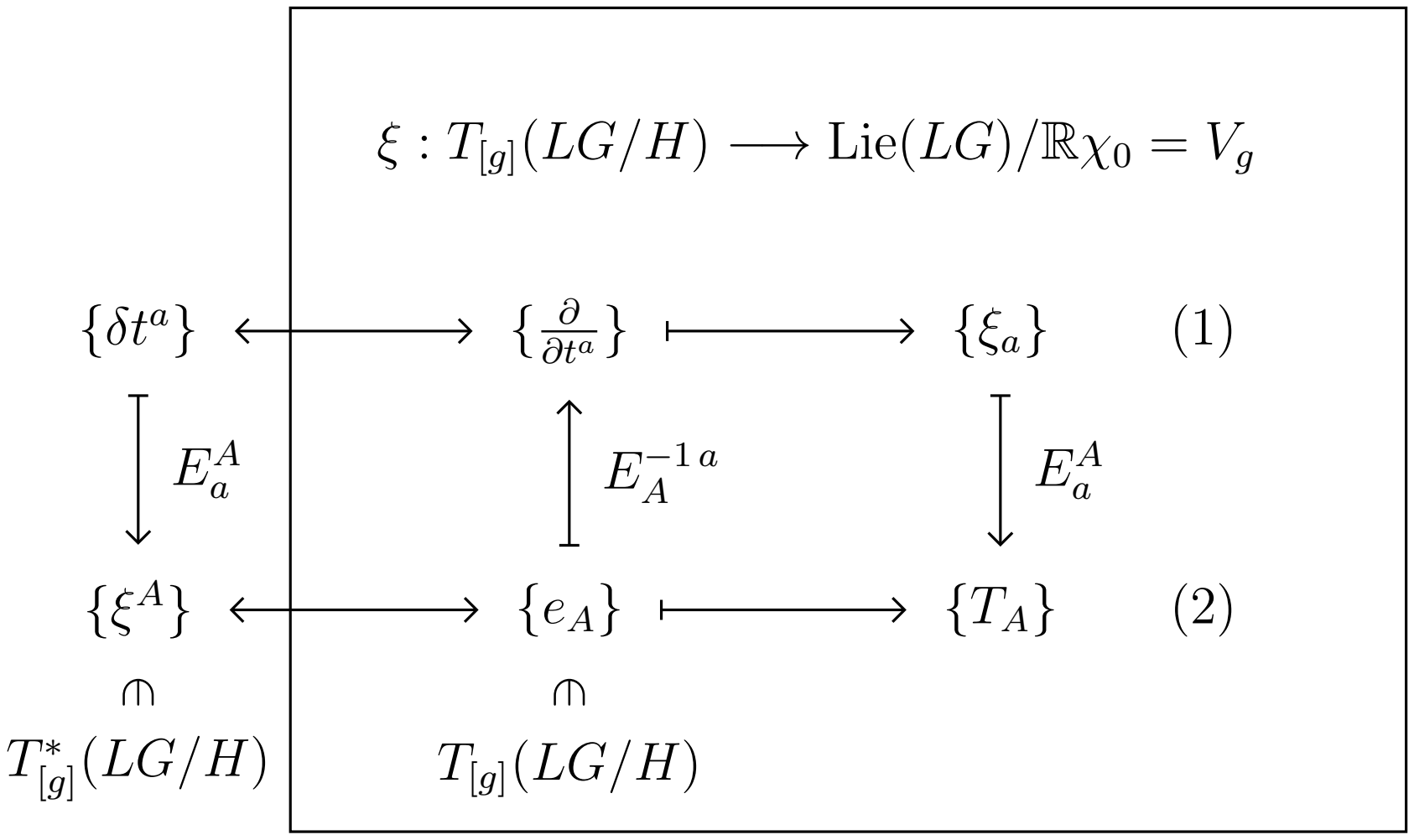
\begin{center}
    \begin{tikzpicture}[
    >=Straight Barb,
    every node/.style={inner sep=4pt},
    arr_bi/.style={<->, semithick, shorten <=4pt, shorten >=4pt},
    arr_mapsto/.style={{|[width=4.5pt]}->, semithick, shorten <=4pt, shorten >=4pt},
    box/.style={draw, semithick}
]

% Rectangular enclosure (cuts across the midpoint of the left-hand <-> arrows)
\draw[box] (1.2, 2.55) rectangle (10.0, -3.95);

% Top mapping equation inside the box
\node at (5.35, 1.45) {%
    $\xi : T_{[g]}(LG/H) \longrightarrow \operatorname{Lie}(LG)/\mathbb{R}\chi_0 = V_g$%
};

% Row (1)
\node (c1r1) at (0,   0) {$\{\delta t^a\}$};
\node (c2r1) at (3.4, 0) {$\{ \frac{\partial}{\partial t^a} \}$};
\node (c3r1) at (6.8, 0) {$\{\xi_a\}$};
\node (lab1) at (8.4, 0) {$(1)$};

% Row (2)
\node (c1r2) at (0,   -2.2) {$\{\xi^A\}$};
\node (c2r2) at (3.4, -2.2) {$\{e_A\}$};
\node (c3r2) at (6.8, -2.2) {$\{T_A\}$};
\node (lab2) at (8.4, -2.2) {$(2)$};

% Set membership annotations below Row (2)
\node at (0,   -2.85) {\rotatebox[origin=c]{-90}{$\in$}};
\node at (0,   -3.45) {$T^*_{[g]}(LG/H)$};

\node at (3.4, -2.85) {\rotatebox[origin=c]{-90}{$\in$}};
\node at (3.4, -3.45) {$T_{[g]}(LG/H)$};

% Horizontal arrows
\draw[arr_bi]     (c1r1) -- (c2r1);
\draw[arr_mapsto] (c2r1) -- (c3r1);

\draw[arr_bi]     (c1r2) -- (c2r2);
\draw[arr_mapsto] (c2r2) -- (c3r2);

% Vertical maps-to arrows
\draw[arr_mapsto] (c1r1) -- node[right=3pt] {$E_a^A$}       (c1r2);
\draw[arr_mapsto] (c2r2) -- node[right=3pt] {$E_A^{-1\,a}$} (c2r1);
\draw[arr_mapsto] (c3r1) -- node[right=3pt] {$E_a^A$}       (c3r2);

\end{tikzpicture}
\end{center}

Substituting $\xi_a = E^A{}_a T_A$ into~\eqref{eq:Symplectic_form_delt} immediately gives $\Omega_{ab}(t) = E^A{}_a\Omega_{AB}(\xi)E^B{}_b$ with $\Omega_{AB}(\xi) \\= 2\alpha\oint_{\mathrm{Rim}} du\,\Tr(T_A D_a T_B)$, and the volume form $\mathcal{D}[\xi] = |\det E(t)|\prod_a dt^a = \bigwedge_{A=1}^{2N} \xi^A$ in~\eqref{eq:measure_relation_frames}.
\par Finally, we verify that $\mathcal{D}[\xi]$ is the canonical right $LG$ invariant Haar measure on the coset space $LG/H$ (more precisely $H\backslash LG$; since $H$ acts on the left and is not normal in $LG$, only right multiplication $g \mapsto gh$ by general $h \in LG$ descends to the quotient, while left multiplication by $H$ acts trivially). Under a fixed right multiplication $g \mapsto g' = g h$ ($h \in LG$), both $\chi_0$ and $\xi$ transform by $\mathrm{Ad}_{h^{-1}}$:
\begin{equation}
\chi_0(g') = h^{-1}\chi_0(g) h, \qquad \xi' = h^{-1}\xi h \in V_{g'} \otimes T^*_{[g']}(LG/H).
\end{equation}
Hence $\mathrm{Ad}_{h^{-1}}$ maps the basis transformation matrix $M(t)$ to $\tilde{M} = \mathrm{Ad}_{h^{-1}} M(t)$, whose columns are $\{\chi_0(g'), \tilde{T}_1, \dots, \tilde{T}_{2N}\}$ with $\tilde{T}_A := h^{-1}T_A(g) h$. Because $\mathrm{SL}(2,\mathbb{R})$ is unimodular, $\det(\mathrm{Ad}_{h^{-1}}) = +1$ on $S^1_\beta$, so $\det \tilde{M} = \det(\mathrm{Ad}_{h^{-1}})\det M(t) = 1$. Expanding $\tilde{T}_B = R^A{}_B T_A(g')$ in the normalized basis $\{T_A(g')\}$ of $V_{g'}$ (whose matrix $M(t')$ also has $\det M(t') = 1$ and shares the first column $\chi_0(g')$) therefore gives the overall transition matrix with $|\det R| = 1$. Since $\xi' = \sum_B \tilde{T}_B \otimes \xi^B = \sum_A T_A(g') \otimes (R^A{}_B \xi^B)$, the components transform as $(\xi')^A = R^A{}_B \xi^B$, leaving the measure right-invariant:
\begin{equation}
\mathcal{D}[\xi'] = \bigwedge_{A=1}^{2N} (\xi')^A = |\det R| \bigwedge_{A=1}^{2N} \xi^A = \mathcal{D}[\xi].
\end{equation}
$|\mathrm{Pf}\,\Omega_{AB}(\xi)|$ is likewise invariant, since $D_a \mapsto h^{-1}D_a h$ and $T_A(g) \mapsto (R^{-1})_A{}^B (h^{-1}T_B(g)h)$ conjugate $\Omega_{AB}$ by $R^{-1}$ with $|\det R| = 1$.

\clearpage
\section{Topological Classification of Single-Rim Brane Geometries}
\label{app:km_table}

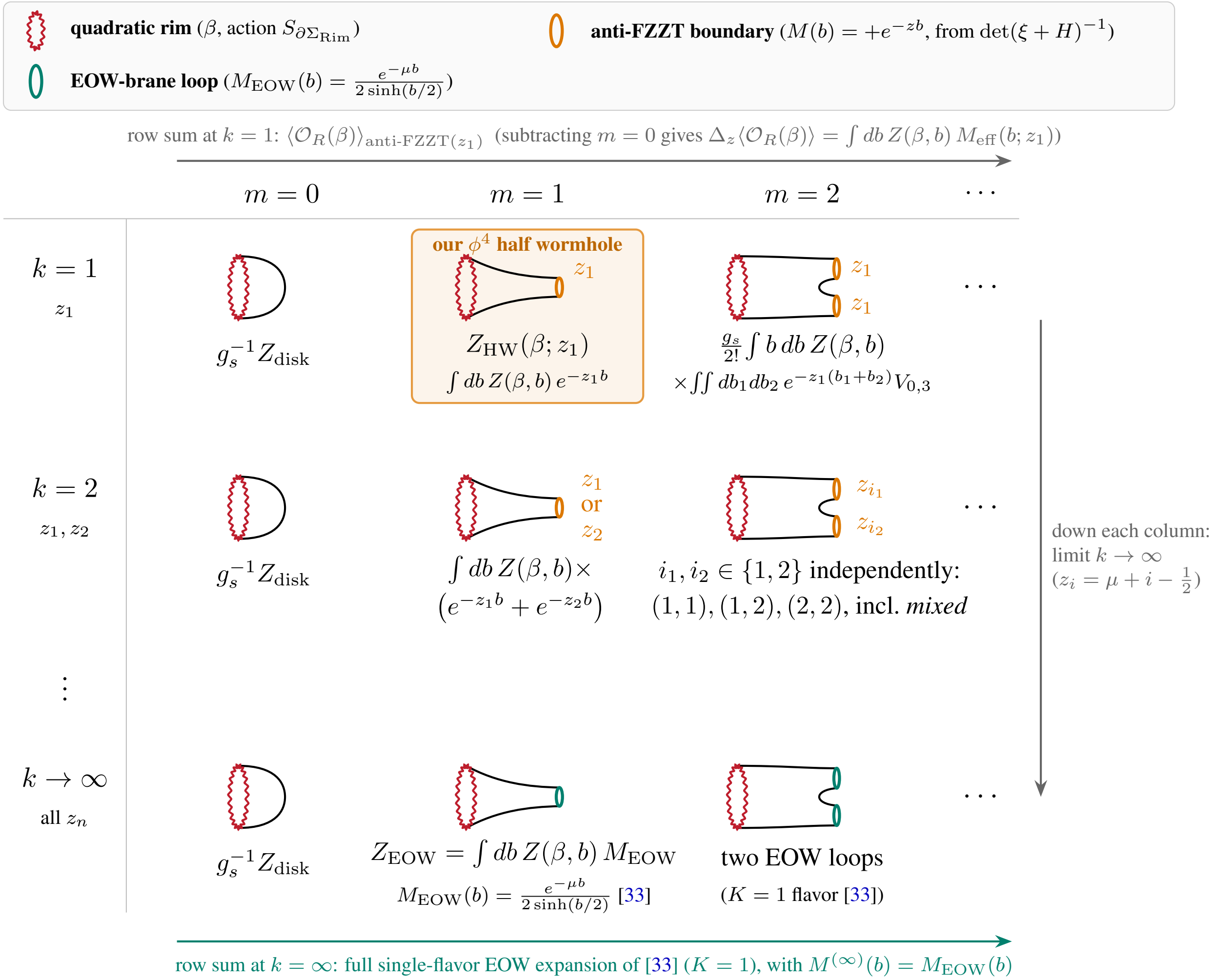
\begin{figure}[H]
\centering
\resizebox{\textwidth}{!}{%
\begin{tikzpicture}[x=1cm,y=1cm]
  \def\scl{0.43}

  % ---------- spacious 2x2 color/symbol legend box at top ----------
  \draw[fill=black!2, draw=black!20, rounded corners=3pt] (-2.1,2.45) rectangle (14.1,3.95);

  % Top-left: quadratic rim
  \wig{-1.65,3.55}{0.10}{0.25}
  \node[font=\scriptsize, anchor=west] at (-1.32,3.55)
    {\textbf{quadratic rim} ($\beta$, action $S_{\partial\Sigma_{\mathrm{Rim}}}$)};

  % Bottom-left: GJK EOW-brane loop
  \draw[eow] (-1.65,2.85) ellipse (0.08 and 0.22);
  \node[font=\scriptsize, anchor=west] at (-1.32,2.85)
    {\textbf{EOW-brane loop} ($M_{\mathrm{EOW}}(b)=\tfrac{e^{-\mu b}}{2\sinh(b/2)}$)};

  % Top-right: anti-FZZT boundary
  \draw[anti] (5.55,3.55) ellipse (0.08 and 0.22);
  \node[font=\scriptsize, anchor=west] at (5.88,3.55)
    {\textbf{anti-FZZT boundary} ($M(b)=+e^{-zb}$, from $\det(\xi+H)^{-1}$)};

  % ---------- column & row headers ----------
  \foreach \x/\m in {1.15/0, 4.55/1, 8.35/2} {\node[font=\small] at (\x+0.6,1.30) {$m=\m$};}
  \node[font=\small] at (11.45,1.30) {$\cdots$};

  \node[font=\small, align=center] at (-1.25,0)     {$k=1$\\[1pt]{\scriptsize $z_1$}};
  \node[font=\small, align=center] at (-1.25,-3.05) {$k=2$\\[1pt]{\scriptsize $z_1,z_2$}};
  \node[font=\small]               at (-1.25,-5.45) {$\vdots$};
  \node[font=\small, align=center] at (-1.25,-7.05) {$k\to\infty$\\[1pt]{\scriptsize all $z_n$}};

  \draw[black!25] (-0.4,0.95) -- (-0.4,-8.65);
  \draw[black!25] (-2.1,0.95) -- (11.95,0.95);

  % ---------- highlight box around our entry (k=1, m=1) ----------
  \draw[fill=anticol!8, draw=anticol!75, thick, rounded corners=3pt]
    (3.55,-1.60) rectangle (6.75,0.80);
  \node[font=\scriptsize\bfseries, anticol!85!black] at (5.15,0.60) {our $\phi^4$ half wormhole};

  % ---------- row k=1 ----------
  \disk{1.15}{0}{\scl}
  \node[lab] at (1.50,-0.92) {$g_s^{-1} Z_{\mathrm{disk}}$};

  \trumpet{4.30}{0}{\scl} \neck{4.30+3*\scl}{0}{\scl}{anti}
  \node[lab, anticol] at (4.30+3*\scl+0.35,0.23) {$z_1$};
  \node[lab, align=center] at (5.15,-1.05) {$Z_{\mathrm{HW}}(\beta; z_1)$\\[2pt] {\scriptsize $\int db\,Z(\beta,b)\,e^{-z_1 b}$}};

  \pants{8.05}{0}{\scl}{anti}{anti}
  \node[lab, anticol] at (8.05+3.2*\scl+0.35,0.26) {$z_1$};
  \node[lab, anticol] at (8.05+3.2*\scl+0.35,-0.26) {$z_1$};
  \node[lab, align=center] at (8.95,-1.05) {$\tfrac{g_s}{2!}\!\int b\,db\,Z(\beta,b)$\\[2pt] {\scriptsize $\times\!\iint db_1 db_2\,e^{-z_1(b_1+b_2)} V_{0,3}$}};

  \node at (11.45,0) {$\cdots$};

  % ---------- row k=2 ----------
  \disk{1.15}{-3.05}{\scl}
  \node[lab] at (1.50,-3.97) {$g_s^{-1} Z_{\mathrm{disk}}$};

  \trumpet{4.30}{-3.05}{\scl} \neck{4.30+3*\scl}{-3.05}{\scl}{anti}
  \node[lab, anticol, align=left, anchor=west] at (4.30+3*\scl+0.15,-3.05) {$z_1$\\[-2pt]or\\[-2pt]$z_2$};
  \node[lab, align=center] at (5.05,-4.18) {$\int db\,Z(\beta,b)\times$\\[3pt] $\big(e^{-z_1 b}+e^{-z_2 b}\big)$};

  \pants{8.05}{-3.05}{\scl}{anti}{anti}
  \node[lab, anticol, anchor=west] at (8.05+3.2*\scl+0.12,-3.05+0.26) {$z_{i_1}$};
  \node[lab, anticol, anchor=west] at (8.05+3.2*\scl+0.12,-3.05-0.26) {$z_{i_2}$};
  \node[lab, align=center] at (9.05,-4.18) {$i_1,i_2\in\{1,2\}$ independently:\\[2pt] $(1,1),(1,2),(2,2)$, incl.\ \emph{mixed}};

  \node at (11.45,-3.05) {$\cdots$};

  % ---------- row k -> infinity ----------
  \disk{1.15}{-7.05}{\scl}
  \node[lab] at (1.50,-7.97) {$g_s^{-1} Z_{\mathrm{disk}}$};

  \trumpet{4.30}{-7.05}{\scl} \neck{4.30+3*\scl}{-7.05}{\scl}{eow}
  \node[lab, align=center] at (5.10,-8.15) {$Z_{\mathrm{EOW}} = \int db\,Z(\beta,b)\,M_{\mathrm{EOW}}$\\[3pt] {\scriptsize $M_{\mathrm{EOW}}(b) = \frac{e^{-\mu b}}{2\sinh(b/2)}$~\cite{GaoJafferisKolchmeyer2022}}};

  \pants{8.05}{-7.05}{\scl}{eow}{eow}
  \node[lab, align=center] at (8.95,-8.15) {two EOW loops\\[2pt] {\scriptsize ($K=1$ flavor~\cite{GaoJafferisKolchmeyer2022})}};

  \node at (11.45,-7.05) {$\cdots$};

  % ---------- summary arrows ----------
  \draw[-{Stealth}, thick, black!60] (0.3,1.75) -- (11.85,1.75)
     node[midway, above, font=\scriptsize, align=center]
     {row sum at $k=1$: $\langle\mathcal{O}_R(\beta)\rangle_{\mathrm{anti\text{-}FZZT}(z_1)}$ \ (subtracting $m=0$ gives $\Delta_z\langle\mathcal{O}_R(\beta)\rangle = \int db\,Z(\beta,b)\,M_{\mathrm{eff}}(b;z_1)$)};
  \draw[-{Stealth}, thick, black!60] (12.25,-0.45) -- (12.25,-7.05)
     node[midway, right, font=\scriptsize, align=left] {down each column:\\ limit $k\to\infty$\\ ($z_i=\mu+i-\tfrac12$)};
  \draw[-{Stealth}, thick, eowcol] (0.3,-9.05) -- (11.85,-9.05)
     node[midway, below, font=\scriptsize]
     {row sum at $k=\infty$: full single-flavor EOW expansion of~\cite{GaoJafferisKolchmeyer2022} ($K=1$), with $M^{(\infty)}(b) = M_{\mathrm{EOW}}(b)$};
\end{tikzpicture}}
\caption{The $k \times m$ topological classification for one quadratic asymptotic rim $\mathcal{O}_R(\beta)$ (only genus $g=0$ is drawn in each entry; higher handles $g \ge 1$ accompany every column). Row $k$ places $k$ anti FZZT branes $z_1, \dots, z_k$ simultaneously in the background ($\prod_{i=1}^k \det(\xi_i + H)^{-1}$), so each hole carries the summed weight $M^{(k)}(b) = \sum_{i=1}^k e^{-z_i b}$; column $m$ counts geometries with $m$ brane holes. Our exact $\phi^4$ half wormhole $Z_{\mathrm{HW}}(\beta; z)$ sits at $(k=1, m=1, g=0)$. Taking the vertical limit $k \to \infty$ with $z_i = \mu + i - \frac12$ along column $m=1$ recovers the dynamical EOW loop of~\cite{GaoJafferisKolchmeyer2022, OkuyamaSakai2021}, whereas summing horizontally along row $k=1$ dresses the single-brane weight $e^{-zb}$ into $M_{\mathrm{eff}}(b;z)$ via the bulk Weil-Petersson volumes $V_{g,1+m}$.}
\label{fig:km_table}
\end{figure}

Figure~\ref{fig:km_table} summarizes the $k \times m$ topological expansion for a single quadratic asymptotic rim $\mathcal{O}_R(\beta)$ in the presence of anti FZZT branes discussed in Section~\ref{sec:topological_scope}, contrasting the horizontal multi-hole dressing along row $k=1$ (Eqs.~\eqref{eq:connected_brane_response}--\eqref{eq:Meff_expansion}) against the vertical $k \to \infty$ anti FZZT tower limit that recovers the dynamical EOW brane loop of~\cite{GaoJafferisKolchmeyer2022, OkuyamaSakai2021}.

\end{document}